\documentclass[aps,prx,reprint,superscriptaddress,amsmath,amssymb,nofootinbib]{revtex4-2}
\usepackage[T1]{fontenc}
\usepackage{lmodern,amsthm,bm,mathtools,booktabs,microtype}
\usepackage[hidelinks]{hyperref}
\usepackage{tikz,graphicx}
\usetikzlibrary{arrows.meta,positioning,calc}
\definecolor{rcsblue}{HTML}{31688E}
\definecolor{rcsteal}{HTML}{218B82}
\definecolor{rcsamber}{HTML}{E3A73A}
\definecolor{rcsink}{HTML}{4B5563}
\tikzset{rcswire/.style={draw=rcsink,line width=.55pt},
 rcsgate/.style={draw=rcsblue,fill=rcsblue!10,line width=.7pt},
 rcsnoise/.style={draw=rcsamber!85!black,fill=rcsamber!17,line width=.7pt},
 rcssuffix/.style={draw=rcsteal,fill=rcsteal!10,line width=.7pt},
 rcsbox/.style={draw=rcsink,fill=white,rounded corners=2pt,line width=.6pt,inner sep=6pt}}

\newtheorem{theorem}{Theorem}
\newtheorem{lemma}[theorem]{Lemma}
\newtheorem{corollary}[theorem]{Corollary}
\newtheorem{proposition}[theorem]{Proposition}
\newcommand{\informalthmname}{}
\newtheorem*{informalthm}{\informalthmname}
 {\renewcommand{\informalthmname}{Theorem~\ref{#1}}\begin{informalthm}}%
 {\end{informalthm}}
\theoremstyle{definition}

\newcommand{\E}{\mathbb E}
\newcommand{\TV}{d_{\mathrm{TV}}}
\newcommand{\Tr}{\operatorname{Tr}}
\newcommand{\AD}{\mathcal A}
\newcommand{\DP}{\mathcal D}
\newcommand{\Id}{\operatorname{id}}

\newcommand{\diag}{\operatorname{diag}}
\newcommand{\poly}{\operatorname{poly}}
\newcommand{\clip}{\operatorname{clip}}
\newcommand{\one}{\mathbf 1}
\newcommand{\ket}[1]{\lvert#1\rangle}
\newcommand{\bra}[1]{\langle#1\rvert}
\newcommand{\proj}[1]{\ket{#1}\!\bra{#1}}
\newcommand{\norm}[1]{\left\lVert#1\right\rVert}
\newcommand{\ceil}[1]{\left\lceil#1\right\rceil}

\newcommand{\gridPureBound}{0.929}
\newcommand{\matchPureBound}{0.969}
\newcommand{\gridSurvBound}{0.071}
\newcommand{\matchSurvBound}{0.031}

\definecolor{qxSea}{HTML}{157C76}
\definecolor{qxIce}{HTML}{DCEEEA}
\definecolor{qxBlue}{HTML}{31688E}
\definecolor{qxSky}{HTML}{DCEAF4}
\definecolor{qxGold}{HTML}{E8AC48}
\definecolor{qxRust}{HTML}{924714}
\definecolor{qxSand}{HTML}{FFF0D6}
\tikzset{qxf/.style={font=\footnotesize,inner sep=1.8pt,>=Latex},
qxhead/.style={anchor=west,inner sep=0pt,font=\normalsize},
qxl/.style={font=\scriptsize},
qxb/.style={line width=.7pt,draw=black,fill=qxSky},
qxt/.style={line width=.7pt,draw=black,fill=qxIce},
qxw/.style={draw=black,line width=.55pt},
qxa/.style={line width=.7pt,draw=black,fill=qxSand}}

\begin{document}
\title{On the complexity of random circuit sampling under general single-qubit noise}
\author{Byeongseon Go}
\affiliation{NextQuantum Innovation Research Center, Department of Physics and Astronomy, Seoul National University, Seoul 08826, Republic of Korea}
\author{Hyunseok Jeong}
\affiliation{NextQuantum Innovation Research Center, Department of Physics and Astronomy, Seoul National University, Seoul 08826, Republic of Korea}
\author{Changhun Oh}
\email{changhun0218@gmail.com}
\affiliation{Department of Physics, Korea Advanced Institute of Science and Technology, Daejeon 34141, Republic of Korea}
\author{Youngrong Lim}
\email{sshaep@gmail.com}
\affiliation{Department of Physics, Chungbuk National University, Cheongju 28644, Republic of Korea}

\begin{abstract}
How much noise is sufficient to make random circuit sampling classically tractable? It has long been known that under depolarizing noise, the output of a sufficiently deep circuit approaches the maximally mixed state, making classical sampling trivial. This intuition breaks down for nonunital noise, which can decrease entropy and drive the output distribution far from uniform.
We study circuits of $n$ qubits and polynomial depth $d$ with Haar-random gates and general single-qubit noise characterized by its dissipation $\nu$ and bias $b$. We identify two complementary regimes for efficient classical sampling. For $nb^2=O(\log n)$ and $nd\nu\ge C\log[1/(\epsilon\delta)]$, our samplers achieve total variation error at most $\epsilon$ with probability at least $1-\delta$ over the circuit. They run in polynomial time at every depth on a 1D chain and at depth $d\ge c\log[n/(\epsilon\delta)]$ on a 2D grid and on independent uniform random perfect matchings.
For fixed or inverse-polynomial $\epsilon$ and $\delta$, once the depth reaches this threshold, the last $O(\log n)$ layers alone suffice for this accuracy on all three architectures, even when the output distribution's distance from uniform approaches one.
Under complexity-theoretic assumptions, we establish a complexity transition at $\nu=\Theta(1/(nd))$ when the error and failure probability are fixed and $\nu=\Theta(\log n/(nd))$ when both are inverse polynomial, matching the corresponding scales for depolarizing noise.
At fixed noise strength, we obtain efficient sampling at every depth on a 1D chain for any nonunitary single-qubit channel. On a 2D grid and on arbitrary sequences of matchings, we give sufficient conditions for general single-qubit noise in terms of dissipation and the dependence of the final measurement on its input. For pure amplitude damping, decay probabilities of at least $\gridPureBound$ and $\matchPureBound$, respectively, suffice.
\end{abstract}
\maketitle

\section{Introduction}\label{sec:introduction}
Random circuit sampling (RCS) is a leading candidate for demonstrating quantum computational advantage~\cite{Boixo2018,AaronsonChen2017}. For ideal circuits, the conjectured hardness of estimating output probabilities provides evidence against efficient approximate classical sampling~\cite{Bouland2019,Bouland2021,Movassagh2023,Kondo2022,Hangleiter2023}. Recent experiments have implemented RCS on superconducting processors~\cite{Arute2019,Morvan2024,Wu2021,Gao2025} and trapped ions~\cite{DeCross2025}, motivating the study of its computational complexity in the presence of noise. How robust is the computational hardness of RCS against noise?

Much of the theoretical progress on noisy random circuit sampling has focused on depolarizing noise, for which the dynamics admit a simple physical picture. While unitary gates preserve entropy, depolarizing noise can only increase it. At fixed nonzero noise strength, sufficiently deep circuits approach the maximally mixed state and yield nearly uniform samples~\cite{Aharonov1996,Dalzell2024,Deshpande2022}. Following earlier work on noise-induced truncation~\cite{GaoDuan2018}, a polynomial-time classical sampler was obtained for random circuits at fixed depolarizing strength under an anticoncentration assumption on the ideal output~\cite{Aharonov2023}. Simulation results also extend to arbitrary circuits under suitable depth or noise conditions~\cite{Yan2025,Nelson2025,Nelson2026,Zhang2025}. For noise that weakens with system size, a transition at strength of order $(\log n)/(nd)$ for $n$ qubits and depth $d$ was identified under certain hardness and simulation hypotheses~\cite{Go2026}.

Noise in physical quantum devices, however, can also decrease entropy. An important example is energy relaxation in superconducting qubits~\cite{Arute2019}, which is commonly modeled by the nonunital amplitude-damping channel. Even a maximally mixed qubit becomes purer as it relaxes toward its ground state. This qualitatively changes the physical intuition developed for depolarizing noise. In particular, convergence to the uniform distribution and output anticoncentration, which have played important roles in establishing classical simulability, can both break down under nonunital noise~\cite{Fefferman2024}. Subsequent gates can redistribute this purity across the system, while further relaxation can remove more entropy. In fact, suitably designed circuits can use this mechanism to prepare fresh ancillas and sustain quantum computation through quantum refrigeration~\cite{BenOr2013,Shtanko2025}. How, then, does nonunital noise affect the classical complexity of random circuit sampling?

This question has motivated several approaches to classical simulation under nonunital noise. At fixed noise strength, the last $O(\log n)$ layers of a typical random circuit suffice to approximate the expectation of a bounded observable~\cite{Mele2024}, and Pauli propagation gives efficient estimators~\cite{Angrisani2026,Martinez2025,Schuster2025}. Sampling is more demanding because it requires control of the joint distribution of all $n$ output bits~\cite{Fefferman2024,Mele2024,Go2026,Nelson2026}. Existing sampling algorithms exploit decay of conditional mutual information~\cite{Lee2025}, strong resets or sufficiently strong damping on a chain~\cite{Pu2026}, or the structure of instantaneous quantum polynomial-time circuits~\cite{Shravan2026}. Despite these advances (Table~\ref{tab:prior}), it remains unclear under what conditions nonunital noise renders random circuit sampling classically tractable.

\begin{table*}[t]
\caption{Classical sampling from noisy circuits. \textbf{Small bias.} For general single-qubit noise, we find the same conditional transition as for depolarizing noise at $\nu=\Theta(\log n/(nd))$ for inverse-polynomial accuracy. \textbf{Fixed noise.} The last three rows give sufficient conditions at every depth for general single-qubit channels. Here $q_{\rm eff}\equiv\max\{\|T^{\mathsf T}\hat{\mathbf z}\|_2,\sqrt{4-3\nu}-1\}$, where $T$ is the Bloch matrix and $\hat{\mathbf z}$ is the readout axis. The conditions involving $\nu$ alone hold for every axis. The abbreviation $D$-dim. denotes a $D$-dimensional lattice. See Theorems~\ref{thm:main-sampling}--\ref{thm:main-strong} for the precise assumptions.}
\label{tab:prior}
\small
\begin{ruledtabular}
\setlength{\tabcolsep}{2pt}
\begin{tabular}{lllll}
Reference & Circuits & Noise & Complexity & Condition \\ \hline
Ref.~\cite{Aharonov2023} & Random & Depolarizing & Poly & Ideal anticoncentration\\[2pt]
Ref.~\cite{Dalzell2024} & Random, periodic 1D & Unital & Poly & $\nu\le c/n$, $\Omega(\log n/\nu)$ gates\\
 & or complete graph & & (uniform sampling) & \\[2pt]
Ref.~\cite{Schuster2025}\textsuperscript{a} & Arbitrary & Depolarizing & Quasipoly & Noisy anticoncentration\\[2pt]
Refs.~\cite{Harrow2003,Filippov2012,Filippov2018} & Arbitrary & General & Poly & Entanglement annihilation\\ & & & & ($\nu\ge 2/3$ for unital channels)\\[2pt]
Ref.~\cite{Yan2025} & Arbitrary, 1D & Unital & Poly & Strict contraction\\[2pt]
Ref.~\cite{Nelson2025} & Arbitrary, $D$-dim. & Depolarizing & Quasipoly & Depth $d\ge C\log n$\\[2pt]
Ref.~\cite{Nelson2026} & Arbitrary, $D$-dim. & Depolarizing & Poly & $d\ge d_0(p,D)$\\[2pt]
Ref.~\cite{Go2026} & Haar random & Depolarizing & Conditionally hard\textsuperscript{b} & $p=O((\log n)/(nd))$\\[2pt]
Ref.~\cite{Lee2025} & Random, $D$-dim. & General & Poly ($D=1$) & Assumed exponential decay\\
 & & & Quasipoly ($D\ge2$) & of average CMI\\[2pt]
Ref.~\cite{Pu2026} & Arbitrary, $D$-dim. & Nonunital & Poly ($D=1$) & Strong-reset condition\\
 & & & Quasipoly ($D\ge2$) & \\[2pt]
 & Random, 1D & Amplitude damping & Poly & $0.60\le\gamma<1$\\[2pt] \hline
\multicolumn{5}{l}{\textbf{This work $\;$---$\;$ small bias} $\;nb^2=O(\log n)$}\\[1pt]
Theorem~\ref{thm:main-sampling} & Random, 1D & General & Poly & $nd\nu\ge C\log n$\\
 & Random, 2D or & General & Poly & $nd\nu\ge C\log n$\\
 & random matchings & & & $d\ge c\log n$\\
 & Random, any matchings & General & Poly & $\nu=\Omega(1)$, $d\ge c\log n$\\[2pt]
\multicolumn{5}{l}{\textbf{This work $\;$---$\;$ hardness at small dissipation}}\\[1pt]
Theorem~\ref{thm:main-transition}(i) & Haar random & General & Conditionally hard\textsuperscript{b} & $nd\nu=O(\log n)$\\[2pt]
\multicolumn{5}{l}{\textbf{This work $\;$---$\;$ fixed noise at every depth}}\\[1pt]
Theorem~\ref{thm:main-strong}(i) & Random, 1D & General & Poly & Any $\nu>0$\\
Theorem~\ref{thm:main-strong}(ii) & Random, 2D & General & Poly & $q_{\rm eff}\le\gridSurvBound$ or $\nu\ge0.979013$\\
Theorem~\ref{thm:main-strong}(iii) & Random, any matchings & General & Poly & $q_{\rm eff}\le\matchSurvBound$ or $\nu\ge0.9925$
\end{tabular}
\end{ruledtabular}
\par\smallskip
{\footnotesize\raggedright
Random and arbitrary refer to gates. Gate ensembles follow the cited works. Noise strengths are fixed unless indicated. We compare runtimes at inverse-polynomial accuracy and, for our samplers, inverse-polynomial failure probability.\par
\textsuperscript{a}\,RMS TV error over low-average inputs, assuming anticoncentration before readout noise.\par
\textsuperscript{b}\,Assumes average-case $\#\mathrm P$-hardness of ideal probability estimation for the same ensemble and PH noncollapse. Precision varies with noise.\par}
\end{table*}

To address this question, we distinguish two effects of general single-qubit noise. The dissipation $\nu$ quantifies the loss of information about the input state, while the bias $b$ quantifies the displacement of the maximally mixed state. Depolarization erases information without introducing bias, whereas amplitude damping both erases information and generates bias. We investigate how the interplay between these two effects determines the classical simulability of random circuits.

In the small-bias regime $nb^2=O(\log n)$, we develop polynomial-time classical sampling algorithms that remain efficient even when the noise strength vanishes with system size. For a circuit of depth $d$ on $n$ qubits, it suffices that the accumulated dissipation satisfies $nd\nu\geq C\log[1/(\epsilon\delta)]$ to achieve total variation error at most $\epsilon$ with probability at least $1-\delta$ over the circuit. Our algorithms apply at every depth on a one-dimensional chain and at depth $d\ge c\log[n/(\epsilon\delta)]$ on a two-dimensional grid and on independent uniform random perfect matchings. Remarkably, the required dissipation scale matches that of depolarizing noise, even for purely nonunital noise such as amplitude damping.

The key observation underlying our algorithms is that a noisy random circuit can forget its past without approaching the uniform distribution. Under the bias and dissipation conditions above, take fixed or inverse-polynomial $\epsilon$ and $\delta$. Once $d\ge c\log[n/(\epsilon\delta)]$, running the last $O(\log n)$ layers on a known product state suffices on all three architectures, even as the noise strength vanishes with system size. For example, consider Haar-random gates on independent uniform perfect matchings with pure amplitude damping of strength $\gamma=c\sqrt{(\log n)/n}$ for fixed $c>0$. At logarithmic depth with a sufficiently large prefactor, the mean total variation distance from uniform approaches one, even though efficient classical sampling is possible (Sec.~\ref{sec:memory-main}).

Go et al.~\cite{Go2026} left open whether their hardness result for depolarizing noise extends to general Pauli and nonunital noise. We answer this question for Haar-random circuits by showing that a sampler for general single-qubit noise can simulate depolarizing noise of strength at most $3\nu/2$. Under the corresponding hardness assumptions on the ideal circuits, sampling remains hard at sufficiently small dissipation. Together with our classical algorithms, this establishes a complexity transition at $\nu=\Theta(1/(nd))$ when the error and failure probability are fixed and $\nu=\Theta(\log n/(nd))$ when both are inverse polynomial, matching the corresponding scales for depolarizing noise (Sec.~\ref{sec:transition-overview}).

Even arbitrarily weak amplitude damping violates the small-bias condition at large $n$ if its strength is fixed. On a one-dimensional chain, however, we show that the output rapidly forgets the effect of resetting a single pair in the bulk. This yields efficient sampling at every depth for \emph{every fixed nonunitary single-qubit channel}. On the two-dimensional grid and on arbitrary matchings, we work backward from the measurement. We bound the number of output bits that must be sampled jointly in terms of the dissipation and the sensitivity of the readout to its input (Sec.~\ref{sec:strong-overview}).

Pure amplitude damping highlights the difference between tracking the state and sampling the output. Under entanglement-breaking noise~\cite{Pu2026}, or more generally when each noisy gate preserves separability~\cite{Harrow2003,Denzler2026}, a simulator can track a mixture of product states. Now start from a pure product state and apply $n/2$ independent Haar-random gates followed by pure damping. For any fixed $\gamma<1$, the trace distance from the resulting state to the nearest such mixture approaches one with high probability (Appendix~\ref{app:ea}). With the damping and measurement axes aligned, pure damping at $\gamma<1$ falls outside both the strong-reset criterion of Ref.~\cite{Pu2026} and the entanglement-annihilation criterion for product-state simulation~\cite{Harrow2003,Filippov2012}. Yet in this basis we can decide many bits before inspecting a single gate. Each bit can be set to zero with probability $\gamma$, independently of the incoming state. We extend this observation to joint measurements and trace backward only those groups of bits whose outcomes remain undecided. This gives polynomial-time sampling at every depth for $\gamma\ge\gridPureBound$ on the grid and $\gamma\ge\matchPureBound$ on arbitrary matchings.

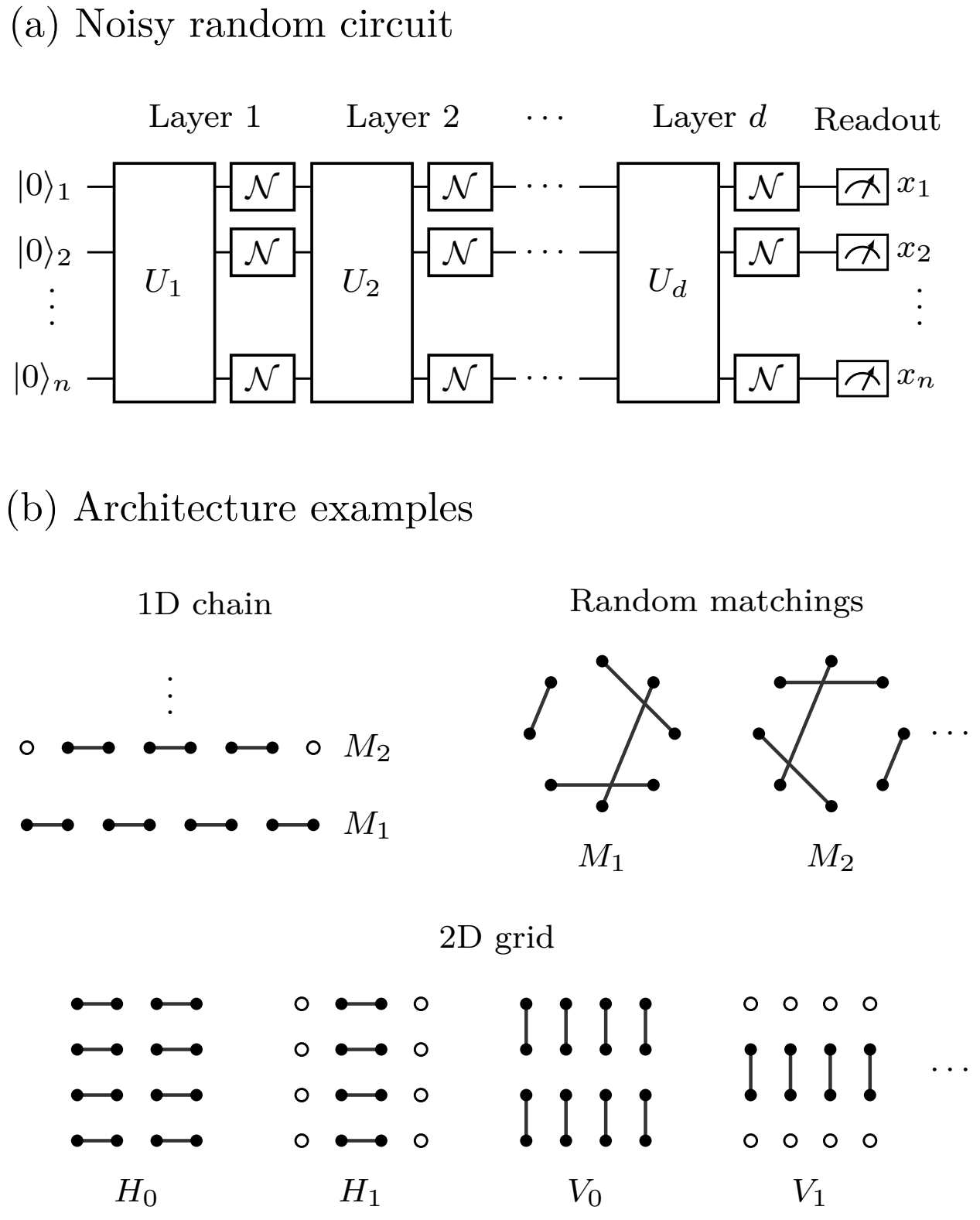
\begin{figure}[!t]
\centering
\begin{tikzpicture}[x=1cm,y=1cm,font=\footnotesize,>=Latex,
  layergate/.style={draw=black,fill=white,line width=.7pt,minimum width=.86cm,minimum height=2.04cm},
  sitechannel/.style={draw=black,fill=white,line width=.7pt,minimum width=.54cm,minimum height=.40cm,inner sep=0pt},
  readout/.style={draw=black,fill=white,line width=.55pt,minimum width=.43cm,minimum height=.30cm,inner sep=0pt}]
\path (0,0) -- (8.45,0);
\node[anchor=west,inner sep=0pt,font=\normalsize] at (0,3.17) {(a) Noisy random circuit};
\foreach \y/\i in {1.80/1,1.24/2,.16/n}{
  \draw[draw=black,line width=.55pt] ( .68,\y)--(7.31,\y);
  \node[anchor=east] at ( .68,\y) {$\ket{0}_{\i}$};
  \node[fill=white,inner sep=2pt] at (4.62,\y) {$\cdots$};
  \begin{scope}[shift={(7.31,\y)}]
    \node[readout] at (0,0) {};
    \draw[draw=black,line width=.55pt] (-.145,-.055) arc[start angle=160,end angle=20,radius=.154cm];
    \draw[draw=black,line width=.55pt,-{Latex[length=.85mm,width=.60mm]}] (0,-.10)--(.105,.118);
  \end{scope}
  \node[anchor=west,inner xsep=2pt] at (7.525,\y) {$x_{\i}$};
}
\node at (.38,.88) {$\vdots$};
\node at (7.80,.88) {$\vdots$};
\foreach \x/\layer in {1.34/1,3.03/2,5.65/d}{
  \node[layergate] at (\x,.98) {$U_{\layer}$};
  \foreach \y in {1.80,1.24,.16}{
    \node[sitechannel] at ({\x+.84},\y) {$\mathcal N$};
  }
  \node at ({\x+.35},2.38) {Layer $\layer$};
}
\node at (4.62,2.38) {$\cdots$};
\node at (7.44,2.38) {Readout};
\end{tikzpicture}
\par\vspace{2.05em}
\begin{tikzpicture}[x=1cm,y=1cm,font=\footnotesize,
  qubit/.style={circle,fill=black,inner sep=0pt,minimum size=3pt},
  singlequbit/.style={qubit,draw=black,fill=white,line width=.55pt},
  paired/.style={draw=black!80,line width=.85pt}]
\path (0,0) -- (8.45,0);
\node[anchor=west,inner sep=0pt,font=\normalsize] at (0,5.92) {(b) Architecture examples};
\begin{scope}[yshift=2.88cm]
\node at (6.10,2.25) {Random matchings};
\foreach \x/\layer/\pairs in {5.12/1/{1/3,2/5,4/6,7/8},7.08/2/{1/6,2/8,3/4,5/7}}{
  \begin{scope}[shift={(\x,1.13)}]
    \foreach \i in {1,...,8}{\coordinate (r\i) at ({90-45*(\i-1)}:.62);}
    \foreach \i/\j in \pairs{\draw[paired] (r\i)--(r\j);}
    \foreach \i in {1,...,8}{\node[qubit] at (r\i) {};}
    \node at (0,-1.06) {$M_\layer$};
  \end{scope}
}
\node at (1.72,2.25) {1D chain};
\begin{scope}[xshift=.20cm,x=.35cm]
  \foreach \i in {0,2,4,6}{\draw[paired] (\i,.35)--++(1,0);}
  \foreach \i in {1,3,5}{\draw[paired] (\i,1.01)--++(1,0);}
  \foreach \i in {0,...,7}{\node[qubit] at (\i,.35) {};}
  \foreach \i in {1,...,6}{\node[qubit] at (\i,1.01) {};}
  \foreach \i in {0,7}{\node[singlequbit] at (\i,1.01) {};}
  \node[anchor=west] at (7.38,.35) {$M_1$};
  \node[anchor=west] at (7.38,1.01) {$M_2$};
  \node at (3.5,1.56) {$\vdots$};
\end{scope}
\node at (8.12,1.13) {$\cdots$};
\end{scope}
\node at (4.22,2.25) {2D grid};
\foreach \x/\name in {.63/H_0,2.55/H_1,4.47/V_0,6.39/V_1}{
  \begin{scope}[xshift=\x cm,yshift=.53cm,x=.34cm,y=.39cm]
    \foreach \i in {0,...,3}{\foreach \j in {0,...,3}{\coordinate (g\i-\j) at (\i,\j);}}
    \def\gridH{H_0}\def\shiftH{H_1}\def\gridV{V_0}
    \ifx\name\gridH
      \foreach \j in {0,...,3}{\draw[paired] (g0-\j)--(g1-\j) (g2-\j)--(g3-\j);}
    \else\ifx\name\shiftH
      \foreach \j in {0,...,3}{\draw[paired] (g1-\j)--(g2-\j);}
    \else\ifx\name\gridV
      \foreach \i in {0,...,3}{\draw[paired] (g\i-0)--(g\i-1) (g\i-2)--(g\i-3);}
    \else
      \foreach \i in {0,...,3}{\draw[paired] (g\i-1)--(g\i-2);}
    \fi\fi\fi
    \foreach \i in {0,...,3}{\foreach \j in {0,...,3}{\node[qubit] at (g\i-\j) {};}}
    \def\shiftV{V_1}
    \ifx\name\shiftH
      \foreach \i in {0,3}{\foreach \j in {0,...,3}{\node[singlequbit] at (g\i-\j) {};}}
    \else\ifx\name\shiftV
      \foreach \j in {0,3}{\foreach \i in {0,...,3}{\node[singlequbit] at (g\i-\j) {};}}
    \fi\fi
    \node at (1.5,-1.14) {$\name$};
  \end{scope}
}
\node at (8.12,1.13) {$\cdots$};
\end{tikzpicture}
\caption{(a) Each layer consists of independent gates followed by the same channel $\mathcal N$ on every site. Measuring $Z$ on all sites gives $x\sim P_C$. (b) The chain alternates between two matchings, the grid cycles through $H_0,H_1,V_0,V_1$, and random matchings are drawn independently and uniformly. Open circles indicate sites receiving single-qubit gates.}
\label{fig:circuit-setting}
\end{figure}

\section{Model}\label{sec:model}
\subsection{Noisy random circuits}
We consider a random circuit $C$ of depth $d$ on an even number $n$ of qubits [Fig.~\ref{fig:circuit-setting}(a)]. Unless stated otherwise, $d$ is bounded by a fixed polynomial in $n$. In layer $t$, independent two-qubit gates act on the pairs of a matching $M_t$ and independent one-qubit gates act on the unmatched sites. Their tensor product $U_t$ is followed by the same single-qubit channel $\mathcal N$ on every site, including in the last layer. Unless otherwise stated, we take the input to be $\rho_0=\proj0^{\otimes n}$. The state after layer $t$ is
\begin{align}
 \rho_t&\equiv\mathcal N^{\otimes n}(U_t\rho_{t-1}U_t^\dagger),\qquad 1\le t\le d.\label{eq:state}
\end{align}
Measuring all qubits in the computational basis gives
\begin{align}
 P_C(x)&\equiv\bra{x}\rho_d\ket{x},\qquad x\in\{0,1\}^n.\label{eq:target}
\end{align}
We take all gates to be Haar random unless stated otherwise. The moment bounds in Theorems~\ref{thm:general-forgetting}, \ref{thm:main-sampling} and~\ref{thm:main-strong} require only independent exact unitary $2$-designs on the corresponding sites, which reproduce the first two Haar moments~\cite{Dankert2009}. The hardness reduction uses Haar invariance.

\medskip

Given a circuit $C$ (including the realized matchings) and the channel $\mathcal N$, we seek a classical sampler whose output law $Q_C$ satisfies, for $0<\epsilon,\delta<1/2$,
\begin{align}
 \Pr_C\!\left[\TV(P_C,Q_C)\le\epsilon\right]\ge 1-\delta .\label{eq:sampling-target}
\end{align}
Here $\TV(P,Q)\equiv\tfrac12\sum_x|P(x)-Q(x)|$ is the total variation (TV) distance. The probability is over the gates and, for random matchings, the schedule. The sampler's internal randomness is already included in $Q_C$. By Markov's inequality, it suffices to show that $\E_C\TV(P_C,Q_C)\le\epsilon\delta$.

\begin{figure*}[t]
\centering
\definecolor{rcGrid}{HTML}{67C3A0}
\definecolor{rcBoth}{HTML}{205780}
\definecolor{rcEA}{HTML}{C6CDDA}
\begin{tikzpicture}[
  x=1cm,y=1cm,font=\footnotesize,
  heading/.style={anchor=west,inner sep=0pt,font=\normalsize},
  lefttext/.style={anchor=west,inner sep=0pt}
]
\begin{scope}[xshift=-7.8cm]
\definecolor{rcHard}{HTML}{E5A090}

\definecolor{rcEasy}{HTML}{8DBBA7}

\node[heading] at (7.80,5.98) {(a) Sampling transition at small bias};
\node[lefttext,font=\scriptsize] at (7.80,5.57)
  {2D grid, $d=\lceil c\log n\rceil$, sufficiently large $c$};

\begin{scope}[shift={(8.56,1.25)},x=6.19cm,y=4.00cm]
  \def\rcHardScale{0.292683}
  \def\rcBiasScale{0.780488}

  \fill[black!8] (0,0) rectangle (1,1);
  \fill[white] (0,0)--(1,1)--(1,0)--cycle;
  \fill[rcHard]
    (0,0)--(\rcHardScale,\rcHardScale)--(\rcHardScale,0)--cycle;
  \fill[rcEasy]
    (\rcHardScale,0)--(\rcHardScale,\rcHardScale)
    --(\rcBiasScale,\rcBiasScale)--(1,\rcBiasScale)--(1,0)--cycle;

  \draw[black!55] (0,0)--(1,1);
  \draw[black!65,densely dashed]
    (\rcHardScale,0)--(\rcHardScale,\rcHardScale);
  \fill[black]
    (\rcHardScale,\rcHardScale) circle[radius=1.55pt];
  \draw[black,densely dotted,line width=.72pt,line cap=round]
    (0,\rcBiasScale)--(\rcBiasScale,\rcBiasScale);
  \draw[black,densely dashed,line width=.85pt]
    (\rcBiasScale,\rcBiasScale)--(1,\rcBiasScale);
  \filldraw[draw=black,fill=white,line width=.68pt]
    (\rcBiasScale,\rcBiasScale) circle[radius=2.05pt];

  \draw[black!70] (0,1)--(0,0)--(1,0);
  \node[font=\scriptsize,text=black!60] at (.25,.685) {Unphysical};
  \node[rotate=33,anchor=south,inner sep=1pt,
        font=\scriptsize,text=black!70]
    at (.53,.53) {Pure amplitude damping};
  \node[font=\scriptsize] at (.202,.08) {Hard$^*$};
  \node at (.69,.32) {Polynomial};

  \draw (\rcHardScale,0)--++(0,-.02)
    node[below,font=\scriptsize,inner sep=2pt] {$1/n$};
  \node[anchor=south west,font=\footnotesize,inner sep=2pt,text=black] at (.015,.805) {$b=\sqrt{g\log n/n}$};

  \node at (.51,-.15) {Dissipation $\nu$};
  \node[rotate=90] at (-.100,.47) {Bias $b$};
\end{scope}

\fill[black] (7.97,.24) circle[radius=1.55pt];
\node[lefttext,font=\scriptsize] at (8.16,.24)
  {Dissipation at the transition};
\filldraw[draw=black,fill=white,line width=.68pt]
  (7.97,-.15) circle[radius=2.05pt];
\node[lefttext,font=\scriptsize] at (8.16,-.15)
  {Chosen upper bound on the bias};
\node[lefttext,font=\scriptsize] at (7.85,-.54)
  {$^*$Hardness at the accuracy of the reduction (Theorem~\ref{thm:main-transition}).};

\end{scope}

\begin{scope}[xshift=7.8cm]
\node[heading] at (0,5.98) {(b) Fixed noise at every depth};
\node[lefttext,font=\scriptsize] at (0,5.57)
  {Depolarization followed by amplitude damping};

\begin{scope}[shift={(1.01,1.25)},x=6.28cm,y=4.00cm,
  declare function={ea(\b)=(1+\b)^2/(1+\b*\b+2*sqrt(1+2*\b+2*\b*\b));}]
  \fill[black!8] (0,0) rectangle (1,1);
  \begin{scope}
    \clip (0,0) .. controls ({22/63},{1/3}) and ({43/63},{2/3}) .. (1,1)
      -- (1,0) -- cycle;
    \fill[white] (0,0) rectangle (1,1);
    \foreach \Q/\nuMin/\shade in {\gridSurvBound/0.979013/rcGrid,\matchSurvBound/0.9925/rcBoth}{
      \pgfmathsetmacro{\tMax}{1-10*\Q}
      \fill[\shade] ({(\nuMin-0.93)/0.07},0) rectangle (1,1);
      \fill[\shade] (1,0)
        -- plot[variable=\t,domain=0:\tMax,samples=81]
          ({1-(10*\Q)^2*(21-\t)/(21*(1-\t))},\t)
        -- (0,\tMax) -- (0,1) -- (1,1) -- cycle;
    }
    \fill[rcEA] (1,0)
      -- plot[variable=\t,domain=0:1,samples=81]
        ({1-(1-\t)*(21-\t)*ea(0.9+0.1*\t)/21},\t)
      -- cycle;
    \draw[black!50,line width=0.38pt] plot[variable=\t,domain=0:1,samples=81]
      ({1-(1-\t)*(21-\t)*ea(0.9+0.1*\t)/21},\t);
  \end{scope}

  \draw[black!58,line width=0.38pt] (0,0)
    .. controls ({22/63},{1/3}) and ({43/63},{2/3}) .. (1,1);
  \node[font=\scriptsize,text=black!60] at (0.18,0.85) {Unphysical};
  \node[anchor=south,rotate=32.5,font=\scriptsize,text=black!70,inner sep=1.8pt]
    at (0.494,0.481) {Pure damping};
  \node[font=\footnotesize,text=black!85] at (0.79,0.27) {EA};
  \node[font=\scriptsize,text=black!68] at (0.254,0.094) {Not covered};
  \foreach \ga in {\gridPureBound,\matchPureBound}{
    \pgfmathsetmacro{\ty}{10*(\ga-0.90)}
    \pgfmathsetmacro{\tx}{\ty*(22-\ty)/21}
    \draw[black!70,densely dotted,line width=0.52pt] (0,\ty)--(\tx,\ty);
    \fill[black] (\tx,\ty) circle[radius=1.45pt];
  }
  \draw[black!70] (0,1)--(0,0)--(1,0);
  \foreach \val in {0.93,0.95,0.97,0.99,1}
    \draw ({(\val-0.93)/0.07},0)--++(0,-0.017)
      node[below,font=\scriptsize] {$\val$};
  \foreach \val in {0.90,\gridPureBound,\matchPureBound,1}
    \draw (0,{10*(\val-0.90)})--++(-0.010,0)
      node[left,font=\scriptsize,inner sep=2pt] {$\val$};
  \node at (0.5,-0.15) {Dissipation $\nu$};
  \node[rotate=90] at (-0.159,0.5) {Bias $b$};
\end{scope}

\foreach \y/\col/\txt in {
  0.24/rcEA/{Entanglement annihilation (prior work)},
  -0.15/rcGrid/{2D grid (this work)},
  -0.54/rcBoth/{Arbitrary matchings (this work)}
}{
  \fill[\col] (0.23,\y-0.09) rectangle ++(0.26,0.18);
  \node[lefttext,font=\scriptsize] at (0.59,\y) {\txt};
}
\end{scope}

\end{tikzpicture}
\caption{Classical sampling for Haar-random circuits. (a) At logarithmic depth on the grid, the transition from conditional hardness to efficient sampling occurs at dissipation of order $1/n$ for inverse-polynomial accuracy. (b) Sampling at every depth for depolarization followed by amplitude damping along the measurement axis. The product-state method~\cite{Harrow2003} applies to arbitrary gates in the entanglement-annihilating (EA) region [Eq.~\eqref{eq:ea-figure}]. The enlarged view shows the additional regions covered by backward sampling on the grid (green and blue) and on arbitrary matchings (blue). The dots mark the corresponding thresholds for pure damping. On the 1D chain, every fixed nonunitary channel permits efficient sampling at every depth (Theorem~\ref{thm:main-strong}).}
\label{fig:phase}
\end{figure*}
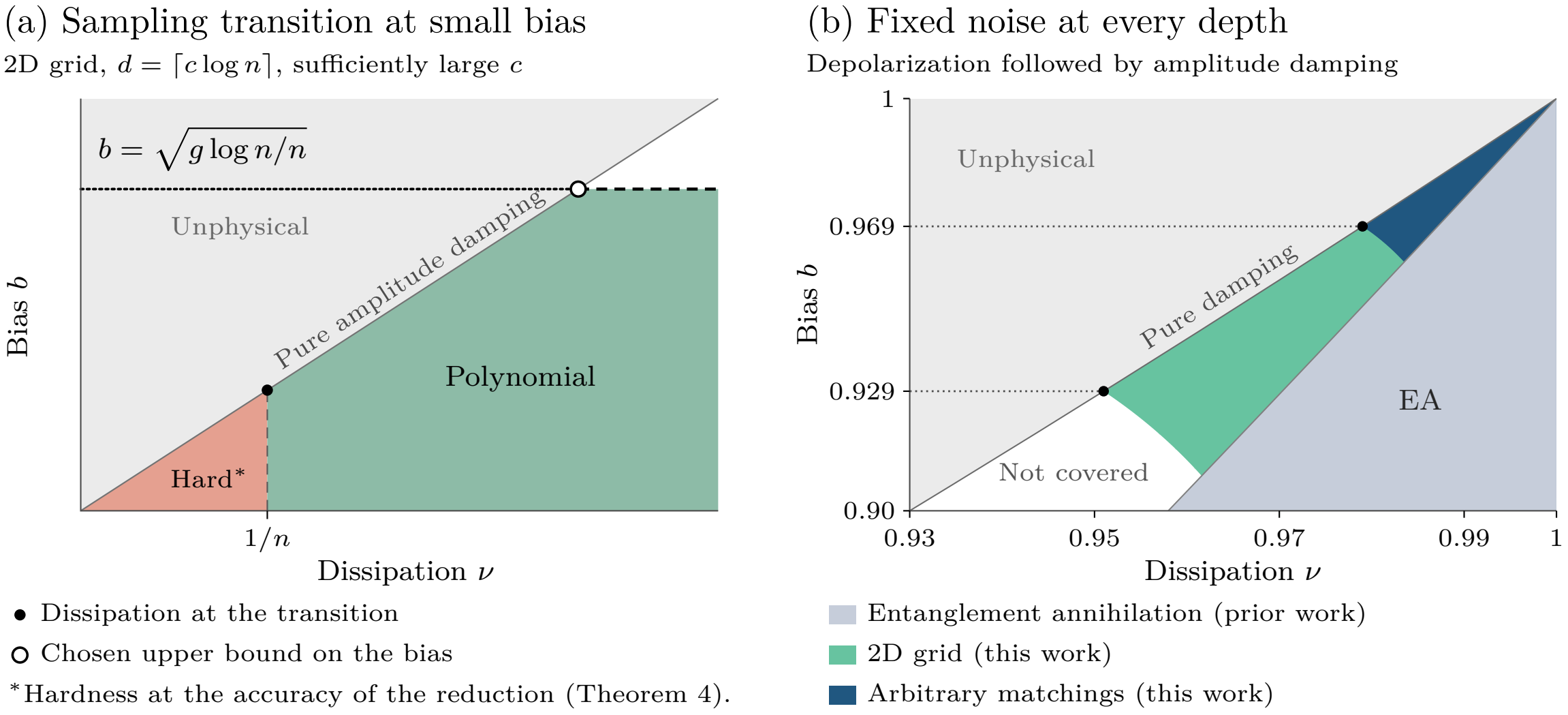

\medskip

The noise channel $\mathcal N$ maps Bloch vectors as $\mathbf r\mapsto T\mathbf r+\mathbf t$, where $T\in\mathbb R^{3\times3}$ and $\mathbf t\in\mathbb R^3$. We define the \emph{dissipation} and \emph{bias} by
\begin{align}
 \nu\equiv1-\tfrac13\Tr(T^{\mathsf T}T),\qquad b\equiv\|\mathbf t\|_2.\label{eq:general-noise-parameters}
\end{align}
The dissipation is the fractional loss of squared Bloch distance averaged over uniformly random directions. Its complement $u\equiv1-\nu$ is the unitarity~\cite[Proposition~1]{Wallman2015}. The bias is the Bloch length of $\mathcal N(I/2)$ and vanishes exactly for unital channels. In the appendices we write $\beta\equiv b^2$.

Depolarization $\DP_p$ replaces the state by $I/2$ with probability $p$, giving $\nu=2p-p^2$ and $b=0$. For amplitude damping $\AD_\gamma$ with decay probability $\gamma$, we have $b=\gamma$ and $\nu=(4\gamma-\gamma^2)/3$, the minimum dissipation at fixed bias (Lemma~\ref{lem:bias-dissipation}). In either order of composition, depolarization multiplies the Bloch matrix of amplitude damping by $1-p$, giving $\nu=1-(1-p)^2[1-(4\gamma-\gamma^2)/3]=\Theta(p+\gamma)$. The bias is $\gamma$ for damping after depolarization and $(1-p)\gamma$ in the reverse order.

Figure~\ref{fig:phase}(b) shows the large-bias region for $\AD_\gamma\circ\DP_p$. Every physical point $(\nu,b)$ has a representative in this family. For $b<1$, Lemma~\ref{lem:bias-dissipation} gives $3(1-\nu)\le(1-b)(3-b)$, so we can take
\begin{equation}
 \gamma=b,\qquad
 p=1-\sqrt{\frac{3(1-\nu)}{(1-b)(3-b)}} .
 \label{eq:noise-representative}
\end{equation}
At $b=1$ the output is a fixed pure state. Channels at the same point can nevertheless give different readout statistics. For example, dephasing with $T=\diag(1/2,1/2,1)$ and $\mathbf t=0$ preserves the $Z$ statistics, whereas its representative at $(\nu,b)=(1/2,0)$ is depolarization with $T=I_3/\sqrt2$.
\subsection{Circuit architectures}\label{sec:architecture-conventions}
The schedule of matchings is fixed or drawn independently of the gates. We consider the following schedules. Figure~\ref{fig:circuit-setting}(b) illustrates the first three.
\begin{itemize}
 \item \textbf{1D chain.} The qubits form a line. Odd layers pair the sites $(1,2),(3,4),\ldots,(n-1,n)$. Even layers pair $(2,3),(4,5),\ldots,(n-2,n-1)$ and leave the two end qubits unmatched.
 \item \textbf{2D grid.} The qubits form an $L\times L$ grid with even $L\ge4$, so that $n=L^2$. The layers cycle through four matchings $H_0,H_1,V_0,V_1$ in this order. In each row, $H_0$ pairs the columns $(1,2),(3,4),\ldots,(L-1,L)$ and $H_1$ pairs $(2,3),(4,5),\ldots,(L-2,L-1)$, which leaves the two outer columns unmatched. The vertical matchings $V_0$ and $V_1$ follow the same rule along each column, and $V_1$ leaves the two outer rows unmatched.
 \item \textbf{Random matchings.} Each layer draws a perfect matching (one that pairs all $n$ qubits) uniformly at random, independently of the other layers and of the gates (Appendix~\ref{sec:architectures}). Any two qubits can be paired, so this architecture has no geometric locality.
 \item \textbf{Arbitrary matchings.} We allow arbitrary sequences of matchings, including incomplete ones unless otherwise stated. The schedule is fixed, while the gates are drawn independently. The guarantees hold for every such schedule.
\end{itemize}

\section{Summary of main results}\label{sec:results}
At small bias, $nb^2=O(\log n)$, accumulated dissipation $nd\nu$ governs sampling complexity. At fixed noise, local arguments yield all-depth sampling guarantees that depend on the circuit architecture. Unless stated otherwise, we use natural logarithms and take both the error and the failure probability in Eq.~\eqref{eq:sampling-target} to be inverse polynomial in $n$.

\begin{enumerate}
\item \textbf{Logarithmic effective depth.} A circuit can forget its input while remaining far from uniform. On the chain, grid and random matchings at small bias, the last $O(\log n)$ layers suffice when $d,nd\nu\ge C\log n$, even for vanishing noise (Corollary~\ref{thm:main-forgetting}).

\item \textbf{Efficient sampling at small bias.} For pure product inputs, $nd\nu\ge C\log n$ suffices on the chain. On the grid and random matchings, we also assume $d\ge c\log n$. At these depths, constant dissipation suffices even on arbitrary matchings. No depolarizing component is required, so this includes pure amplitude damping (Theorem~\ref{thm:main-sampling}).

\item \textbf{Complexity transition.} For Haar gates, hardness persists at low accumulated dissipation for general single-qubit noise, assuming hardness of the ideal ensemble as specified in Theorem~\ref{thm:main-transition}. At depths covered by both the sampling and hardness results, the conditional transition occurs at the same scales as for depolarizing noise, $nd\nu=\Theta(1)$ for fixed error and failure probability and $nd\nu=\Theta(\log n)$ for inverse-polynomial values [Fig.~\ref{fig:phase}(a)]. At the latter scale, sampling can be efficient at one precision and conditionally hard at higher precision.

\item \textbf{All-depth sampling in one dimension.} On the chain, every fixed nonunitary single-qubit channel admits efficient sampling at every depth, without assuming spatial correlation decay [Theorem~\ref{thm:main-strong}(i)]. The circuit rapidly forgets a local reset in the bulk (Proposition~\ref{prop:single-reset-forgetting}). By resetting pairs far from the output and the boundaries, we can simulate the remaining circuit using matrix product states~\cite{Vidal2003,Daley2014}.

\item \textbf{All-depth sampling beyond one dimension.} For general single-qubit noise on the grid and on arbitrary matchings, sufficiently strong dissipation guarantees efficient sampling for every readout axis. We can relax this condition when the readout depends only weakly on its input [Theorem~\ref{thm:main-strong}(ii)--(iii)]. Figure~\ref{fig:phase}(b) shows the additional region covered by backward sampling for depolarization followed by amplitude damping.
\end{enumerate}

\section{Forgetting}\label{sec:memory-main}
It is well known that under local depolarizing noise of constant strength, a quantum circuit forgets its input after logarithmic depth, regardless of the unitary gates applied~\cite{Aharonov1996,Deshpande2022}. Unitary gates preserve entropy, while each layer of depolarizing noise shrinks the gap between the state's entropy and its maximum by a constant factor. The initial gap is at most $n$ bits, so logarithmic depth suffices to bring the state close to the maximally mixed state. Similar convergence to uniformity has been established for random circuits under more general unital noise models~\cite{Deshpande2022}.

This intuition breaks down for nonunital noise. Since nonunital noise can decrease entropy, the entropy deficit can remain extensive even at arbitrarily large depths, leaving room for the system to retain information about its input. Can a noisy random circuit nevertheless forget its input after logarithmic depth?

Previous work has established logarithmic-depth forgetting for individual observable expectation values~\cite{Mele2024}. Here, we address this question for the full output distribution in total variation distance.
To isolate the influence of the input, we ask how much the output distribution changes when we replace an arbitrary input $\rho$, independent of the circuit, by the maximally mixed state $I/2^n$, keeping all gates and noise channels fixed. We denote the two output distributions by $P_C^\rho$ and $P_C^{\rm mix}$, respectively. For unital noise, $P_C^{\rm mix}$ is uniform, so this comparison recovers the usual distance to uniformity. For nonunital noise, even $P_C^{\rm mix}$ can be far from uniform. The two distributions can therefore be close even when both are far from uniform.

To quantify how noise suppresses this dependence on the input, we first make the same comparison without noise. Let $U_C$ be the product of the $\ell$ gate layers. For an arbitrary input $\rho$, define the normalized collision probability~\cite{Deshpande2022} by
\begin{equation}
 X_\ell(\rho)\equiv2^n\E_C\sum_x\big(\bra{x}U_C\rho U_C^\dagger\ket{x}\big)^2 .
\end{equation}
Since the maximally mixed input yields the uniform distribution in the absence of noise, we have
\begin{equation}
 X_\ell(\rho)-1=2^n\E_C\sum_x
 \big(\bra{x}U_C\rho U_C^\dagger\ket{x}-2^{-n}\big)^2 .
\end{equation}
Thus $X_\ell(\rho)-1$ measures how much replacing $\rho$ by $I/2^n$ changes the noiseless output distribution.

To bound this sensitivity uniformly over all input states, we define
\begin{equation}
 X_\ell^\star\equiv\max_\rho X_\ell(\rho).
\end{equation}
For $\ell\ge1$, every pure product state attains this maximum [Lemma~\ref{lem:reverse-set}(a)]. Thus $X_\ell^\star$ coincides with the normalized collision probability studied in the literature on anticoncentration~\cite{DalzellAC2022,Deshpande2022,OptimalDepth2026}.

Our first theorem bounds the mean squared total variation distance between the two noisy output distributions in terms of $X_\ell(\rho)-1$.

\begin{theorem}[Forgetting theorem]\label{thm:general-forgetting}
Consider a depth-$\ell$ circuit ($\ell\ge1$) with either a fixed schedule of matchings or independent uniform perfect matchings, independent exact unitary $2$-design gates and an input $\rho$ independent of the circuit. Then
\begin{align}
 4\E_C\!\left[\TV(P_C^\rho,P_C^{\rm mix})^2\right]
 &\le D_{\ell-1}\big[X_\ell(\rho)-1\big],\label{eq:main-two-terms}
\end{align}
where $D_{\ell-1}$ is the noise comparison factor defined in Appendix~\ref{app:forgetting-proofs}. For $p\equiv\Tr(\rho^2)$,
\begin{equation}
 X_\ell(\rho)\le\frac{1+p}{2}X_\ell^\star,\qquad X_\ell(\rho)\le 2^np .
 \label{eq:main-input-collision}
\end{equation}
\end{theorem}

Theorem~\ref{thm:general-forgetting} separates the effect of noise from the input sensitivity of the noiseless circuit. For each nonempty Pauli support just after the first gate layer, we compare its contribution to the measured second moment with and without noise. The factor $D_{\ell-1}$ is the maximum ratio of the noisy contribution to the noiseless one over these supports. Only the $\ell-1$ noise layers between gates enter this ratio because, in a suitable measurement basis, the final noise acts as a common classical readout channel. The first bound on $X_\ell(\rho)$ in Eq.~\eqref{eq:main-input-collision} captures the effect of scrambling through $X_\ell^\star$. The second depends only on the input purity and remains useful even in the absence of scrambling.

For unital noise, $P_C^{\rm mix}$ is uniform and $D_s\le(1-\nu)^s$. Once the noiseless circuit anticoncentrates, Theorem~\ref{thm:general-forgetting} therefore bounds the mean TV distance from uniform by a quantity that decays exponentially in depth for fixed $\nu>0$. Nonunital noise can partially offset this suppression by generating additional Pauli components from identity factors.

\medskip

\begin{figure}[!t]
\centering
\begin{tikzpicture}[x=1cm,y=1cm,font=\footnotesize,>=Latex,
  wire/.style={draw=black,line width=.55pt},
  block/.style={draw=black,fill=white,line width=.7pt},
  channel/.style={block}]
\path (0,0) -- (8.45,0);
\node[anchor=west,inner sep=0pt,font=\normalsize] at (0,4.95) {(a) Supplied circuit};
\node[anchor=west,inner sep=0pt,font=\normalsize] at (0,1.72) {(b) Reference circuit};
\foreach \y in {2.90,3.42,3.94}{
  \node[anchor=east,inner xsep=1pt] at (.50,\y) {$\ket0$};
  \draw[wire] (.50,\y)--(2.46,\y);
}
\draw[block] (.70,2.70) rectangle (2.26,4.14);
\node[align=center] at (1.48,3.42) {First $k-1$\\noisy layers};
\draw[block] (2.46,2.70) rectangle (3.06,4.14);
\node at (2.76,3.42) {$U_k$};
\node[anchor=south,inner sep=1pt] at (3.27,4.34) {cut before noise};
\node[anchor=north,inner sep=1pt] at (3.27,2.51) {$\sigma_k$};
\node[align=center] at (.93,.35) {Replace $\sigma_k$\\at the cut};
\draw[->,wire] (1.79,.35)--(2.11,.35);
\draw[block,fill=white] (2.16,-.37) rectangle (3.06,1.07);
\node at (2.61,.35) {$I/2^n$};
\foreach \yc in {3.42,.35}{
  \begin{scope}[yshift=\yc cm]
    \foreach \y in {-.52,0,.52}{
      \draw[wire] (3.06,\y)--(7.47,\y);
      \begin{scope}[shift={(7.47,\y)}]
        \draw[wire,fill=white] (-.215,-.15) rectangle (.215,.15);
        \draw[wire] (-.145,-.055) arc[start angle=160,end angle=20,radius=.154cm];
        \draw[wire,-{Latex[length=.85mm,width=.60mm]}] (0,-.10)--(.105,.118);
      \end{scope}
    }
    \draw[densely dashed] (3.27,-.89)--(3.27,.89);
    \draw[channel] (3.46,-.72) rectangle (4.49,.72);
    \node at (3.975,0) {$\mathcal N^{\otimes n}$};
    \draw[block] (4.84,-.72) rectangle (6.94,.72);
    \node[align=center] at (5.89,0) {Last $\ell$ layers\\[2pt]$C_{\rm suf}$};
  \end{scope}
}
\node[anchor=west] at (7.73,3.42) {$P_C$};
\node[anchor=west] at (7.73,.35) {$R_C^{(\ell)}$};
\node[anchor=north,inner sep=1pt] at (4.665,-.51) {$\tau_{\mathcal N}^{\otimes n}$};
\end{tikzpicture}
\caption{The supplied and reference circuits share the last $\ell$ layers $C_{\rm suf}$. (a) In the supplied circuit the state at the cut is $\sigma_k=U_k\rho_{k-1}U_k^\dagger$. (b) Replacing $\sigma_k$ by $I/2^n$ just before the noise in layer $k$ prepares the known product input $\tau_{\mathcal N}^{\otimes n}$ for $C_{\rm suf}$, yielding $R_C^{(\ell)}$.}
\label{fig:prefix-forgetting}
\end{figure}
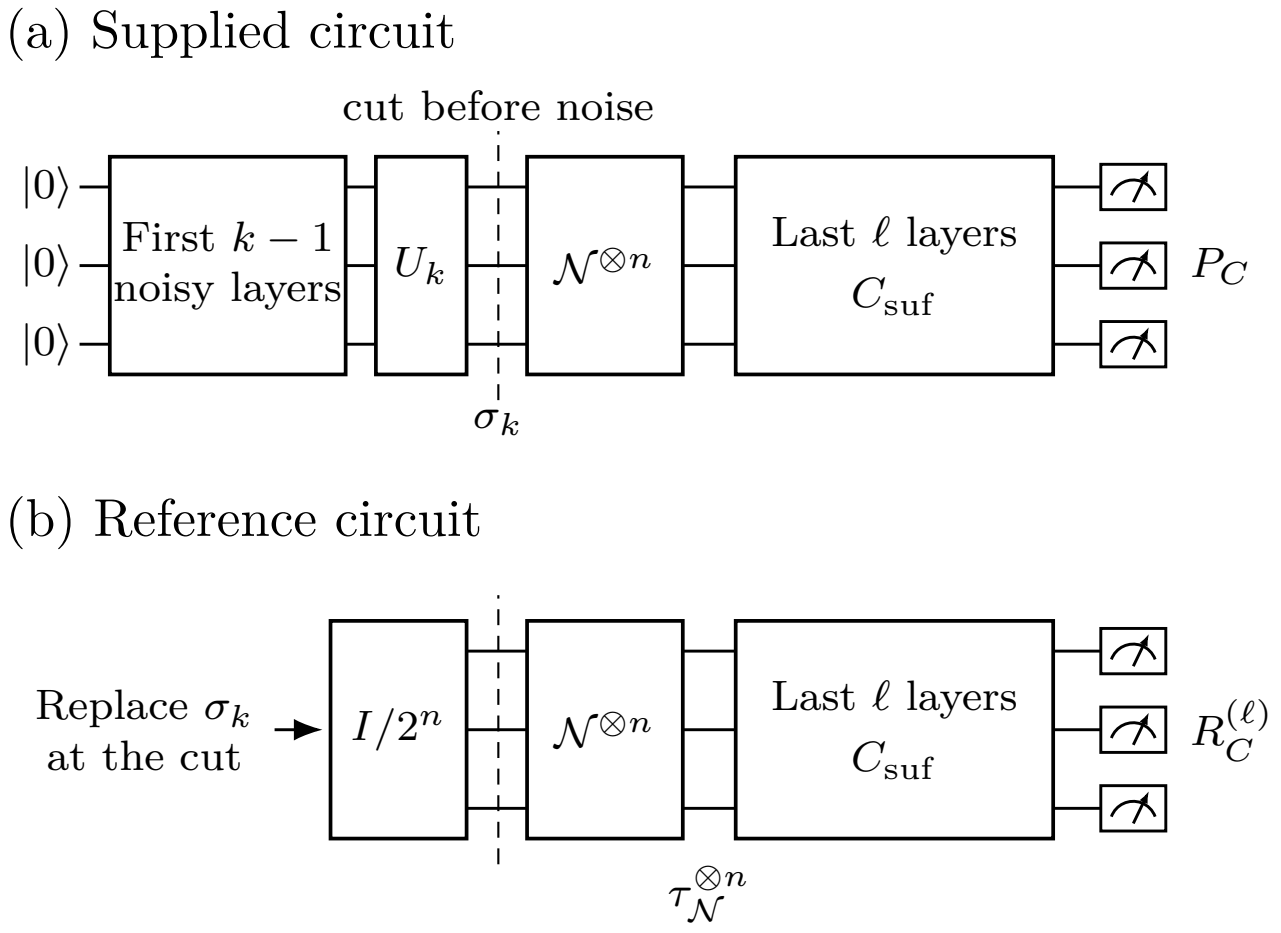

We now apply Theorem~\ref{thm:general-forgetting} to ask when the last $\ell$ layers of a depth-$d$ circuit suffice to approximate its output. Write $k\equiv d-\ell\ge1$ and denote the last $\ell$ layers by $C_{\rm suf}$. Condition on the first $k-1$ layers and apply the theorem to the remaining $\ell+1$ layers, comparing the actual input $\rho_{k-1}$ with $I/2^n$. The gate layer $U_k$ leaves $I/2^n$ unchanged, and the noise that follows prepares $\tau_{\mathcal N}^{\otimes n}$, where $\tau_{\mathcal N}\equiv\mathcal N(I/2)$ (Fig.~\ref{fig:prefix-forgetting}). Thus the reference distribution is obtained by running just the last $\ell$ layers on this known product state,
\begin{equation}
 R_C^{(\ell)}\equiv P_{C_{\rm suf}}^{\tau_{\mathcal N}^{\otimes n}}.
 \label{eq:main-reference-conditional}
\end{equation}
The comparison involves $X_{\ell+1}(\rho_{k-1})$ and $D_\ell$. The bound depends on the mean purity at the cut, $p_{[n]}\equiv\E_C\Tr(\sigma_k^2)$, with $\sigma_k\equiv U_k\rho_{k-1}U_k^\dagger$. This is the purity of the state after the first $k-1$ noise layers, and its upper bound is controlled by the dissipation accumulated before the cut (Proposition~\ref{prop:partb-purity}).

For the 1D chain, the 2D grid and independent random perfect matchings, the noiseless collision bound~\cite{OptimalDepth2026}
\begin{align}
 \log X_j^\star\le \log 2+C_0 n e^{-c_0 j}\label{eq:main-noiseless-mixing}
\end{align}
holds with architecture-dependent constants $C_0,c_0>0$. Thus logarithmically many layers suffice to bring $X_\ell^\star$ close to $2$, while for small bias Proposition~\ref{prop:mix-noise} gives, over a logarithmic window, $D_\ell\le e^{O(nb^2)}$. We can therefore use the first bound in Eq.~\eqref{eq:main-input-collision} together with the purity at the cut.

For arbitrary matchings, $X_\ell^\star$ can remain exponentially large. We then use the second bound in Eq.~\eqref{eq:main-input-collision}. With constant dissipation, logarithmically many noise layers before the cut bring $2^np_{[n]}$ down to polynomial size. Dissipation in the suffix then suppresses this remaining factor through $D_\ell$ (Proposition~\ref{prop:arbitrary-forgetting}). Both arguments give the following bound on the error of replacing the prefix. Lemma~\ref{lem:uniform-forget} handles longer windows on the first three architectures.

\begin{corollary}[Forgetting the prefix]\label{thm:main-forgetting}
Consider a circuit with independent exact unitary $2$-design gates and any input independent of the circuit. Suppose $nb^2\le g\log n$ for fixed $g$. There are constants $L,c,C,\alpha>0$ independent of $\epsilon$ such that the following holds for sufficiently large $n$ and any $0<\epsilon<1/2$. On the chain, the grid or independent uniform perfect matchings, assume $\log(2/\epsilon)\le\alpha n$ and
\begin{align}
 d\ge c\log(n/\epsilon),\qquad nd\nu\ge C\log(2/\epsilon)
 \label{eq:architecture-dissipation}
\end{align}
For arbitrary matchings, it suffices to assume that $\nu$ is bounded below by a positive constant and $d\ge c\log(n/\epsilon)$. In either case, taking $\ell=\lceil L\log(n/\epsilon)\rceil<d$ gives
\begin{align}
 \E_C\TV(P_C,R_C^{(\ell)})\le\epsilon/2 .
 \label{eq:main-forgetting-bound}
\end{align}
\end{corollary}

The constants may depend on $g$, the architecture and, in this last case, the lower bound on $\nu$. The local graphs of Sec.~\ref{sec:geometric} obey the same bounds as the grid. Appendices~\ref{app:forgetting-proofs} and~\ref{app:architecture-estimates} give the proofs.

\medskip

For unital noise, forgetting the input amounts to convergence to uniformity because $R_C^{(\ell)}$ is uniform. By accounting for purity loss before the cut, Corollary~\ref{thm:main-forgetting} recovers the $nd\nu$ scale of Ref.~\cite{Dalzell2024} without requiring $\nu=O(1/n)$ on the chain, the grid or independent uniform perfect matchings. For nonunital noise, however, the circuit can forget its input even as the mean TV distance from uniform approaches one.

To see how this happens, consider independent uniform perfect matchings with Haar gates and pure amplitude damping of strength $\gamma=c\sqrt{(\log n)/n}$ for fixed $c>0$. Since $b=\gamma$ and $\nu=(4\gamma-\gamma^2)/3$, Corollary~\ref{thm:main-forgetting} applies at sufficiently large logarithmic depth. Yet the small bias on each qubit is detectable in the total Hamming weight. Averaging over the last gate layer gives $\mu\equiv\E_C P_C=\E_C R_C^{(\ell)}$, a product law with $\Pr(0)=(1+\gamma)/2$~\cite[Eq.~(89)]{Fefferman2024}. The mean Hamming weights under $\mu$ and $P_{\mathrm{unif}}$ differ by $n\gamma/2$, while both variances are at most $n/4$. Chebyshev's inequality at the midpoint of the two means and convexity give
\begin{align}
 \E_C\TV(P_C,P_{\mathrm{unif}})\ge\TV(\mu,P_{\mathrm{unif}})\ge 1-O(1/\log n).
\end{align}
The same bound holds for $R_C^{(\ell)}$.

This accumulated bias also prevents second-moment anticoncentration. %
{At this vanishing damping strength, the collision-probability bound of Ref.~\cite[Theorem~1]{Fefferman2024} gives}
\begin{align}
 2^n\E_C\sum_x P_C(x)^2\ge(1+\gamma^2)^n=n^{c^2+o(1)}.
\end{align}
The final damping step alone would suffice to produce this divergence. Crucially, second-moment anticoncentration fails \emph{even before the final damping step}. The bias from earlier layers survives the last round of Haar-random two-qubit gates (see Ref.~\cite[Sec.~XI]{Fefferman2024} for final single-qubit gates). To see this, let $P_C^\circ$ denote the output law before final damping. Averaging over the earlier gates leaves the last Haar gates with input $\tau_\gamma^{\otimes n}$, where $\tau_\gamma\equiv(I+\gamma Z)/2$. For this input the mean collision probability per pair is $[1+\Tr((\tau_\gamma^{\otimes 2})^2)]/5$. Convexity and independence across pairs give
\begin{align}
 2^n\E_C\sum_y P_C^\circ(y)^2
 &\ge\left(1+\frac{2\gamma^2+\gamma^4}{5}\right)^{n/2}\\
 &=n^{c^2/5+o(1)} .\label{eq:discussion-pre-readout}
\end{align}
Thus, treating the final damping step as a classical readout still leaves a distribution that fails to anticoncentrate. The circuit nevertheless forgets its input. The key distinction is that Theorem~\ref{thm:general-forgetting} uses anticoncentration of the \emph{noiseless} circuit~\eqref{eq:main-noiseless-mixing} to bound the influence of the early layers. We now show how to sample the retained circuit efficiently even in this regime.

\section{Sampling at small bias}\label{sec:algorithm-main}
Applying Corollary~\ref{thm:main-forgetting} with mean error budget $\epsilon\delta$ reduces the circuit, under its hypotheses, to $\ell=O(\log[n/(\epsilon\delta)])$ layers with a known product input. On a chain this already suffices. Each pure-state trajectory admits an MPS representation with bond dimension at most $4^\ell$~\cite{Vidal2003,Daley2014}, so we can sample the retained circuit exactly in polynomial time (Sec.~\ref{sec:chain-sampler}). On the grid and for random or arbitrary matchings, even logarithmically many layers can spread correlations over many qubits.

Here the form of the input matters. Each qubit starts in $\tau_{\mathcal N}=\mathcal N(I/2)$, so we can view the retained circuit as starting from the maximally mixed state just before the noise at the cut. Unitary gates preserve this state. Thus every nontrivial contribution to the Pauli expansion originates in the action of noise on the identity, either at the cut or later. We use the small bias of the noise to control these contributions even when the output is far from uniform.

\begin{theorem}[Efficient sampling at small bias]\label{thm:main-sampling}
Consider a circuit with independent exact unitary $2$-design gates, a pure product input and $nb^2\le g\log n$ for fixed $g$. For $0<\epsilon,\delta<1/2$, suppose
\begin{equation}
 nd\nu\ge C\log\frac{1}{\epsilon\delta}.\label{eq:main-sampling-dissipation}
\end{equation}
On the 1D chain at any depth, and on the 2D grid and independent uniform perfect matchings at depth $d\ge c\log[n/(\epsilon\delta)]$, a classical sampler uses $\poly(n,1/\epsilon,1/\delta)$ operations per circuit and satisfies
\begin{equation}
 \Pr_C\!\left[\TV(P_C,Q_C)\le\epsilon\right]\ge 1-\delta .
\end{equation}
For arbitrary matchings, including incomplete ones, the same guarantee holds at depth $d\ge c\log[n/(\epsilon\delta)]$ if $\nu$ is bounded below by a positive constant, without imposing Eq.~\eqref{eq:main-sampling-dissipation}. In this case $c$ and the polynomial exponents may depend on that lower bound.

The constants $c,C$ and the polynomial exponents are independent of $\epsilon$ and $\delta$.
\end{theorem}

The proof in Appendix~\ref{app:sampling-errors} also covers the local graphs of Sec.~\ref{sec:geometric}. For depolarization and amplitude damping in either order, $\nu=\Theta(p+\gamma)$ by Sec.~\ref{sec:model}, so the dissipation condition can be written in terms of $nd(p+\gamma)$ up to constant factors. In particular, no depolarizing component is required. Theorem~\ref{thm:main-sampling} applies directly to pure amplitude damping, which attains the minimum dissipation at fixed bias (Lemma~\ref{lem:bias-dissipation}). Thus, in the example following Corollary~\ref{thm:main-forgetting}, efficient classical sampling is possible even though the mean TV distance from uniform approaches one.

Whenever we retain only the last $\ell$ layers, the sampling error splits into two terms,
\begin{equation}
 \TV(P_C,Q_C)\le\TV(P_C,R_C^{(\ell)})+\TV(R_C^{(\ell)},Q_C).
 \label{eq:assembled-sampling-bound}
\end{equation}
Corollary~\ref{thm:main-forgetting} bounds the mean of the first term by $\epsilon\delta/2$. On the chain the second term vanishes, and for short circuits we can simulate all layers directly (Sec.~\ref{sec:chain-sampler}). For the other architectures, we show how to sample $R_C^{(\ell)}$ to mean TV error $\epsilon\delta/2$ by truncating its Pauli expansion.

\subsection{Truncating the Pauli expansion}
For depolarizing noise, the algorithm of Ref.~\cite{Aharonov2023} starts from a simple observation. Each nonidentity Pauli label picks up a damping factor every time it passes through the noise. Anticoncentration of the ideal output bounds the total squared weight of the ideal paths, and damping suppresses the contribution of long paths. This argument faces two difficulties in our setting.

First, when the noise strength decreases with $n$, damping alone can be too weak to justify a logarithmic cutoff. Second, nonunital noise can create a nonidentity label from the identity, since $\mathcal N(I)=I+\mathbf t\cdot\boldsymbol\sigma$. Paths involving such a creation have zero weight in the ideal circuit, so ideal anticoncentration gives no direct bound on their noisy weights. In the amplitude damping example of Sec.~\ref{sec:memory-main}, the ideal circuit anticoncentrates while the noisy collision moment diverges even before the final damping step [Eq.~\eqref{eq:discussion-pre-readout}].

For the reference circuit, we can track these creations starting from the identity at the cut. Each creation contributes a factor $b^2$ to the second moment after averaging over the gates and summing over Pauli axes. Its effect on the measurement also depends on how many layers remain. The gates can spread a label to other sites, and a Pauli string supported on $s$ sites at readout contributes only a fraction $3^{-s}$ of its squared weight after averaging over the local Pauli directions.

For a general channel, measuring $Z$ after the last noise step is equivalent to a projective measurement before that step followed by classical postprocessing [Eq.~\eqref{eq:readout-kernel}]. The measurement basis diagonalizes $\mathcal N^\dagger(Z)$ and need not be the computational basis. Let $R_C^\circ$ denote the distribution of these projective outcomes for the reference circuit. We expand its likelihood ratio relative to uniform as
\begin{align}
 \bar R_C(x)\equiv2^n R_C^\circ(x)=\sum_\pi a_\pi(C,x).
\end{align}
A path $\pi$ specifies the Pauli labels entering and leaving each gate. On the grid we count the distinct qubits visited by nonidentity labels. A path can revisit a small region many times, and we can sum all such paths by simulating that region. For both random and arbitrary matchings, a single qubit can interact with many different partners. We instead count active gates, those with a nonidentity input on at least one wire. Denote the resulting set of qubits or gates by $F(\pi)$.

Let $\widehat R_K$ retain the paths with $|F(\pi)|\le K$. Distinct paths are orthogonal on averaging over the gates~\cite{Aharonov2023}, so the squared error is the sum of the discarded squared weights. Propositions~\ref{prop:partc-log} and~\ref{prop:full-active} give, for a constant $r>1$ and $K\le n/10$,
\begin{align}
 \|\bar R_C-\widehat R_K\|_2^2\le r^{-K}e^{O(nb^2+\ell)} .\label{eq:main-path-tail}
\end{align}
Here the norm averages over $C$ and uniform $x$. To see why the exponent matters, suppose we count each possible creation equally at all $n$ sites in all $\ell$ rounds. This gives a factor $e^{n\ell b^2}$. When both $nb^2$ and $\ell$ are of order $\log n$, this estimate requires a cutoff of order $\log^2 n$ even for fixed accuracy.

On the grid and for random matchings, earlier creations have more time to spread and hence contribute less to the readout on average. We exploit this by applying Cauchy--Schwarz to separate path counting from the readout estimate. We give earlier creations less weight in the count and compensate with more weight in the readout, where noiseless mixing controls the extra cost. This reduces the exponent from $n\ell b^2$ to $O(nb^2+\ell)$ in Eq.~\eqref{eq:main-path-tail}, bringing the required cutoff down from quadratic to linear in $\log n$ at fixed accuracy (Proposition~\ref{prop:partc-log}).

For arbitrary matchings we cannot rely on spreading. Instead, each active gate has at least one nonidentity input. With constant dissipation, we can assign a factor $r>1$ to each active gate and still retain enough dissipation to bound the weighted second moment by $e^{O(nb^2)}$ for every schedule.

Since $nb^2=O(\log n)$ and $\ell=O(\log[n/(\epsilon\delta)])$, a cutoff $K=O(\log[n/(\epsilon\delta)])$ suffices for root mean square error $\epsilon\delta$. For $K>n/10$, direct simulation already costs $2^{O(K)}$ per layer.

\subsection{Efficient classical sampling}\label{sec:likelihood-main}
To sample one bit at a time, we need the marginal $q(s)$ of $q(x)\equiv2^{-n}\widehat R_K(C,x)$ for each prefix $s$ encountered by the sampler. Even on the grid, enumerating all sets of up to $K$ qubits would cost $n^{O(K)}$, giving only a quasipolynomial bound at logarithmic cutoff. We use M\"obius inversion to reduce the cost per marginal to $\poly(n,\ell)2^{O(K)}$ (Proposition~\ref{prop:partc-computing}).

The key is to organize the sets $F(\pi)$ on a bounded-degree graph. On the grid we join neighboring qubits, while for random and arbitrary matchings we join consecutive gates on each wire. For a fixed prefix, the input and measurement factor over qubits, so the path sum confined to any vertex set factors over its connected components. Following Ref.~\cite{PatelRegts2017}, we exploit this factorization to reconstruct the entire marginal, including contributions from disconnected supports, using only path sums on subsets of connected sets of size at most $K$. A bounded-degree graph with $N$ vertices has at most $N\,2^{O(K)}$ such connected sets, each with at most $2^K$ subsets. Since $N=n$ on the grid and $N=O(n\ell)$ for matchings, the resulting cost is polynomial at our logarithmic cutoff.

The identity path gives $q$ total mass one, since every other contributing path ends in a traceless Pauli and sums to zero over the outcomes. Truncation can nevertheless make individual entries negative. Using the sequential sampling rule of Ref.~\cite[Sec.~3.2]{Bremner2017}, we start with the empty prefix and append bit $y$ to $s$ with probability
\begin{align}
 \frac{q(sy)_+}{q(s0)_++q(s1)_+},\qquad t_+\equiv\max\{t,0\}.\label{eq:main-marginal-rule}
\end{align}
Every visited prefix has positive mass, so at least one child has positive mass. All marginals come from the same signed distribution $q$. A single approximation bound therefore controls the entire string without accumulating a separate error for each bit (Sec.~\ref{sec:sampling-cost}). Applying the common classical readout~\eqref{eq:readout-kernel} gives
\begin{align}
 \E_C\TV(R_C^{(\ell)},Q_C)\le\tfrac12\|\widehat R_K-\bar R_C\|_2 .\label{eq:main-marginal-guarantee}
\end{align}
This accounts for the remaining $\epsilon\delta/2$ in Eq.~\eqref{eq:assembled-sampling-bound} and proves Theorem~\ref{thm:main-sampling}.

Appendix~\ref{app:sampling-errors} gives two extensions for arbitrary matchings. At fixed accuracy and failure probability, a constant cutoff on visited qubits suffices for certain channels with vanishing dissipation (Corollary~\ref{cor:partc-fixed}). At constant dissipation and small bias, we can sample the full circuit at any depth if its noiseless normalized collision probability is polynomially bounded (Proposition~\ref{prop:full-active}). For constant depolarization this recovers the Haar case of Ref.~\cite{Aharonov2023} under ideal anticoncentration.

\section{Hardness at small dissipation}\label{sec:transition-overview}
Theorem~\ref{thm:main-sampling} gives a sufficient condition on $nd\nu$ for efficient classical sampling. We now derive two conditional hardness bounds for small $nd\nu$. For inverse-polynomial accuracy we assume the hardness of estimating an ideal output probability. For fixed accuracy we assume the hardness of ideal sampling itself.

We consider circuits of at most polynomial depth $d$ with independent Haar gates and input $\ket{0}^{\otimes n}$. We either fix a schedule with a perfect first matching or draw independent uniform perfect matchings. Both hardness assumptions concern the ideal ensemble at the same depth. For random matchings, hardness and mean TV error refer to the joint distribution of the schedule and gates. We use the mean TV error since the reduction below does not increase it. Any sampler satisfying Eq.~\eqref{eq:sampling-target} has $\E_C\TV(P_C,Q_C)\le\epsilon+\delta$ as $\TV\le1$.

\begin{theorem}[Hardness at small dissipation]\label{thm:main-transition}
\textup{(i) Inverse-polynomial accuracy.} Assume that the polynomial hierarchy does not collapse. Suppose that for some fixed inverse-polynomial $\epsilon_0,\delta_0$, estimating the ideal probability of $0^n$ to additive error $2^{-n}\epsilon_0$ with failure probability at most $\delta_0$ is average-case $\#\mathrm P$-hard (the specified-parameter version of Definition~6 of Ref.~\cite{Go2026}). Then, for every fixed $B>0$ there exists $a_B>0$ such that no polynomial-time classical sampler for the noisy ensemble achieves
\begin{align}
 \E_C\TV(P_C,Q_C)\le n^{-a_B} \quad\text{when}\quad nd\nu\le B\log n .
\end{align}
\textup{(ii) Fixed accuracy.} Suppose that for some fixed $\epsilon_{\rm h}>0$ no polynomial-time classical sampler for the ideal ensemble achieves mean TV error at most $\epsilon_{\rm h}$. Then, for every fixed $0<\epsilon<\epsilon_{\rm h}$ there exists $c_0>0$ such that no polynomial-time classical sampler for the noisy ensemble achieves
\begin{align}
 \E_C\TV(P_C,Q_C)\le\epsilon \quad\text{when}\quad nd\nu\le c_0 .
\end{align}
\end{theorem}

For sufficiently small $\nu$, a single call to a sampler for $\mathcal N$ simulates depolarizing noise of strength $p\le 3\nu/2$ without increasing the mean TV error (Proposition~\ref{prop:polar-reduction}). Inside the circuit, we absorb local rotations into the neighboring Haar gates without changing their distribution. Averaging over these rotations cancels the bias and equalizes the contraction along the three Bloch axes. At the last layer, it suffices to reproduce the measurement probabilities.

Part~(i) proceeds by extrapolating noisy output probabilities to zero noise~\cite{Go2026}.
For $p>0$, we add Pauli errors to access several noise strengths $p'\ge p$ for the same circuit and use Stockmeyer's algorithm to estimate the probability of $0^n$ at each strength.
Since the noise-dependent error amplification factor $e^{O(ndp)}$ is polynomial for $nd\nu\le B\log n$, inverse-polynomial precision suffices, with an exponent that may grow with $B$.
For $p=0$, Stockmeyer's algorithm directly yields an estimate of the ideal output probability.

Part~(ii) instead addresses the closeness of the noisy and ideal output distributions.
Depolarization leaves the circuit unchanged unless at least one qubit is replaced by the maximally mixed state, an event of probability at most $ndp$.
The mean TV error relative to the ideal output distribution is therefore at most $\epsilon+ndp\le\epsilon+3nd\nu/2$, which falls below $\epsilon_{\rm h}$ for sufficiently small $nd\nu$.
The detailed proofs of both parts are given in Appendix~\ref{sec:hardness-main}.

We now compare Theorems~\ref{thm:main-sampling} and~\ref{thm:main-transition} for the same error parameters $\epsilon$ and $\delta$ in Eq.~\eqref{eq:sampling-target}.
On the chain, the grid and random matchings, $nd\nu\ge C\log[1/(\epsilon\delta)]$ suffices for efficient sampling under the depth and bias conditions of Theorem~\ref{thm:main-sampling}.
At equality, the bias condition holds automatically in both cases below, since $nb^2\le n\nu^2=o(1)$ by Lemma~\ref{lem:bias-dissipation}.

For fixed $\epsilon$ and $\delta$, sampling is thus efficient once $nd\nu$ exceeds a constant.
Conversely, given an efficient sampler satisfying Eq.~\eqref{eq:sampling-target}, we could efficiently sample the ideal circuit with mean TV error at most $\epsilon+\delta+3nd\nu/2$ [Eq.~\eqref{eq:fixed-accuracy-overview}].
If $\epsilon+\delta<\epsilon_{\rm h}$, this contradicts the assumption of Theorem~\ref{thm:main-transition}(ii) for sufficiently small $nd\nu$.

When $\epsilon$ and $\delta$ are inverse polynomial, the right-hand side of Eq.~\eqref{eq:main-sampling-dissipation} grows as $\log n$.
Here the accuracy required for hardness depends on the coefficient of $\log n$.
Indeed, for any fixed $B>0$, Theorem~\ref{thm:main-transition}(i) rules out efficient sampling for $nd\nu\le B\log n$ if $\epsilon+\delta\le n^{-a_B}$.
At $nd\nu=B\log n$, Eq.~\eqref{eq:main-sampling-dissipation} may already guarantee efficient sampling at a coarser inverse-polynomial accuracy.

Thus, for these choices of $\epsilon$ and $\delta$ and under the corresponding assumptions of Theorem~\ref{thm:main-transition} at the same depth, we obtain the transition scales
\begin{subequations}
\begin{align}
 nd\nu&=\Theta(1) &&\text{for fixed }\epsilon,\delta,\\
 nd\nu&=\Theta(\log n) &&\text{for inverse-polynomial }\epsilon,\delta.
\end{align}
\end{subequations}
In particular, on the grid and for independent uniform perfect matchings, we take $d=\Theta(\log n)$ with $d\ge c\log[n/(\epsilon\delta)]$.
Under the same hardness assumptions, dividing by $nd$ gives $\nu=\Theta(1/(n\log n))$ for fixed accuracy and $\nu=\Theta(1/n)$ for inverse-polynomial accuracy [Fig.~\ref{fig:phase}(a)].
Note that this comparison excludes the chain at logarithmic depth, where even ideal sampling becomes efficient~\cite{MarkovShi2008}.

\section{Sampling at fixed noise}\label{sec:strong-overview}
For any fixed bias $b>0$, the small-bias condition $nb^2=O(\log n)$ of Sec.~\ref{sec:memory-main} eventually fails.
The difficulty is apparent even for $n$ independent bits with $\Pr(0)=(1+b)/2$, whose normalized collision probability grows exponentially as $(1+b^2)^n$.

A different approach tracks a mixture of product states by decomposing the noisy output of each gate~\cite{Harrow2003,Denzler2026}. For arbitrary two-qubit gates this works whenever $\mathcal N\otimes\mathcal N$ destroys the entanglement of every two-qubit input~\cite{Filippov2012,Filippov2018}.
Pure amplitude damping can preserve two-qubit entanglement for every $\gamma<1$~\cite{Filippov2012}. Appendix~\ref{app:ea} shows how this obstruction grows with the number of qubits.
In one dimension, Ref.~\cite{Pu2026} established efficient sampling for Haar-random circuits under sufficiently strong amplitude damping.

Here, we exploit local forgetting to obtain two sampling results.
First, on the alternating chain, we establish efficient sampling for any fixed channel with $\nu>0$.
We show that the mean TV error induced by resetting a single pair in the bulk decays exponentially with the number of subsequent layers.

On the 2D grid and arbitrary matchings, we trace measurements backward through the circuit. To quantify how strongly the final readout depends on the incoming state, consider a qubit with Bloch vector $\mathbf r$ just before the final noise. Then
\begin{equation}
 \Pr(0\mid\mathbf r)=\tfrac12(1+t_z+\mathbf v\cdot\mathbf r),
 \qquad \mathbf v\equiv T^{\mathsf T}\hat{\mathbf z},
 \label{eq:single-readout-prob}
\end{equation}
where $t_z\equiv\hat{\mathbf z}\cdot\mathbf t$. As $\mathbf r$ varies, this probability spans an interval of width $a\equiv\|\mathbf v\|_2$. We combine this readout sensitivity with the total squared contraction factor $\chi\equiv\|T\|_{\rm F}^2=3(1-\nu)$ as in Table~\ref{tab:prior},
\begin{equation}
 q_{\rm eff}=\max\{a,\sqrt{1+\chi}-1\}.
 \label{eq:effective-readout}
\end{equation}

\begin{theorem}[Sampling at fixed local noise]\label{thm:main-strong}
Let $\mathcal N$ be a fixed single-qubit channel and the input an efficiently specified product state. Draw the gates independently from exact unitary $2$-designs, including on unmatched sites. At every depth and for any $0<\epsilon,\delta<1/2$, a classical sampler given the circuit achieves TV error at most $\epsilon$ with probability at least $1-\delta$ over the circuit in time $\poly(n,d,1/\epsilon,1/\delta)$ in the following cases. The polynomial may depend on $\mathcal N$.
\begin{enumerate}
\item[\textup{(i)}] On the 1D chain, $\nu>0$.
\item[\textup{(ii)}] On the 2D grid, $q_{\rm eff}\le\gridSurvBound$ or $\nu\ge0.979013$.
\item[\textup{(iii)}] On any sequence of matchings, including incomplete ones, $q_{\rm eff}\le\matchSurvBound$ or $\nu\ge0.9925$.
\end{enumerate}
\end{theorem}

\begin{figure*}[t]
\centering
\begin{tikzpicture}[qxf,x=1cm,y=1cm]
\node[qxhead] at (0,4.38) {(a) Circuit with resets};
\node[qxhead] at (9.12,4.38) {(b) Cone of one reset};
\begin{scope}[shift={(.72,.78)},x=.273cm,y=.36cm,
keep/.style={draw=black,fill=qxSea!55,line width=.4pt},
skip/.style={draw=black,fill=white,line width=.4pt}]
\foreach \i in {0,...,25}{\draw[draw=black!55,line width=.4pt] (\i,-.51)--(\i,7.54);}
\foreach \j in {0,...,7}{
  \pgfmathtruncatemacro{\offset}{mod(\j,2)}
  \foreach \i in {0,2,...,24}{
    \pgfmathtruncatemacro{\leftsite}{\i+\offset}
    \ifnum\leftsite<25
       \pgfmathtruncatemacro{\iskept}{(\j>=5)||(\leftsite<7)||(\leftsite>17)}
       \ifnum\iskept=1
         \path[keep] (\leftsite-.31,\j-.28) rectangle ++(1.62,.56);
       \else
         \path[skip] (\leftsite-.31,\j-.28) rectangle ++(1.62,.56);
       \fi
    \fi
  }
  \ifnum\offset=1
   \foreach\i in {0,25}{\path[keep] (\i-.31,\j-.28) rectangle ++(.62,.56);}
  \fi
}
\foreach \x/\y/\lbl in {-.31/6.31/keep,6.69/18.31/reset,18.69/25.31/keep}{
 \draw[line width=.5pt] (\x,-.7)--(\x,-.9)--(\y,-.9)--(\y,-.7);
 \node[anchor=north] at ({(\x+\y)/2},-.95) {\lbl};
}
\draw[qxa,fill=qxGold] (7.59,3.62) rectangle ++(1.82,.76);
\node[inner sep=0pt,font=\scriptsize] at (8.5,4) {$A$};
\foreach \j/\leftsite in {4/6,4/10,5/5,5/7,5/9,5/11,6/4,6/6,6/8,6/10,6/12}{
 \draw[draw=qxBlue!80!black,line width=1.2pt] (\leftsite-.31,\j-.28) rectangle ++(1.62,.56);
}
\draw[line width=.55pt,->] (-1.39,-.36)--(-1.39,7.36) node[midway,below,rotate=-90] {time};
\draw[line width=.55pt] (25.83,7.31)--(26.3,7.31)--(26.3,4.67)--(25.83,4.67);
\node[anchor=west] at (26.38,6) {$\ell$};
\draw[line width=.55pt] (25.83,4.33)--(26.3,4.33)--(26.3,-.31)--(25.83,-.31);
\node[anchor=west] at (26.38,2) {$d-\ell$};
\foreach \x/\y in {-.31/6.31,18.69/25.31}{
 \draw[line width=.5pt] (\x,7.72)--(\x,7.92)--(\y,7.92)--(\y,7.72);
 \node[anchor=south] at ({(\x+\y)/2},7.97) {$\ell+2m+2$};
}
\draw[densely dashed,line width=.55pt] (-.53,4.5)--(25.52,4.5);
\end{scope}
\begin{scope}[shift={(9.98,.65)},x=.66cm,y=1cm]
\foreach \k in {1,2,3}{
 \pgfmathtruncatemacro{\nlast}{\k+1}
 \foreach \j in {0,...,\nlast}{
   \pgfmathsetmacro{\xc}{4.5+2*\j-\k-1}
   \pgfmathsetmacro{\yc}{\k-1}
   \foreach\side in {-.5,.5}{\draw[qxw] (\xc+\side,\yc-.51)--(\xc+\side,\yc+.5);}
   \pgfmathtruncatemacro{\outergate}{(\j==0)||(\j==\nlast)}
   \ifnum\outergate=1
     \path[draw=black,fill=black!12,line width=.7pt] (\xc-.79,\yc-.19) rectangle ++(1.58,.38);
   \else
     \ifnum\k=1
        \path[qxa,fill=qxGold] (\xc-.79,\yc-.19) rectangle ++(1.58,.38);
        \node at (\xc,\yc) {$A$};
     \else
        \path[qxb,fill=qxBlue!45] (\xc-.79,\yc-.19) rectangle ++(1.58,.38);
     \fi
   \fi
 }
 \node[anchor=east,qxl] at (-.54,\k-1) {$k=\k$};
}
\foreach \i in {4,5}{\draw[draw=qxBlue,line width=1.1pt] (\i,.2)--(\i,.8);}
\foreach \i in {3,...,6}{\draw[draw=qxBlue,line width=1.1pt] (\i,1.2)--(\i,1.8);}
\foreach \i in {2,...,7}{\draw[draw=qxBlue,line width=1.1pt] (\i,2.2)--(\i,2.68);
\fill[qxBlue] (\i,2.68) circle[radius=1.45pt];}
\draw[line width=.55pt] (1.76,2.79)--(1.76,2.88)--(7.24,2.88)--(7.24,2.79);
\node[anchor=south] at (4.5,2.95) {$2\ell$ sites reachable from $A$};
\end{scope}
\end{tikzpicture}
\caption{Forgetting on a chain, drawn for $\ell=3$ with time running upward. (a) Each block is a gate followed by noise. The supplied gates are kept in the last $\ell$ layers and in a strip at each end (teal). All other pairs are reset to $I/4$ before their gates (white) and leave their blocks in the state $\tau_{\mathcal N}^{\otimes2}$, so only the teal blocks have to be simulated. (b) The change caused by resetting one pair $A$ spreads along the blue wires for $\ell$ layers ($k=1,\dots,\ell$), and the cone used in the proof adds $m$ further gates on each side as a margin (gray, $m=1$ here). This cone is outlined in (a), where $A$ lies at the left edge of the reset region and the strip of $\ell+2m+2$ sites leaves room for it.}
\label{fig:reset-cone}
\end{figure*}
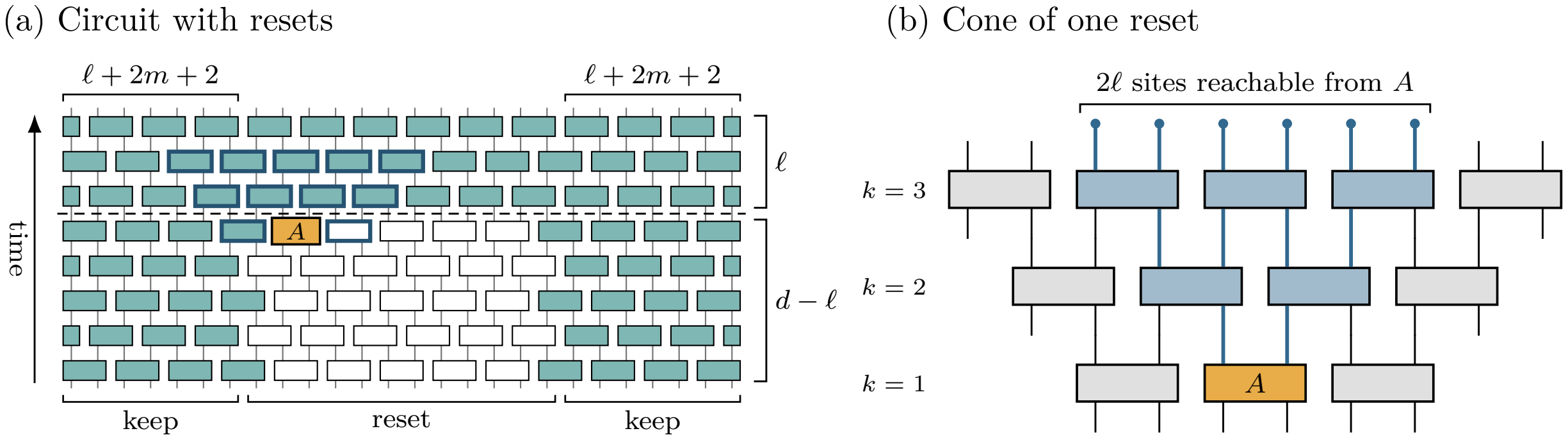

In parts (ii) and (iii), the bound on $\nu$ alone holds for every readout axis. The other condition uses the actual axis in Eq.~\eqref{eq:single-readout-prob}. A simpler sufficient condition uses only the measured bias. Positivity gives $a\le1-|t_z|$, and Lemma~\ref{lem:bias-dissipation} gives $\sqrt{1+\chi}-1\le1-b$. Hence $q_{\rm eff}\le1-|t_z|$.

\noindent\emph{Amplitude damping and depolarization.}
For damping along the measurement axis and depolarization in either order, put $q\equiv(1-p)(1-\gamma)$. Then
\begin{equation}
 a=q,\qquad \chi=2(1-p)q+q^2\le q(2+q).
 \label{eq:ad-readout}
\end{equation}
Our sampler needs no depolarization once
$\gamma\ge\gridPureBound$ on the grid or
$\gamma\ge\matchPureBound$ on arbitrary matchings.

Appendices~\ref{app:strong-details} and~\ref{app:fixed-beyond} prove part (i) and parts (ii)--(iii), respectively.

\subsection{Sampling on the one-dimensional chain}\label{sec:contraction-main}\label{sec:chain-sampling-main}
\noindent\emph{Forgetting a single pair.}
The difficulty illustrated by the independent-bit example above also arises in the global comparison of Sec.~\ref{sec:memory-main}. There we replaced the state of all $n$ qubits at the cut with the maximally mixed state. For fixed nonunital noise, the resulting bound contains a bias-dependent factor that can grow exponentially in $n$ and overwhelm the suppression from logarithmically many noise layers. To avoid this cost, we replace one pair at a time and exploit the limited spread of its influence in one dimension.

Averaging over the gate on a pair $A$ transforms the joint state $\rho$ into
\begin{equation}
 \frac{I_A}{4}\otimes\Tr_A\rho.
\end{equation}
We call this operation a \emph{reset}. It leaves the joint state of the remaining qubits unchanged. After the noise, the pair supplies $\tau_{\mathcal N}^{\otimes 2}$ to the next layer.

The challenge is that $A$ may already be entangled with the rest of the chain. We must therefore control the effect of the reset on the \emph{full} output distribution, including correlations with distant qubits. In the Pauli expansion of the difference between the original and reset states, only strings acting nontrivially on $A$ survive. We show that the resulting error can be bounded using only Pauli weights within an enlarged forward light cone of $A$ [Fig.~\ref{fig:reset-cone}(b)].

The forward light cone grows by two sites per layer. Noise suppresses the contribution of the reset at each layer, while each new site brings additional Pauli components. We enlarge the cone by a constant margin on either side, giving the noise time to suppress these contributions before they reach the central region. Crucially, the relation between bias and dissipation in Lemma~\ref{lem:bias-dissipation} ensures that this suppression dominates the growth of the cone for every $\nu>0$. The mean effect of a single reset on the output distribution thus decays exponentially with the number of subsequent layers (Proposition~\ref{prop:single-reset-forgetting}).

In the first $d-\ell$ layers, we therefore reset every pair lying entirely outside two boundary strips of width $O(\ell)$ [Fig.~\ref{fig:reset-cone}(a)]. The strips ensure that the enlarged cone fits inside the chain. Let $C_{\rm r}$ denote the resulting circuit. Summing the errors of at most $nd/2$ resets gives (Corollary~\ref{cor:chain-resets})
\begin{equation}
 \E_C\TV(P_C,P_{C_{\rm r}})=O(nd\,e^{-c\ell}).
 \label{eq:main-reset-error}
\end{equation}
Here $c>0$ and the implied constant depend only on the channel. For polynomial depth, choosing $\ell=O(\log[n/(\epsilon\delta)])$ makes this error at most $\epsilon\delta$.

\noindent\emph{Sampling after the resets.}
Before the last $\ell$ layers, we need only simulate the two boundary strips, each together with its adjacent site. This site is reset every other layer, cutting off correlations with the bulk. Each boundary region contains $O(\ell)$ qubits, so we can compute its density matrix directly. The state entering the last $\ell$ layers is therefore
\begin{equation}
 \rho_{\rm L}\otimes\tau_{\mathcal N}^{\otimes n_{\rm mid}}\otimes\rho_{\rm R},
 \label{eq:chain-cut-state}
\end{equation}
where $n_{\rm mid}$ is the number of sites between the two regions.

We can now use the MPS sampler of Sec.~\ref{sec:chain-sampler}. Since entanglement within the boundary regions contributes only a factor $2^{O(\ell)}$ to the initial bond dimension, we can still sample $P_{C_{\rm r}}$ exactly in polynomial time (Lemma~\ref{lem:chain-reset-sampling}). The resets are therefore the only source of error.

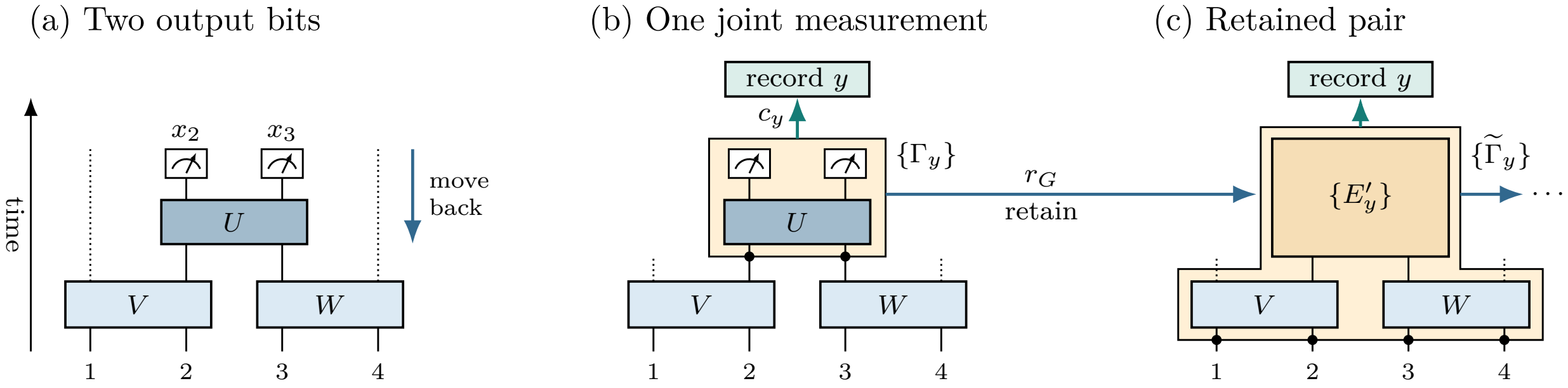
\begin{figure*}[t]
\centering
\begin{tikzpicture}[qxf,x=1cm,y=1cm]
\node[qxhead] at (0,4.42) {(a) Two output bits};
\node[qxhead] at (5.84,4.42) {(b) One joint measurement};
\node[qxhead] at (11.72,4.42) {(c) Retained pair};
\begin{scope}[shift={(6.52,.20)},y=1cm]
  \path[draw=black,line width=.55pt,fill=qxSand] (.58,1.77) rectangle (2.42,3.00);
\end{scope}
\begin{scope}[shift={(12.39,.20)},y=1cm]
  \path[draw=black,line width=.55pt,fill=qxSand]
   (-.40,.90)--(3.40,.90)--(3.40,1.64)--(2.54,1.64)--(2.54,3.12)--(.46,3.12)--(.46,1.64)--(-.40,1.64)--cycle;
\end{scope}
\foreach \p in {0,1,2}{
 \begin{scope}[shift={({.65+5.87*\p},.20)},y=1cm]
 \foreach \x/\i in {0/1,1/2,2/3,3/4}{
  \node[qxl,anchor=north] at (\x,.72) {$\i$};
  \draw[qxw] (\x,.78)--(\x,1.03);
 }
 \foreach \x/\lab in {0/V,2/W}{
   \path[qxb] (\x-.26,1.03) rectangle ++(1.52,.48) node[pos=.5] {$\lab$};
 }
 \ifnum\p<2
   \foreach \x in {1,2}{
    \draw[qxw] (\x,1.51)--(\x,2.59);
    \begin{scope}[shift={(\x,2.74)},y=1cm]
     \draw[qxw,fill=white] (-.215,-.15) rectangle (.215,.15);
     \draw[qxw] (-.145,-.055) arc[start angle=160,end angle=20,radius=.154cm];
     \draw[qxw,-{Latex[length=.85mm,width=.60mm]}] (0,-.10)--(.105,.118);
    \end{scope}
   }
   \path[qxb,fill=qxBlue!45] (.74,1.90) rectangle ++(1.52,.46) node[pos=.5] {$U$};
 \else
   \foreach \x in {1,2}{\draw[qxw] (\x,1.51)--(\x,1.77);}
   \path[qxa,fill=qxGold!40] (.58,1.77) rectangle (2.42,3.00) node[pos=.5] {$\{E'_y\}$};
 \fi
 \ifnum\p>0
   \foreach \x in {0,3}{\draw[qxw,densely dotted] (\x,1.51)--(\x,1.76);}
   \draw[->,draw=qxSea,line width=.9pt] (1.5,{3.00+.12*(\p-1)})--(1.5,3.43);
   \node[qxt,minimum height=.36cm,minimum width=1.5cm,inner sep=1.5pt] at (1.5,3.62) {record $y$};
 \fi
 \end{scope}
}
\begin{scope}[shift={(.65,.20)},y=1cm]
  \foreach \x in {0,3}{\draw[qxw,densely dotted] (\x,1.51)--(\x,2.89);}
  \foreach \x/\lab in {1/2,2/3}{\node[anchor=south,inner sep=1.5pt] at (\x,2.92) {$x_{\lab}$};}
  \draw[->,draw=qxBlue,line width=.9pt] (3.36,2.89)--(3.36,1.90);
  \node[anchor=west,qxl,align=left] at (3.46,2.40) {move\\back};
  \draw[line width=.55pt,->] (-.62,.78)--(-.62,3.43) node[midway,below,rotate=-90] {time};
\end{scope}
\begin{scope}[shift={(6.52,.20)},y=1cm]
  \node[anchor=west,inner sep=1pt] at (2.48,2.82) {$\{\Gamma_y\}$};
  \foreach \x in {1,2}{\fill (\x,1.77) circle[radius=1.5pt];}
  \node[anchor=east,inner sep=1pt] at (1.42,3.21) {$c_y$};
  \draw[->,draw=qxBlue,line width=.9pt] (2.42,2.42)--(6.29,2.42)
        node[pos=.42,above] {$r_G$} node[pos=.42,below] {retain};
\end{scope}
\begin{scope}[shift={(12.39,.20)},y=1cm]
  \node[anchor=west,inner sep=1pt] at (2.60,2.86) {$\{\widetilde{\Gamma}_y\}$};
  \foreach \x in {0,1,2,3}{\fill (\x,.90) circle[radius=1.5pt];}
  \draw[->,draw=qxBlue,line width=.9pt] (2.54,2.42)--(3.20,2.42);
  \node[anchor=west,inner sep=1.5pt] at (3.22,2.42) {$\cdots$};
\end{scope}
\end{tikzpicture}
\caption{Deciding two output bits backward, with time running upward and noise not drawn. (a) The readouts $x_2$ and $x_3$ share the last gate $U$, the other bits being already recorded. (b) Together with $U$ and the noise before it, they act as one measurement $\{\Gamma_y\}$ on the two wires entering $U$ (dots), with four answers $y=(x_2,x_3)$. A single draw records $y$ with a state-independent probability $c_y$, or retains the pair with probability $r_G$ [Eq.~\eqref{eq:improved-backward-split}]. (c) A retained pair is left with the measurement $\{E'_y\}$, which becomes $\{\widetilde{\Gamma}_y\}$ on four wires when moved back through $V$ and $W$, and the draw is repeated for the same answers.}
\label{fig:backward-sampling}
\end{figure*}

\subsection{Sampling beyond one dimension}\label{sec:backward-draw-main}\label{sec:backward-main}
\noindent\emph{Deciding output bits jointly.}
The chain sampler ends with an exact simulation of the last $\ell$ layers. On the grid this step is no longer cheap, since a cut through these layers can cross $O(\sqrt n\,\ell)$ wires. We therefore start from the measurement and ask how much an output bit depends on the state before the last layer.

Consider amplitude damping with strength $\gamma$. If $\rho$ is the state of the qubit just before damping, then
\begin{equation}
 \Pr(0)=\gamma+(1-\gamma)\bra0\rho\ket0 .
\end{equation}
With probability $\gamma$, we can record zero immediately, without knowing $\rho$. Only with probability $1-\gamma$ do we need to measure the incoming qubit in the computational basis.

For any single-qubit noise channel, we can similarly isolate the part of each outcome probability that is independent of the incoming state. Minimizing Eq.~\eqref{eq:single-readout-prob} over all such states gives
\begin{equation}
 c_y\equiv\tfrac12[1+(-1)^y t_z-a],\qquad y=0,1 .
 \label{eq:readout-coin}
\end{equation}
We can therefore record $y$ immediately with probability $c_y$, without simulating the preceding circuit. These probabilities sum to $1-a$. If $a>0$, the remaining branch has probability $a$ and requires a measurement along $\mathbf v/a$.

The same idea extends to joint measurements. To decide several bits together, we keep the full single-qubit measurement effects until the first draw. We group outputs that share a gate and apply the decomposition to their joint measurement.

Consider two output bits $y=(x_2,x_3)$ sharing the last gate $U$ [Fig.~\ref{fig:backward-sampling}(a)]. Let $\Pi_x\equiv\mathcal N^\dagger(\proj{x})$ denote the measurement effect including the final noise. Before drawing either bit, we move both measurements backward through $U$ and the preceding noise to obtain
\begin{equation}
 \Gamma_y\equiv(\mathcal N^\dagger)^{\otimes 2}\!\left[U^\dagger(\Pi_{x_2}\otimes\Pi_{x_3})U\right].
 \label{eq:joint-backward-readout}
\end{equation}
These effects generally no longer factor into single-qubit operators. They form a joint measurement with four possible outcomes, each occurring with probability $\Tr(\rho\Gamma_y)$ on the earlier state $\rho$ [Fig.~\ref{fig:backward-sampling}(b)].

Any term $c_y I$ with $0\le c_y I\le\Gamma_y$ contributes a probability $c_y$ independent of $\rho$. Write
\begin{equation}
 \Gamma_y=c_y I+r_G E'_y,\qquad r_G\equiv1-\sum_y c_y .
 \label{eq:improved-backward-split}
\end{equation}
There are five choices in a single draw. The first four record $00,01,10,11$ with probabilities $c_{00},c_{01},c_{10},c_{11}$. The fifth, with probability $r_G$, records nothing and retains the pair for the next step. If $r_G>0$, the effects $E'_y$ are positive and sum to $I$, so they specify the measurement still to be made. %
In Fig.~\ref{fig:backward-sampling}(c), moving the measurement back through $V$ and $W$ spreads it from two wires to four, while the output bits remain the same. At each noise layer, we can again extract state-independent probabilities $c_y$ and try to record both bits before the measurement spreads further.

We repeat this step from the output toward the input. Each undecided bit starts in a group of its own. Whenever two groups reach the same gate we merge them, move their joint measurement back through the gates and the preceding noise, and make a single draw. At the first layer we evaluate the remaining measurements on disjoint parts of the product input. For every circuit, these exact draws reproduce $P_C$ (Lemma~\ref{lem:backward-exact}).

The number of output bits in a group grows only through mergers. As measurements spread backward, they have more opportunities to meet. Noise, however, weakens their dependence on the incoming state, making it less likely that a group survives long enough to merge repeatedly. This dependence is encoded in the traceless parts of the measurement effects, which control the retention probability (Lemma~\ref{lem:backward-retention}). The parameter $a$ controls these parts at the readout. At each earlier step the random gates spread their squared coefficients over the Pauli directions, so $\chi$ controls how much survives the noise. On the grid, groups have fewer opportunities to meet than on arbitrary matchings. This accounts for the different thresholds.

Under the conditions of Theorem~\ref{thm:main-strong}(ii)--(iii), the probability of a history decreases fast enough to sum over the possible mergers. For a fixed bit and step, let $m$ count the bits in its group and all retentions in the group's history, including those before mergers. If the bit has been recorded, set $m=0$. For every $M$,
\begin{equation}
 \Pr(m>M)\le C\,\xi^{-M},
 \label{eq:main-group-size}
\end{equation}
where the probability is over the gates and draws, with $C$ and $\xi>1$ independent of $n,d$ (Corollary~\ref{cor:backward-size}). Thus with high probability the sampler needs to process only logarithmically many bits jointly at a time. Ref.~\cite{Dunjko2026} groups bits with overlapping backward cones at fixed depth under independent readout flips. Here every noise layer offers a fresh chance to finish a group.

\medskip

\noindent\emph{Backward sampling.}
Even a small group can act on many wires. We therefore expand its measurement in Pauli strings. Terms that cross many gates on their nonidentity sites are repeatedly exposed to noise, which suppresses their contribution on average. We drop terms that cross more than $K$ such gates. To allow for the sampler's earlier draws, we control this error simultaneously for all possible group histories of size at most $M$ (Sec.~\ref{app:backward-runtime}).

The sampler returns a fixed string if a group exceeds size $M$. Each active gate generates at most four possible supports, so the number of terms per history is at most $\exp(O(M+K))$. Taking $M,K=O(\log[(1+nd)/(\epsilon\delta)])$ thus keeps the running time polynomial while bounding the combined mean TV error by $\epsilon\delta$ (Sec.~\ref{app:backward-assembly}).

\section{Discussion}\label{sec:discussion}

We studied how dissipation and bias affect the classical complexity of sampling from noisy random circuits. A gap between our two approaches remains even in one dimension. For amplitude damping with $\sqrt{(\log n)/n}\ll\gamma\ll 1$, the bias is too large for our global second-moment bound, while the decay rate in our local reset argument deteriorates as $\gamma$ vanishes. Can one combine these approaches to obtain a polynomial-time sampler throughout this intermediate regime?

Beyond one dimension, it remains open whether efficient sampling is possible at every depth on the grid and on random matchings for every fixed damping strength $0<\gamma<1$. On a chain, a spatial cut crosses only $O(\log n)$ gates in a logarithmic number of layers, allowing efficient simulation with matrix product states. A single layer can already couple $\Theta(\sqrt n)$ pairs across a straight cut on the grid or $\Theta(n)$ pairs across a fixed balanced cut on random matchings. Our backward sampler instead tracks which output bits must be decided jointly. For general noise the analysis balances the dependence of the final readout on its input and the contraction in earlier layers against the number of ways groups can merge. The resulting thresholds are sufficient conditions and may not be sharp.

For small bias and vanishing dissipation, can we extend the sampling guarantee at logarithmic depth to arbitrary matching schedules? It would also be useful to treat fixed entangling gates interleaved with random single-qubit rotations~\cite{Arute2019,Morvan2024}, as well as correlated or gate-dependent noise.

\medskip
\noindent \textit{Note added.} While completing this work, we became aware of a manuscript deposited on Hexagon~\cite{MeleHexagon2026} reporting some related results. Our results were obtained independently.

\begin{acknowledgments}
C.O. acknowledges support from the Ministry of Science and ICT (MSIT), Republic of Korea, through the National Research Foundation of Korea (NRF) under Grants No.~RS-2024-00431768 and No.~RS-2025-00515456 and the Institute of Information \& Communications Technology Planning \& Evaluation (IITP) under Grants No.~IITP-2025-RS-2025-02283189, No.~IITP-2025-RS-2025-02263264, and No.~IITP-2025-RS-2025-25464990. Y.L. acknowledges support from the Institute of Information \& Communications Technology Planning \& Evaluation (IITP) under Grants No.~IITP-2024-RS-2024-00437284.

The authors used generative AI tools, including GPT-6.3 Astra (OpenAI) and Claude Fable 5.2 (Anthropic), throughout this work to explore ideas, develop and check mathematical arguments, and prepare the manuscript. The authors take full responsibility for the content of this work.
\end{acknowledgments}

\bibliography{main}

\clearpage
\appendix
\setcounter{theorem}{0}
\renewcommand{\thetheorem}{\Alph{section}.\arabic{theorem}}
\makeatletter
\@addtoreset{theorem}{section}
\makeatother

\section{Bias and dissipation of a qubit channel}\label{app:forgetting-support}
\begin{lemma}\label{lem:bias-dissipation}
Let $\mathcal N$ be a qubit CPTP map with Bloch data $(T,\mathbf t)$, squared bias $\beta=\|\mathbf t\|_2^2$, and dissipation $\nu=1-\|T\|_{\rm F}^2/3$, where $\|\cdot\|_{\rm F}$ denotes the Frobenius norm. Then
\begin{align}
 \|T\|_{\rm op}^2\le1-\beta,\qquad
 \nu\ge\frac{4\sqrt\beta-\beta}{3}\ge\sqrt\beta .
 \label{eq:bias-dissipation-sharp}
\end{align}
Amplitude damping attains the lower bound on $\nu$.
\end{lemma}
\begin{proof}
For every unit Bloch vector $\mathbf v$, positivity gives $\|\mathbf t\pm T\mathbf v\|\le1$. Averaging the two squared norms proves the bound on $\|T\|_{\rm op}$.

Choose output axes so that $\mathbf t=b\hat{\mathbf z}$, where $b=\sqrt\beta$, and write $\mathbf r_x,\mathbf r_y,\mathbf r_z$ for the rows of $T$. The adjoint $\mathcal N^\dagger$ is unital and completely positive. Along the bias direction, $\mathcal N^\dagger(Z)=bI+\mathbf r_z\cdot\boldsymbol\sigma\le I$ gives $\|\mathbf r_z\|\le1-b$.

For the two transverse directions, take $A\equiv(X+iY)/2=\ket0\bra1$. Since $\mathcal N^\dagger(A)=(\mathbf r_x+i\mathbf r_y)\cdot\boldsymbol\sigma/2$, the Schwarz inequality for $\mathcal N^\dagger$ gives
\begin{align}
 \|\mathbf r_x\|^2+\|\mathbf r_y\|^2
 &=2\Tr[\mathcal N^\dagger(A^\dagger)\mathcal N^\dagger(A)]\\
 &\le 2\Tr\mathcal N^\dagger(A^\dagger A)=2(1-b),
\end{align}
where $A^\dagger A=(I-Z)/2$. Thus $\|T\|_{\rm F}^2\le (1-b)^2+2(1-b)$, or $3\nu\ge4b-b^2\ge3b$. Amplitude damping with $\gamma=b$ contracts the longitudinal component by $1-b$ and the transverse components by $\sqrt{1-b}$, attaining the lower bound on $\nu$ at fixed $b$.
\end{proof}

\section{Forgetting theorem}\label{app:forgetting-proofs}\label{sec:mixing}
We compare a depth-$\ell$ noisy random circuit with input $\rho$ to the same circuit with input $I/2^n$. The difference in the output probabilities is obtained by propagating the traceless Hermitian operator $\Delta\equiv\rho-I/2^n$. Throughout this appendix the input is independent of the circuit, and the gates are independent exact unitary $2$-designs. Expectations include the matching schedule when it consists of independent uniform perfect matchings.

We separate the last noise layer from the evolution. Measuring $Z$ after $\mathcal N$ is equivalent to a projective measurement along $v\equiv T^{\mathsf T}\hat{\mathbf z}$ before the noise, followed by a classical channel. For projective outcome $y=\pm1$, the reported sign $s=\pm1$ has probability
\begin{align}
 \mathcal K(s\mid y)\equiv\tfrac12[1+s(t_z+\|v\|_2 y)] .
 \label{eq:readout-kernel}
\end{align}
These are the eigenvalues of $\mathcal N^\dagger((I+sZ)/2)$. When $v=0$ any axis suffices. The same readout acts independently on every site of both circuits.

We compare the two distributions before the common classical readout~\eqref{eq:readout-kernel}. The evolution up to this projective measurement begins with a gate layer, followed by $\ell-1$ rounds of noise and gates. Denote the projective output distributions by $P_C^{\rho,\circ}$ and $P_C^{{\rm mix},\circ}$. The quantity of interest is
\begin{align}
 W_\ell^\circ(\rho)\equiv2^n\E_C\sum_y\big(P_C^{\rho,\circ}(y)-P_C^{{\rm mix},\circ}(y)\big)^2 .\label{eq:projective-output-difference}
\end{align}
Contractivity of TV distance under the common readout channel~\eqref{eq:readout-kernel}, followed by Cauchy--Schwarz, gives
\begin{equation}\label{eq:tv-projective-bound}
 4\E_C\!\left[\TV(P_C^\rho,P_C^{\rm mix})^2\right]\le W_\ell^\circ(\rho).
\end{equation}

\subsection{Pauli supports}\label{app:cut-and-suffix}\label{app:positive-support}\label{app:collision-observable}
Expand an $n$-qubit Hermitian operator in Pauli strings and group the squared coefficients by their support, the set of sites carrying a nonidentity Pauli. Write
\begin{align}
 \rho&=2^{-n}\sum_P s_P P,\qquad s_P\equiv\Tr(P\rho),\label{eq:pauli-state-expansion}\\
 w_A&\equiv\sum_{P:\,\mathrm{supp}(P)=A}\E s_P^2 .
 \label{eq:twirled-support-coefficients}
\end{align}
The expectation includes the gates applied so far. In particular, $w_\varnothing=(\Tr\rho)^2$, which is one for a density matrix and zero for a traceless difference of density matrices. The following second-moment identity explains why these weights suffice even when the noise singles out a preferred axis.

For a gate $U$ on $j=1,2$ qubits let $R_U(Q,P)\equiv2^{-j}\Tr(QUPU^\dagger)$. Conjugation fixes the identity. For nonidentity Pauli strings $P,P',Q,Q'$ the first moment vanishes and the second moment is~\cite{Collins2006,HarrowLow2009,Aharonov2023}
\begin{align}
 \E_U[R_U(Q,P)R_U(Q',P')]
 &=\frac{\delta_{PP'}\delta_{QQ'}}{4^j-1} .
 \label{eq:pauli-orth}
\end{align}

\begin{lemma}[Pauli support weights]\label{lem:support-weights}
Fix the support outside a gate on $i,j$. Write $w_i,w_j,w_{ij}$ for the weights on the three nonempty local supports. The gate leaves the empty local support unchanged and gives
\begin{align}
 (w'_i,w'_j,w'_{ij})=(w_i+w_j+w_{ij})(\tfrac15,\tfrac15,\tfrac35).
 \label{eq:profile-active-gate}
\end{align}
A one-qubit gate preserves the support. After a gate layer, noise on site $i$ updates the weights by
\begin{subequations}\label{eq:single-noise-coefficients}
\begin{align}
 w'_A&=u w_A+\beta w_{A\setminus\{i\}}, &&i\in A,\\
 w'_A&=w_A, &&i\notin A .
\end{align}
\end{subequations}
For a product basis measurement immediately after a gate layer, the normalized squared diagonal norm is
\begin{align}
 2^n\E\sum_y\langle y|\rho|y\rangle^2=\sum_A 3^{-|A|}w_A .
 \label{eq:collision-from-supports}
\end{align}
\end{lemma}
\begin{proof}
Condition on the operator entering a gate layer. Equation~\eqref{eq:pauli-orth} distributes the squared weight of each nonidentity pair input uniformly over the $15$ nonidentity outputs. Of these, $3$ act on $i$ alone, $3$ on $j$ alone and $9$ on both. Distinct output labels have zero cross moment, by the first moment when one label is the identity and by Eq.~\eqref{eq:pauli-orth} otherwise. The gates are independent and cover every site. Thus, after averaging also over the incoming state, all strings with the same support $A=\mathrm{supp}(P)$ have equal second moments and
\begin{align}
 \E[s_P s_{P'}]=\delta_{PP'}\,3^{-|A|}w_A .
 \label{eq:pauli-diagonal-moment}
\end{align}
This holds for any Hermitian input to the layer, including a traceless operator.

\medskip
On one site the noise acts by
\begin{align}
 \mathcal N(I)&=I+\mathbf t\cdot\boldsymbol\sigma, &
 \mathcal N(\sigma_b)&=\sum_a T_{ab}\sigma_a .
 \label{eq:pauli-noise-action}
\end{align}
An empty site can acquire a nonidentity label with total squared weight $\|\mathbf t\|^2=\beta$. We call this a birth. For amplitude damping, $\beta=\gamma^2$ is the square of the polarization created from $I/2$~\cite{Fefferman2024}. An occupied site contributes $\sum_{a,b}T_{ab}^2/3=u$, since its three input axes have equal weight. By Eq.~\eqref{eq:pauli-diagonal-moment} these contributions add without cross terms and factor over sites, giving Eq.~\eqref{eq:single-noise-coefficients} on each wire. Noise can create new cross terms, but the next gate layer again satisfies Eq.~\eqref{eq:pauli-diagonal-moment}.

\medskip
For a computational-basis measurement, orthogonality of the diagonal Paulis gives $2^n\sum_y\langle y|\rho|y\rangle^2=\sum_{P\in\{I,Z\}^{\otimes n}}s_P^2$. Exactly one of the $3^{|A|}$ strings on each support $A$ is diagonal. This proves Eq.~\eqref{eq:collision-from-supports}. Local changes of measurement basis preserve Eq.~\eqref{eq:pauli-diagonal-moment}.
\end{proof}

We now isolate the contribution of each support $A$ to the final collision moment. Consider the circuit just after a random gate layer, when Eq.~\eqref{eq:pauli-diagonal-moment} holds. If $s$ gate layers remain, the noise immediately after the current layer acts first. Each of the $s$ remaining gate layers is thus preceded by noise, and the last gate layer is followed directly by the projective measurement. We treat the final noise separately via Eq.~\eqref{eq:readout-kernel}.

By linearity of the updates in Lemma~\ref{lem:support-weights}, we can follow each support separately. Set the weight on $A$ to one and all other weights to zero. Denote the resulting contribution at readout by $b_A$, and the corresponding contribution with all intervening noise removed by $b_A^0$. For arbitrary incoming weights $w_A$, the collision moment is therefore $\sum_A w_A b_A$.

Expanding the updates gives a sum over histories. A history $h$ records the sites of all births at each noise layer and the output support of each gate. If its final support is $T(h)$, only one of the $3^{|T(h)|}$ Pauli strings on that support contributes in the computational basis. Hence
\begin{align}
 b_A=\sum_{h\ {\rm from}\ A} w(h)\,3^{-|T(h)|}.\label{eq:readout-history-sum}
\end{align}
Here $w(h)$ is the product of the gate transition probabilities, a factor $u$ for each occupied site at each noise layer and a factor $\beta$ for each birth. For random matchings we average this sum over the remaining matchings.

\subsection{Purity profiles}\label{app:one-profile}
The factor $3^{-|A|}$ in Eq.~\eqref{eq:collision-from-supports} has a simple probabilistic interpretation. If we include each site in $J_0$ independently with probability $1/3$, then $3^{-|A|}=\Pr(A\subseteq J_0)$. Thus, for a product basis measurement immediately after a gate layer, the output probabilities $p(y)\equiv\langle y|\rho|y\rangle$ satisfy
\begin{align}
 2^n\E\sum_y p(y)^2
 &=\sum_A 3^{-|A|}w_A\\
 &=\E_{J_0}\sum_{A\subseteq J_0}w_A.\label{eq:collision-random-profile}
\end{align}
The inner sum collects all Pauli weights supported within $J_0$. For any subsystem $J$, this sum is precisely its normalized purity, averaged over the circuit. We therefore define the purity profile
\begin{equation}
 Q_J\equiv\sum_{A\subseteq J}w_A=2^{|J|}\E\Tr(\rho_J^2),\qquad J\subseteq[n].
 \label{eq:profile-state}
\end{equation}
Indeed, the partial trace retains exactly the Pauli strings supported within $J$, and the equality follows from Pauli orthogonality. Thus the normalized collision probability in Eq.~\eqref{eq:collision-random-profile} is $\E_{J_0}Q_{J_0}$.

For $\Delta=\rho-I/2^n$, subtracting $I/2^n$ removes only the identity Pauli coefficient. Since $w_\varnothing=1$ for $\rho$ and $\varnothing\subseteq J$ for every $J$, we obtain
\begin{align}
    Q_J^\Delta\equiv\sum_{\substack{A\subseteq J\\ A\ne\varnothing}}w_A=2^{|J|}\Tr(\rho_J^2)-1.
\end{align}

To trace a measurement backward, we need the entries of the incoming profile that determine each outgoing entry.

\begin{lemma}[Profile rules]\label{lem:profile-rules}
Let $G_{ij}$ and $N_i$ act on profiles by a gate on $\{i,j\}$ and noise on $i$, respectively. Up to interchanging $i$ and $j$ in the gate rule, the only nontrivial updates are
\begin{align}
 (G_{ij}Q)_J&=\tfrac45 Q_{J\setminus\{i\}}+\tfrac15 Q_{J\cup\{j\}}
      \quad(i\in J,\ j\notin J),\label{eq:profile-rules}\\
 (N_i Q)_J&=u Q_J+(\nu+\beta)Q_{J\setminus\{i\}}
      \quad(i\in J).
 \label{eq:noise-profile-rule}
\end{align}
All other entries are unchanged. Both maps preserve entrywise inequalities, and $G_{ij}$ is stochastic.
\end{lemma}
\begin{proof}
By Eq.~\eqref{eq:single-noise-coefficients}, only supports containing $i$ can change weight.
If $i\notin J$, every weight in $Q_J$ is unchanged. If $i\in J$, the supports in $J$ that avoid $i$ have total weight $Q_{J\setminus\{i\}}$. Each such support contributes both before and after adding $i$, while a support containing $i$ is attenuated by $u$. Hence
\begin{align}
 Q'_J&=(1+\beta)Q_{J\setminus\{i\}}+u(Q_J-Q_{J\setminus\{i\}})\\
 &=uQ_J+(\nu+\beta)Q_{J\setminus\{i\}}.
\end{align}

\medskip
A gate on $\{i,j\}$ can change $Q_J$ only if the pair crosses $J$. Suppose $i\in J$ and $j\notin J$. Supports avoiding the pair contribute $Q_{J\setminus\{i\}}$ as before. Among supports contained in $J\cup\{j\}$, those meeting the pair have total weight
\begin{align}
 Q_{J\cup\{j\}}-Q_{J\setminus\{i\}} .
\end{align}
Exactly one fifth of this weight contributes to the updated profile on $J$, since the only allowed nonempty output on the pair is $\{i\}$ [Eq.~\eqref{eq:profile-active-gate}]. Thus
\begin{align}
 Q'_J&=Q_{J\setminus\{i\}}+\tfrac15(Q_{J\cup\{j\}}-Q_{J\setminus\{i\}})\\
 &=\tfrac45 Q_{J\setminus\{i\}}+\tfrac15 Q_{J\cup\{j\}}.
\end{align}
A one-qubit gate preserves every support. Both rules have nonnegative coefficients, and the gate coefficients sum to one.
\end{proof}

Write $G_t$ and $N$ for the updates of a full gate layer and noise layer. With independent random matchings, $G_t$ includes the average over that layer's matching. Number the remaining $s$ gate layers in chronological order and define
\begin{align}
 L&\equiv G_s N\cdots G_1N, & L^0&\equiv G_s\cdots G_1 .
\end{align}
A unit weight on $A$ has profile $(h_A)_J\equiv\one\{A\subseteq J\}$. Applying Eq.~\eqref{eq:collision-random-profile} to the output profiles gives
\begin{align}
 b_A&=\E_{J_0}(Lh_A)_{J_0}, & b_A^0&=\E_{J_0}(L^0h_A)_{J_0} .
 \label{eq:profile-readout}
\end{align}
These identities include $s=0$, when both maps are the identity.

\subsection{The reverse swap process}\label{app:reverse-set}
To evaluate $(LQ)_{J_0}$, start at the measurement and read the updates from the last gate layer back to the input. For a gate on a pair crossing the current set $J$, with $i\in J$ and $j\notin J$, Eq.~\eqref{eq:profile-rules} asks for one of two earlier entries of the profile. Remove $i$ with probability $4/5$ or add $j$ with probability $1/5$. Pairs lying entirely inside or outside $J$ leave it unchanged. The choices on disjoint crossing pairs are independent. These are the identity and swap updates of Ref.~\cite[Appendix~B.4]{DalzellAC2022}, applied in reverse circuit order. Indeed, the purity in Eq.~\eqref{eq:profile-state} is the expectation of the operator that swaps two copies on $J$~\cite{Nahum2018,Zhou2019,HunterJones2019,Napp2022}.

The noise rule~\eqref{eq:noise-profile-rule} also reads backward. For $i\in J$ it assigns weights $u$ and $\nu+\beta$ to $J$ and $J\setminus\{i\}$. Their sum is $1+\beta$, so we keep these weights explicit.

For the noiseless circuit, the updates are stochastic. Consider any $s$ consecutive gate layers ending at the readout. The incoming profile $Q$ already accounts for all earlier layers. We number the gate layers forward in time, from $G_1$ to $G_s$, and trace the sets backward from $J_0$ at the readout to $J_s$ at the input of this window. Conditioning on the successive sets gives
\begin{align}
 \E_{J_0}\big[(G_s\cdots G_1 Q)_{J_0}\big]=\E\,Q_{J_s} .
 \label{eq:reverse-profile-expectation}
\end{align}
The expectation on the right is over the initial set $J_0$, the random choices at each crossing, and any random matchings. Thus the measurement selects a random subsystem at the start of the window. A support contributes precisely when this subsystem contains it.

\begin{lemma}[Reverse set]\label{lem:reverse-set}
For $s\ge1$, recall that $X_s^\star$ is the maximum of $X_s(\rho)$ over all input states. Every pure product input attains this maximum.

(a) For the noiseless window,
\begin{align}
 b_A^0&=\Pr(A\subseteq J_s), & X_s^\star&=\max_\rho X_s(\rho)=\E\,2^{|J_s|}=\sum_A b_A^0 .
 \label{eq:reverse-gate-readout}
\end{align}
(b) For $A\subseteq A'$, $b_{A'}^0\le b_A^0$. Also $b_A^0\ge(3\cdot5^s)^{-|A|}$.

(c) With one noise layer immediately before the window, the readout weight of $A$ is
\begin{align}
 b_A^{(1)}&=
 u^{|A|}\E\big[\one\{A\subseteq J_s\}(1+\beta)^{|J_s\setminus A|}\big].
 \label{eq:reverse-one-noise}
\end{align}
\end{lemma}
\begin{proof}
(a) Applying Eq.~\eqref{eq:reverse-profile-expectation} to $h_A$ in Eq.~\eqref{eq:profile-readout} gives the first identity. For any input $\rho$, Eqs.~\eqref{eq:collision-random-profile}--\eqref{eq:profile-state} and~\eqref{eq:reverse-profile-expectation} give
\begin{equation}
 X_s(\rho)=\E\!\left[2^{|J_s|}\Tr(\rho_{J_s}^2)\right]\le\E\,2^{|J_s|}.
\end{equation}
Every pure product input attains equality because all its reduced states are pure. Finally, summing $\Pr(A\subseteq J_s)$ over $A$ counts the $2^{|J_s|}$ subsets of $J_s$ in expectation.

(b) The first claim follows by inclusion of events. Initially $\Pr(A\subseteq J_0)=3^{-|A|}$. As long as the set contains $A$, at most $|A|$ crossing pairs in the next layer meet $A$. Each retains its site of $A$ with probability $1/5$, independently of the others. Multiplying the lower bounds for the $s$ layers gives the claim.

(c) The sites of $A$ contribute $u^{|A|}$. A set $B$ of births outside $A$ contributes $\beta^{|B|}$ and changes the incoming support to $A\cup B$. By (a), only $B\subseteq J_s\setminus A$ contribute when $A\subseteq J_s$, and none contribute otherwise. Summing over $B$ gives the claim.
\end{proof}

\subsection{Proof of Theorem~\ref{thm:general-forgetting}}\label{app:forgetting-inequality}
With $s$ gate layers remaining, we compare the noisy and noiseless readout weights by taking the largest ratio over nonempty supports,
\begin{align}
 D_s\equiv\max_{A\ne\varnothing}\frac{b_A}{b_A^0} .\label{eq:comparison-definition}
\end{align}
The denominator is positive by Lemma~\ref{lem:reverse-set}(b). For independent uniform matchings, we average both weights over the matchings before taking the ratio.

\begin{proof}
By Eq.~\eqref{eq:tv-projective-bound}, Eq.~\eqref{eq:main-two-terms} follows once we show that
\begin{equation}
 W_\ell^\circ(\rho)\le D_{\ell-1}\big[X_\ell(\rho)-1\big].
 \label{eq:forgetting-collision}
\end{equation}

To see what Eq.~\eqref{eq:forgetting-collision} compares, let $P_{C,\mathrm{ideal}}^\rho$ denote the output distribution of the same circuit without noise. The maximally mixed input then gives a uniform output, so the noiseless counterpart of $W_\ell^\circ(\rho)$ is
\begin{equation}
 2^n\E_C\sum_y\big(P_{C,\mathrm{ideal}}^\rho(y)-2^{-n}\big)^2=X_\ell(\rho)-1.
\end{equation}
Equation~\eqref{eq:forgetting-collision} therefore compares how the same input difference $\Delta=\rho-I/2^n$ propagates through the noisy and noiseless circuits.

We can also express both sides directly in terms of $\Delta$. Let $\mathcal E_C^\circ$ denote the noisy evolution up to and including the last gate layer, and let $\ket{y^\circ}$ denote the corresponding projective measurement basis states. Then
\begin{align}
 W_\ell^\circ(\rho)
 &=2^n\E_C\sum_y\big|\bra{y^\circ}\mathcal E_C^\circ(\Delta)\ket{y^\circ}\big|^2,\\
 X_\ell(\rho)-1
 &=2^n\E_C\sum_y\big|\bra y U_C\Delta U_C^\dagger\ket y\big|^2.
\end{align}

We separate the first gate layer $U_1$ because cross terms between distinct Pauli coefficients of $\Delta$ can affect the subsequent noise update. Averaging over $U_1$ eliminates these terms by Eq.~\eqref{eq:pauli-diagonal-moment}, so it suffices to track the support weights
\begin{equation}
 w_A=\sum_{P:\,\mathrm{supp}(P)=A}\E_{U_1}\!\left[\Tr(PU_1\Delta U_1^\dagger)^2\right].
\end{equation}
In particular, $w_\varnothing=0$ since $\Tr\Delta=0$.

We now propagate these weights through the rest of the circuit. Starting with unit weight on $A$ just after $U_1$, we apply the noise and gate updates of Lemma~\ref{lem:support-weights} through the remaining $\ell-1$ noise layers and their subsequent gates, then apply the projective measurement rule. The resulting contribution is precisely $b_A$ in Eq.~\eqref{eq:readout-history-sum}. Omitting the noise gives $b_A^0$. Since the subsequent gates are independent of $U_1$ and the updates are linear in the weights, we obtain
\begin{equation}
 W_\ell^\circ(\rho)=\sum_{A\ne\varnothing}w_A b_A.
\end{equation}
For each term, Eq.~\eqref{eq:comparison-definition} gives $b_A\le D_{\ell-1}b_A^0$, including the case $\ell=1$ with $D_0=1$. Thus
\begin{align}\label{eq:noiseless-variance-reduction}
 W_\ell^\circ(\rho)&\le D_{\ell-1}\sum_{A\ne\varnothing}w_A b_A^0
 \\
 &=D_{\ell-1}\E\!\sum_{A\subseteq J_{\ell-1}}w_A\\
 &=D_{\ell-1}\E\,Q_{J_\ell}^\Delta .
\end{align}
The first equality uses $b_A^0=\Pr(A\subseteq J_{\ell-1})$ from Eq.~\eqref{eq:reverse-gate-readout} and $w_\varnothing=0$. By Eq.~\eqref{eq:profile-state}, the sum inside the expectation is the profile of $\Delta$ after the first gate layer, evaluated at $J_{\ell-1}$. Tracing back through that layer using Eq.~\eqref{eq:reverse-profile-expectation} gives the last equality. By Eq.~\eqref{eq:collision-random-profile} applied to the noiseless output, $\E Q_{J_\ell}^\Delta=X_\ell(\rho)-1$. This proves Eq.~\eqref{eq:forgetting-collision} and completes the proof of Eq.~\eqref{eq:main-two-terms}.

\medskip
For the first inequality in Eq.~\eqref{eq:main-input-collision}, we use the complement symmetry of the reverse process. Recall that $J_t$ is the random set obtained by tracing backward from the projective measurement through the last $t$ gate layers of the noiseless circuit. Define
\begin{equation}\label{eq:reverse-set-weight}
 a_J^{(t)}\equiv2^{|J|}\Pr(J_t=J).
\end{equation}
After tracing back through all $\ell$ layers, the total weight is the noiseless collision moment for a pure product input. Indeed, by Eq.~\eqref{eq:reverse-gate-readout},
\begin{equation}\label{eq:reverse-total-weight}
 \sum_J a_J^{(\ell)}=\E\,2^{|J_\ell|}=X_\ell^\star.
\end{equation}
We next show that complementary sets carry equal weight. At $t=0$, before we trace back through any gates, each site belongs to $J_0$ independently with probability $1/3$. Thus for every $J$,
\begin{equation}
 a_J^{(0)}=2^{|J|}(1/3)^{|J|}(2/3)^{n-|J|}=(2/3)^n.
\end{equation}
Now consider a gate acting on $i\in J$ and $j\notin J$. By the reverse swap rule in Eq.~\eqref{eq:profile-rules}, removing $i$ transfers a fraction $(4/5)/2=2/5$ of the weight, while adding $j$ transfers $2(1/5)=2/5$. Taking complements exchanges these two moves. Gates acting entirely inside or outside $J$ leave the set unchanged. Thus, for every schedule and also after averaging,
\begin{align}
 a_J^{(\ell)}=a_{J^c}^{(\ell)}.
 \label{eq:complement-weights}
\end{align}

Let $p_J\equiv\Tr(\rho_J^2)$ and let $\mathrm{SWAP}_J$ swap the two copies on $J$. Since $\mathrm{SWAP}_J$ and $\mathrm{SWAP}_{J^c}$ commute, $(I-\mathrm{SWAP}_J)(I-\mathrm{SWAP}_{J^c})\succeq0$. Taking its expectation in $\rho^{\otimes 2}$ gives $p_J+p_{J^c}\le 1+\Tr(\rho^2)$. Pairing the terms in the profile yields
\begin{align}
 X_\ell(\rho)&=\sum_J a_J^{(\ell)}p_J\\
 &=\tfrac12\sum_J a_J^{(\ell)}(p_J+p_{J^c})\\
 &\le\tfrac{X_\ell^\star}{2}(1+\Tr(\rho^2)).
 \label{eq:symmetric-cut-purity}
\end{align}
This proves the first inequality in Eq.~\eqref{eq:main-input-collision}. Since $X_\ell(I/2^n)=1$, we obtain $X_\ell^\star\ge X_{\rm H}$ with $X_{\rm H}\equiv2/(1+2^{-n})$.

\medskip
The second inequality in Eq.~\eqref{eq:main-input-collision}, $X_\ell(\rho)\le 2^n\Tr(\rho^2)$, follows since the sum of squared diagonal entries of the noiseless output is at most its purity.
\end{proof}

\section{Forgetting the prefix}\label{app:architecture-estimates}\label{sec:architectures}
How many final layers suffice to approximate the output without knowing the earlier gates? We prove Corollary~\ref{thm:main-forgetting} by showing that running the last $\ell=\lceil L\log(n/\epsilon)\rceil$ layers on $\tau_{\mathcal N}^{\otimes n}$ gives mean TV error at most $\epsilon/2$ under the stated assumptions.
Since the prefix affects the output only through the state at the cut, it suffices to compare two inputs to the same final layers.
As in Fig.~\ref{fig:prefix-forgetting}, the cut lies just before the noise in layer $k=d-\ell\ge1$. The actual state there is $\sigma_k=U_k\rho_{k-1}U_k^\dagger$, which we replace by $I/2^n$ to obtain the reference distribution [Eq.~\eqref{eq:main-reference-conditional}].

Let $P_C^\circ,R_C^\circ$ denote the two laws before the common classical readout. Define the mean squared error
\begin{equation}
 V_\ell^\circ\equiv2^n\E_C\sum_y\big(P_C^\circ(y)-R_C^\circ(y)\big)^2 .
\end{equation}
The same argument as in Eq.~\eqref{eq:tv-projective-bound}, followed by Jensen's inequality, gives
\begin{equation}
 \E_C\TV(P_C,R_C^{(\ell)})\le\tfrac12\sqrt{V_\ell^\circ}.
\end{equation}
Thus it suffices to show $V_\ell^\circ\le\epsilon^2$.
Theorem~\ref{thm:general-forgetting} starts with a gate layer, so we include $U_k$ in the comparison. Since $U_k$ preserves $I/2^n$, the two inputs to these $\ell+1$ layers are $\rho_{k-1}$ and $I/2^n$. Averaging Eq.~\eqref{eq:projective-output-difference} over the first $k-1$ layers gives
\begin{equation}
 V_\ell^\circ=\E_{\rho_{k-1}} W_{\ell+1}^\circ(\rho_{k-1}).
\end{equation}
Applying Eq.~\eqref{eq:forgetting-collision} from the proof of Theorem~\ref{thm:general-forgetting} and averaging over the same layers yields
\begin{align}
 V_\ell^\circ
 &\le D_\ell\big[\E X_{\ell+1}(\rho_{k-1})-1\big]\label{eq:cut-input-comparison}\\
 &\le D_\ell\left[\frac{X_{\ell+1}^\star}2(1+p_{[n]})-1\right],\label{eq:prefix-forgetting-collision}
\end{align}
where $p_{[n]}=\E_C\Tr(\sigma_k^2)=\E_C\Tr(\rho_{k-1}^2)$ and the last step uses Eq.~\eqref{eq:main-input-collision}. For independent uniform matchings the averages include the schedule, with the suffix independent of the past.

We will also apply the comparison to just the last few rounds. At the cut, write $Q_J^{(k)}\equiv2^{|J|}\E_C\Tr(\sigma_{k,J}^2)$. Subtracting $I/2^n$ removes only the identity coefficient, giving the profile $Q^{(k)}-\one$. By Eq.~\eqref{eq:pauli-diagonal-moment}, evolving this profile from the cut through the last $\ell$ gate layers and their preceding noise layers and averaging the projective readout gives $V_\ell^\circ$.

We first bound the purity at the cut for every schedule (Sec.~\ref{sec:general-purity}). The choice between the two bounds in Eq.~\eqref{eq:main-input-collision} then depends on the schedule. For local graphs and independent uniform perfect matchings, the advantage of the first bound is easiest to see by rewriting the bracket in Eq.~\eqref{eq:prefix-forgetting-collision} as
\begin{equation}
 p_{[n]}+\tfrac12(1+p_{[n]})(X_{\ell+1}^\star-2).
\end{equation}
Noiseless mixing controls the second term (Sec.~\ref{sec:geometric}). Section~\ref{sec:noise-comparison} bounds the noise comparison factor $D_\ell$. We combine these three estimates in Sec.~\ref{sec:uniform-window} to determine how many layers to retain.
For arbitrary matchings, $X_{\ell+1}^\star$ can remain large. We instead use the second bound in Eq.~\eqref{eq:main-input-collision}, which gives $\E X_{\ell+1}(\rho_{k-1})\le 2^n p_{[n]}$ regardless of the schedule. Section~\ref{app:arbitrary-depth} shows how dissipation brings the purity close enough to its minimum for the decay of $D_\ell$ to control the remaining error.

\subsection{Purity at the cut}\label{sec:general-purity}
We compare the circuit with one that starts in a pure product state and uses only single-qubit gates. In each layer, every qubit undergoes an independent Haar-random rotation followed by the same noise channel $\mathcal N$. We prove that, for any matching schedule, the mean purity of every subsystem at the cut is at least as large in this comparison circuit as in the original circuit.

Consider one qubit in the comparison circuit. Let $t_j$ be its mean squared Bloch length after $j$ layers. Given a squared Bloch length $x$ before a layer, the mean after the layer is $ux+\beta$. Averaging over the preceding layers therefore gives
\begin{align}
 t_0=1,\qquad t_{j+1}=ut_j+\beta.
 \label{eq:single-qubit-purity-recursion}
\end{align}
By Lemma~\ref{lem:bias-dissipation}, $u+\beta\le1$, so $t_j\in[0,1]$ for all $j$.

Consider a product state $\rho=\sigma^{\otimes n}$, where the single-qubit state $\sigma$ has squared Bloch length $x\equiv2\Tr(\sigma^2)-1$. Since $\rho_J=\sigma^{\otimes |J|}$, its purity profile is
\begin{equation}
 (F_x)_J\equiv2^{|J|}\Tr(\rho_J^2)=(1+x)^{|J|}.
\end{equation}
For independent qubits in the comparison circuit, the mean single-qubit purity is $(1+t_j)/2$. Independence therefore gives the mean profile $F_{t_j}$ after $j$ layers.

Let $m\equiv k-1$ be the number of noise layers before the cut.

\begin{proposition}[Purity at the cut]\label{prop:partb-purity}
For every schedule and every input independent of the circuit,
\begin{equation}
 Q_J^{(k)}\le (1+t_m)^{|J|},\qquad J\subseteq[n].
 \label{eq:cut-subsystem-bound}
\end{equation}
Equality holds in Eq.~\eqref{eq:cut-subsystem-bound} for a pure product input with only single-qubit gates. For any matching schedule, the mean purity of the full state satisfies
\begin{align}
 p_{[n]}&\le\left(\frac{1+t_m}{2}\right)^n\\
 &\le\exp\!\left[-\tfrac n2(1-\sqrt\beta)(1-u^m)\right].
 \label{eq:cut-normalized-purity}
\end{align}
\end{proposition}

\begin{proof}
Let $G$ denote a gate layer and $N_\eta$ a noise layer with occupied weight $u$ and birth weight $\eta$. We use $\eta=\beta$ here and allow other weights for the truncation argument in Appendix~\ref{app:sampling-errors}. For $0\le x\le1$ and $0\le\eta\le1-ux$, the profile rules give
\begin{equation}
 N_\eta F_x=F_{ux+\eta},\qquad GF_x\le F_x .
 \label{eq:product-profile-layers}
\end{equation}
The first identity follows because noise replaces each factor $1+x$ by $u(1+x)+\nu+\eta=1+ux+\eta$. To prove the inequality $GF_x\le F_x$, consider a gate acting on $i\in J$ and $j\notin J$. Substituting $(F_x)_J=(1+x)^{|J|}$ into the gate update rule~\eqref{eq:profile-rules} gives
\begin{equation}
 (F_x-G_{ij}F_x)_J=(1+x)^{|J|-1}\frac{x(3-x)}5\ge0 .
\end{equation}
All other gates leave this entry unchanged. Positivity extends the inequality to a full layer.

Initially $Q^{(0)}\le F_1$ since every reduced density matrix has purity at most one. Iterating Eq.~\eqref{eq:product-profile-layers} through $m$ noisy layers and the gate layer $U_k$ gives $Q^{(k)}\le F_{t_m}$. Since $(F_{t_m})_J=(1+t_m)^{|J|}$, this proves the subsystem bound~\eqref{eq:cut-subsystem-bound}. Equality holds for a pure product input with only one-qubit gates because the initial profile is $F_1$ and each gate preserves the profile.

To bound the purity of the full state, we first solve the recurrence~\eqref{eq:single-qubit-purity-recursion}. For $\nu>0$, its fixed point satisfies
\begin{equation}
 t_*=ut_*+\beta,\qquad t_*=\frac{\beta}{1-u}=\frac{\beta}{\nu}.
\end{equation}
If $\nu=0$, then $u=1$ and $\beta=0$ by Lemma~\ref{lem:bias-dissipation}, so we may take $t_*=0$. Subtracting the fixed-point equation from the recurrence gives
\begin{equation}
 t_{j+1}-t_*=u(t_j-t_*).
\end{equation}
Iterating from $t_0=1$ yields
\begin{equation}\label{eq:cut-purity-profile}
 t_j=t_*+(1-t_*)u^j.
\end{equation}
Since $\beta\le\nu\sqrt\beta$ by Lemma~\ref{lem:bias-dissipation}, we have $t_*\le\sqrt\beta\le1$ in both cases. Thus $t_j$ is nonincreasing.

Taking $J=[n]$ in Eq.~\eqref{eq:cut-subsystem-bound} gives $2^np_{[n]}=Q_{[n]}^{(k)}\le(1+t_m)^n$. Dividing by $2^n$ proves the first bound on the full-state purity. To obtain the exponential bound, we write
\begin{align}
 p_{[n]}&\le\left(\frac{1+t_m}{2}\right)^n
 =\left(1-\frac{1-t_m}{2}\right)^n\\
 &\le\exp\!\left[-\frac n2(1-t_m)\right],
\end{align}
where the last step uses $1-x\le e^{-x}$. By Eq.~\eqref{eq:cut-purity-profile},
\begin{equation}
 1-t_m=(1-t_*)(1-u^m)\ge(1-\sqrt\beta)(1-u^m).
\end{equation}
Substituting this lower bound into the exponent proves Eq.~\eqref{eq:cut-normalized-purity}.
\end{proof}

\subsection{Noiseless mixing}\label{sec:geometric}
A local graph $G$ is connected and satisfies $|\operatorname{Ball}(x,r)|\le a_G(1+r)^\kappa$ in graph distance for fixed $a_G,\kappa$. A local schedule uses only edges of $G$ and covers every edge in every $w$ consecutive layers for fixed $w$. The chain and grid have $(\kappa,w)=(1,2)$ and $(2,4)$, respectively.

We use the following result from our forthcoming companion paper~\cite[Theorem~1]{OptimalDepth2026}.
\begin{theorem}[Noiseless collision bound]\label{thm:partb-collision}
Let $n\ge3$ and consider either a fixed local schedule or independent uniform perfect matchings. For any $j\ge1$ consecutive layers, the noiseless collision moment satisfies
\begin{equation}
 X_{\rm H}\le X_j^\star,\qquad \log X_j^\star\le\log 2+Cn e^{-cj}.
 \label{eq:mixing-M}
\end{equation}
The constants $C,c>0$ are uniform in the starting layer and $j$ and depend only on $a_G,\kappa,w$ in the local case. For random matchings, $X_j^\star$ includes the schedule average.
\end{theorem}

\subsection{Bounds on the noise comparison factor}\label{sec:noise-comparison}
The remaining quantity in Eq.~\eqref{eq:prefix-forgetting-collision} is the noise comparison factor. We give two independent bounds on $D_s$ for a window of $s$ rounds. Proposition~\ref{prop:mix-noise} uses noiseless mixing to control the contribution of births. Lemma~\ref{lem:stationary-comparison} uses dissipation directly and applies to any gate schedule.

For the first bound, we remove one noise layer at a time, starting at the readout. With $j$ noiseless gate layers left before readout, a birth contributes only if its site lies in the reverse set $J_j$ [Lemma~\ref{lem:reverse-set}(c)]. Thus the cost of removing this noise layer can be bounded in terms of $X_j^\star=\E\,2^{|J_j|}$ for those last $j$ layers.

Consider $s$ rounds of noise followed by gates, with a fixed schedule or independent uniform matchings. In the noise layer followed by $j$ gate layers, assign weight $\beta_j\ge0$ to each birth and $u$ to each occupied site. Write $b_A(\boldsymbol\beta)$ for the resulting readout weight. We allow $\beta_j$ to depend on $j$ because Proposition~\ref{prop:partc-log} uses the complementary weights $\beta/w_j$ and $\beta w_j$ to account for how many gate layers follow each birth.

\begin{proposition}[Noisy versus noiseless readout weights]\label{prop:mix-noise}
Suppose $\log(1+\beta_j)\log_2(3\cdot5^j)\le\nu$ for $1\le j\le s$. Then for every support $A$, including $\varnothing$,
\begin{align}
 b_A(\boldsymbol\beta)
 &\le b_A^0\prod_{j=1}^s(1+\beta_j)^{\log_2 X_j^\star}\label{eq:mix-noise-product}\\
 &\le b_A^0\exp\!\left(\sum_{j=1}^s\beta_j\log_2 X_j^\star\right).
 \label{eq:mix-noise-factor}
\end{align}
For $s\le L\log n$ with fixed $L$ and $n\beta=O(\log n)$, suppose that for $1\le j\le s$,
\begin{equation}
 0\le\beta_j\le j^2\beta,\qquad \log X_j^\star\le\log 2+Cn e^{-cj}
\end{equation}
with $C,c>0$. Then for all sufficiently large $n$ and every $A$,
\begin{equation}\label{eq:weighted-readout-bound}
 b_A(\boldsymbol\beta)\le e^{C_1 n\beta}b_A^0,
\end{equation}
where $C_1$ depends only on $C,c$. In particular, for $\beta_j=\beta$,
\begin{equation}\label{eq:physical-readout-bound}
 D_s\le e^{C_1 n\beta},\qquad b_\varnothing\le e^{C_1 n\beta}.
\end{equation}
\end{proposition}

\begin{proof}
Consider a single noise layer with birth weight $\beta_j$ followed by $j$ noiseless gate layers. We first compare its readout weight $b_A^{(1)}$ with $b_A^0$. Lemma~\ref{lem:reverse-set}(c) gives
\begin{equation}
 b_A^{(1)}=u^{|A|}\E_{J_j}\!\left[\one\{A\subseteq J_j\}(1+\beta_j)^{|J_j\setminus A|}\right].
\end{equation}
Set $\theta\equiv\log_2(1+\beta_j)$, so $0\le\theta<1$ by hypothesis. Since $|J_j\setminus A|\le |J_j|$, we have
\begin{equation}
 b_A^{(1)}\le u^{|A|}\E_{J_j}\!\left[\one\{A\subseteq J_j\}(2^{|J_j|})^\theta\right].
\end{equation}
To separate the event $A\subseteq J_j$ from the size of $J_j$, we use H\"older's inequality. Recall that for nonnegative random variables $Y,Z$ and $0<\theta<1$, the conjugate exponents $1/(1-\theta)$ and $1/\theta$ give
\begin{equation}
 \E[YZ]\le\big(\E Y^{1/(1-\theta)}\big)^{1-\theta}
 \big(\E Z^{1/\theta}\big)^\theta.
\end{equation}
Take $Y\equiv\one\{A\subseteq J_j\}$ and $Z\equiv(2^{|J_j|})^\theta$. Since every positive power of an indicator equals the indicator itself, Lemma~\ref{lem:reverse-set}(a) gives
\begin{align}
 b_A^{(1)}&\le u^{|A|}\Pr(A\subseteq J_j)^{1-\theta}
 \big(\E_{J_j} 2^{|J_j|}\big)^\theta\\
 &=u^{|A|}(b_A^0)^{1-\theta}(X_j^\star)^\theta.
\end{align}
The same bound holds directly for $\theta=0$.

To recover a full factor of $b_A^0$, we use dissipation to offset $(b_A^0)^{-\theta}$. Lemma~\ref{lem:reverse-set}(b) gives $b_A^0\ge(3\cdot5^j)^{-|A|}$. Since the hypothesis on $\beta_j$ is equivalent to $\theta\log(3\cdot5^j)\le\nu$ and $u=1-\nu$, we obtain
\begin{align}
 u^{|A|}(b_A^0)^{-\theta}
 &\le \big[u(3\cdot5^j)^\theta\big]^{|A|}\\
 &\le (u e^\nu)^{|A|}\le 1.
\end{align}
We therefore obtain the same comparison factor for every support $A$,
\begin{equation}\label{eq:partb-one-noise}
 b_A^{(1)}\le b_A^0(X_j^\star)^\theta
 =b_A^0(1+\beta_j)^{\log_2 X_j^\star}.
\end{equation}
This includes the empty support. For random matchings the expectation is joint over the matchings and the reverse set.

\medskip
We now remove the noise layers one at a time, starting with the one closest to the readout. At step $j$, the layer to be removed is followed by $j$ gate layers with no intervening noise. Fix the initial support $A$ and let $w_B$ be the weight on $B$ immediately before this noise layer. The preceding circuit is unchanged by the removal, so the same nonnegative weights $w_B$ appear in both cases and are independent of the last $j$ gate layers. By linearity and Eq.~\eqref{eq:partb-one-noise},
\begin{equation}\label{eq:remove-one-noise-layer}
 \sum_B w_B b_B^{(1)}
 \le (1+\beta_j)^{\log_2 X_j^\star}\sum_B w_B b_B^0.
\end{equation}
The two sums give the readout weights before and after removal, respectively. Since the factor is independent of $B$, repeating this comparison for $j=1,\ldots,s$ gives Eq.~\eqref{eq:mix-noise-product}. Applying $1+\beta_j\le e^{\beta_j}$ to each factor gives Eq.~\eqref{eq:mix-noise-factor}.

\medskip
For $0\le\beta_j\le j^2\beta$, we first verify the one-layer hypothesis uniformly over the last $s\le L\log n$ rounds. By Lemma~\ref{lem:bias-dissipation}, $\beta\le b\nu$. Since $b=\sqrt\beta=O(\sqrt{\log n/n})$, we have $b s^3=o(1)$ and hence, for sufficiently large $n$,
\begin{align}
 \log(1+\beta_j)\log_2(3\cdot5^j)
 &\le \nu b s^2\log_2(3\cdot5^s)\\
 &\le \nu.
\end{align}
The exponential decay in the mixing bound compensates for the quadratic growth of the allowed birth weights. Indeed,
\begin{align}
 \sum_{j=1}^s\beta_j\log_2 X_j^\star
 &\le \beta\sum_{j=1}^s j^2+\frac{Cn\beta}{\log 2}\sum_{j=1}^s j^2 e^{-cj}\\
 &\le \beta s^3+\frac{Cn\beta}{\log 2}\sum_{j\ge1}j^2 e^{-cj}\\
 &\le C_1n\beta,
\end{align}
since $s^3\le n$ for sufficiently large $n$ and the series converges. Substitution into Eq.~\eqref{eq:mix-noise-factor} proves Eq.~\eqref{eq:weighted-readout-bound}. For $\beta_j=\beta$, maximize the ratio over nonempty supports to bound $D_s$ and use $b_\varnothing^0=1$ for the empty support.
\end{proof}

We now extend the product-profile comparison of Sec.~\ref{sec:general-purity} to an arbitrary incoming support $A$. We compare the noisy and noiseless profiles before averaging over the readout. This preserves the dependence on the subsystem size $|J|$ needed in Appendix~\ref{sec:uniform-window}. Recall that placing unit weight on a single support $A$ and zero weight elsewhere gives the profile
\begin{equation}
 (h_A)_J=\one\{A\subseteq J\}.
\end{equation}
Thus $(Lh_A)_J$ and $(L^0h_A)_J$ give the total weight supported within $J$ after the same gate layers with and without noise, respectively.

To account for births outside $A$, we use the product profile $F_x$ from Sec.~\ref{sec:general-purity}. Let $N$ have occupied weight $0\le v<1$ and birth weight $\eta\ge0$. By Eq.~\eqref{eq:product-profile-layers} with $v$ in place of $u$, the update sends $F_x$ to $F_{vx+\eta}$ whenever $x,vx+\eta\in[0,1]$. Choosing the fixed point of this scalar update gives a profile unchanged by noise whenever $z\le1$,
\begin{equation}
 z\equiv\frac{\eta}{1-v},\qquad NF_z=F_z.
\end{equation}

\begin{lemma}[Comparison at fixed dissipation]\label{lem:stationary-comparison}
Consider $s$ rounds with the same noise weights $(v,\eta)$ as above, and set $q\equiv v(1+z)$. Suppose $z\le1$ and $q\le1$. For any schedule and any nonempty support $A$, the noisy and noiseless profiles satisfy the entrywise bound
\begin{equation}
 Lh_A\le q^s F_z L^0h_A .
 \label{eq:profile-stationary-comparison}
\end{equation}
The corresponding readout weights satisfy
\begin{align}
 b_A(v,\eta)&\le (1+z)^n q^s b_A^0\quad(A\ne\varnothing),\\
 b_\varnothing(v,\eta)&\le (1+z)^n .\label{eq:stationary-comparison}
\end{align}
For $v=u$, $\eta=\beta$ and $\nu>0$, these conditions hold and
\begin{equation}
 D_s\le (1+z)^n q^s
 \le \exp\!\left(\frac{n\beta}{\nu}-\frac{7\nu s}{16}\right).
 \label{eq:physical-dissipation-bound}
\end{equation}
\end{lemma}
\begin{proof}
Consider one round of noise $N$ followed by a gate layer $G$. We want to compare $GN$ with $G$ even though noise can create new support outside $A$. To account for these births, we start from the larger profile $F_z h_A\ge h_A$, where products of profiles are entrywise. Since each single-site noise update fixes $F_z$, we need only check how the factor $h_A$ changes the update at $i\in J$. If $i\notin A$, deleting $i$ does not change whether $J$ contains $A$, so the same invariance holds. If $i\in A$, then $(h_A)_{J\setminus\{i\}}=0$, leaving only the term with coefficient $v$. If $J$ does not contain $A$, both terms vanish. Applying the update at every site gives
\begin{equation}
 N(F_z h_A)=v^{|A|}F_z h_A.
\end{equation}

It remains to bound how much the gate layer can increase the factor $F_z$. Starting from $J$, let $J'$ be the set after one reverse gate layer. By the reverse swap rule,
\begin{equation}
 (G(F_z h_A))_J=\E\!\left[(1+z)^{|J'|}\one\{A\subseteq J'\}\right].
\end{equation}
For a pair crossing $J$, removing a site divides $F_z$ by $1+z$ and adding a site multiplies it by $1+z$. If the pair is disjoint from $A$, its choice does not affect the indicator. We can therefore average over that pair independently. Its mean multiplier is at most one by the gate estimate in Eq.~\eqref{eq:product-profile-layers} with $x=z$. For a crossing pair meeting $A$, we use the upper bound $1+z$ for either choice. There are at most $|A|$ such pairs. Independence across disjoint pairs and $\Pr(A\subseteq J')=(Gh_A)_J$ now give
\begin{equation}
 G(F_z h_A)\le (1+z)^{|A|}F_z G h_A.
\end{equation}
Combining the noise and gate estimates yields the one-round comparison
\begin{equation}
 GN(F_z h_A)\le q^{|A|}F_z G h_A.
\end{equation}
 Starting with $h_A\le F_z h_A$, iterate by positivity. Each noiseless gate maps $h_A$ to a nonnegative combination of support profiles, all nonempty if $A\ne\varnothing$. We can therefore extract $q$ per round for nonempty initial support and use $1$ for empty initial support. This proves Eq.~\eqref{eq:profile-stationary-comparison}. At readout $F_z\le(1+z)^n$, giving Eq.~\eqref{eq:stationary-comparison}.

For $v=u$ and $\eta=\beta$ with $\nu>0$, Lemma~\ref{lem:bias-dissipation} gives $z=b^2/\nu\le\nu$ and $(1-\nu)b^2/\nu^2\le 9(1-b)/(4-b)^2\le9/16$. Hence $q=1-\nu+(1-\nu)b^2/\nu\le1-7\nu/16$. Taking the maximum over nonempty supports in Eq.~\eqref{eq:stationary-comparison} and using $1+x\le e^x$ gives Eq.~\eqref{eq:physical-dissipation-bound}.
\end{proof}

\subsection{How many layers to retain}\label{sec:uniform-window}
We now combine the purity and mixing estimates to bound the noiseless term in Eq.~\eqref{eq:cut-input-comparison}. For $\ell\ge C\log n$ with $C$ sufficiently large, Eq.~\eqref{eq:mixing-M} gives $X_{\ell+1}^\star\le 2+O(ne^{-c_0\ell})$. By Eq.~\eqref{eq:main-input-collision},
\begin{align}
 \E X_{\ell+1}(\rho_{k-1})-1
 &\le \tfrac12(1+p_{[n]})X_{\ell+1}^\star-1\\
 &\le p_{[n]}+O(ne^{-c_0\ell}).\label{eq:prefix-ideal-excess}
\end{align}
The first term measures the purity left at the cut, while the second decays with the number of layers retained.

For $n\beta\le g\log n$ and $\ell=O(\log n)$, we can multiply this bound by $D_\ell\le e^{O(n\beta)}$ using Eqs.~\eqref{eq:cut-input-comparison} and~\eqref{eq:physical-readout-bound}. For smaller errors, however, $\ell=\ceil{L\log(n/\epsilon)}$ can be much larger than $\log n$, and the one-layer hypothesis of Proposition~\ref{prop:mix-noise} may fail far from the output. We therefore use that proposition only on the final $O(\log n)$ rounds and control the earlier rounds by dissipation. The following argument covers both ranges of $\ell$.

\begin{lemma}[Forgetting under noiseless mixing]\label{lem:uniform-forget}
Consider a fixed local schedule or independent uniform perfect matchings with independent exact unitary $2$-design gates and an input independent of the circuit. Suppose $n\beta\le g\log n$ for fixed $g$ and $\nu>0$. There exist constants $C,C',c>0$ such that, for sufficiently large $n$, $m=d-\ell-1\ge1$ and $\ell\ge C\log n$,
\begin{equation}
 V_\ell^\circ\le C'\exp\!\left[-c\min\{nm\nu,n,\ell\}\right].
\end{equation}
\end{lemma}
\begin{proof}
Choose $j\equiv\ceil{A_0\log n}$ with $A_0$ large enough that $X_j^\star=O(1)$ by Eq.~\eqref{eq:mixing-M}. We split the $\ell$ rounds after the cut just before the last $j$ rounds. Propagate the difference $\sigma_k-I/2^n$ through the first $\ell-j$ rounds, and let $w'_A$ be its mean squared Pauli weights at this split. Its profile is
\begin{equation}
 Q'_J=\sum_{A\subseteq J}w'_A.
\end{equation}
The difference remains traceless, so $w'_\varnothing=0$. The last $j$ rounds are independent of the preceding circuit. Writing $b_A^{(j)}$ and $b_A^{0,(j)}$ for their noisy and noiseless readout weights, the support comparison in Eq.~\eqref{eq:comparison-definition} gives
\begin{align}
 V_\ell^\circ&=\sum_{A\ne\varnothing}w'_A b_A^{(j)}\\
 &\le D_j\sum_{A\ne\varnothing}w'_A b_A^{0,(j)}
 =D_j\E_{J_j}Q'_{J_j}.
\end{align}
Here $J_j$ is the reverse set at the split. The last equality follows by substituting $b_A^{0,(j)}=\Pr(A\subseteq J_j)$ from Eq.~\eqref{eq:reverse-gate-readout} and summing the weights inside $J_j$. Since $j=O(\log n)$, Eq.~\eqref{eq:physical-readout-bound} gives $D_j\le e^{O(n\beta)}$.

To control $Q'_J$, let $Q_J^{\prime,0}$ be the profile obtained from the same difference at the cut by omitting noise in the first $\ell-j$ rounds. The cut profile $Q^{(k)}-\one$ is a nonnegative combination of $h_A$ with $A\ne\varnothing$. Applying Eq.~\eqref{eq:profile-stationary-comparison} to each term and dropping the contraction factor $q^{\ell-j}\le1$ gives
\begin{equation}
 Q'_J\le (1+z)^{|J|}Q_J^{\prime,0},\qquad z=\beta/\nu.
\end{equation}
The factor $(1+z)^{|J|}$ can be large for a large subsystem. To offset it, we use a second estimate that captures the loss of purity under noise.

At the cut, $Q^{(k)}-\one\le Q^{(k)}$. Since the updates preserve order, $Q'_J$ is bounded by the profile of the full noisy state at the split. The split follows $r\equiv m+\ell-j$ noise layers, so Proposition~\ref{prop:partb-purity} gives $Q'_J\le(1+t_r)^{|J|}$. Choose $C$ large enough that $\ell-j\ge4$. Since $t_r$ is nonincreasing, we have
\begin{equation}
 Q'_J\le(1+t_4)^{|J|}.
\end{equation}
Four layers already provide the reduction we need. Indeed, $z\le b\le\nu$ by Lemma~\ref{lem:bias-dissipation}, so $u\le1-z$ and $z=o(1)$. Hence
\begin{equation}
 1-t_4=(1-z)(1-u^4)\ge(1-z)[1-(1-z)^4]\ge2z.
\end{equation}
Thus $(1+t_4)(1+z)\le2$. Multiplying our two estimates yields
\begin{equation}
 (Q'_J)^2\le [(1+t_4)(1+z)]^{|J|}Q_J^{\prime,0}
 \le 2^{|J|}Q_J^{\prime,0}.
\end{equation}

We can now separate the size of the reverse set from the noiseless profile by Cauchy--Schwarz,
\begin{align}
 V_\ell^\circ &\le D_j\E_{J_j}Q'_{J_j}\\
 &\le D_j\sqrt{\E_{J_j}2^{|J_j|}\,\E_{J_j}Q_{J_j}^{\prime,0}}\\
 &=D_j\sqrt{X_j^\star\big[\E X_{\ell+1}(\rho_{k-1})-1\big]} .\label{eq:uniform-profile-bound}
\end{align}
The first expectation is $X_j^\star$ by Lemma~\ref{lem:reverse-set}(a). For the second, $Q^{\prime,0}$ already includes the first $\ell-j$ noiseless rounds after the cut. Averaging over $J_j$ appends the last $j$ noiseless layers by Eq.~\eqref{eq:reverse-profile-expectation}. Since $\sigma_k-I/2^n=U_k(\rho_{k-1}-I/2^n)U_k^\dagger$, including $U_k$ gives $1+(\ell-j)+j=\ell+1$ gate layers. The uniform output from $I/2^n$ accounts for the subtraction of one.

Substituting Eq.~\eqref{eq:prefix-ideal-excess} into Eq.~\eqref{eq:uniform-profile-bound} with $X_j^\star=O(1)$ and $D_j\le e^{O(n\beta)}$ gives
\begin{equation}
 (V_\ell^\circ)^2\le e^{O(1+n\beta)}\big[p_{[n]}+O(ne^{-c_0\ell})\big].
\end{equation}
Since $n\beta\le g\log n$, taking $C$ sufficiently large absorbs the polynomial prefactor of the mixing term into $e^{-c_0\ell/2}$. For the purity term, $\beta\le b\nu\le b(1-u^m)$ and $b=o(1)$, so Eq.~\eqref{eq:cut-normalized-purity} gives
\begin{equation}
 e^{O(n\beta)}p_{[n]}\le e^{-n(1-u^m)/4}\le e^{-\min\{nm\nu,n\}/8} .
\end{equation}
The last step uses $1-u^m\ge1-e^{-m\nu}\ge\tfrac12\min\{m\nu,1\}$. Taking the square root and adjusting the constants proves the claim.
\end{proof}

For Corollary~\ref{thm:main-forgetting}, take $\ell=\ceil{L\log(n/\epsilon)}$. With $L$ and the depth and dissipation constants sufficiently large and $\alpha$ sufficiently small, we have $m\ge d/2$ and each of $nm\nu,n,\ell$ is at least $c^{-1}\log(C'/\epsilon^2)$. Thus $V_\ell^\circ\le\epsilon^2$, giving mean TV error at most $\epsilon/2$.

\subsection{Arbitrary matchings}\label{app:arbitrary-depth}
Without noiseless mixing, we use the second purity bound in Theorem~\ref{thm:general-forgetting}.

\begin{proposition}[Forgetting for arbitrary matchings]\label{prop:arbitrary-forgetting}
For any schedule, including incomplete matchings, let $\nu>0$, $B\equiv n\beta/\nu$ and $0<\epsilon<1/2$. Then $V_\ell^\circ\le\epsilon^2$ whenever
\begin{equation}
 (d-\ell-1)\nu\ge\log n,\qquad
 \ell\nu\ge C\big[B+\log(1/\epsilon)\big]
 \label{eq:arbitrary-forgetting-conditions}
\end{equation}
for a sufficiently large absolute constant $C$.
\end{proposition}
\begin{proof}
The prefix condition gives $2^np_{[n]}\le (1+t_m)^n\le e^{1+B}$ by Eq.~\eqref{eq:cut-normalized-purity}. Using the second bound in Eq.~\eqref{eq:main-input-collision} together with Eqs.~\eqref{eq:cut-input-comparison} and~\eqref{eq:physical-dissipation-bound} yields
\begin{align}
 V_\ell^\circ&\le D_\ell(2^np_{[n]}-1)\\
 &\le\exp(1+2B-7\nu\ell/16)\le\epsilon^2 .
\end{align}
\end{proof}

For constant dissipation and $n\beta=O(\log n)$, both conditions in Eq.~\eqref{eq:arbitrary-forgetting-conditions} hold for $\ell=\ceil{L\log(n/\epsilon)}$ and $d\ge2(\ell+1)$ with sufficiently large $L$. This proves the remaining case of Corollary~\ref{thm:main-forgetting}.

\section{Sampling the retained circuit}\label{app:sampling-errors}\label{sec:sampling}
After the cut the problem is concrete. A known circuit of $\ell$ layers acts on the known product state $\tau_{\mathcal N}^{\otimes n}$, and we must produce a string whose law is within mean TV distance $\epsilon/2$ of its projective output law $R_C^\circ$. Applying the readout kernel $\mathcal K$ then gives the physical bits and cannot increase the error [Eq.~\eqref{eq:readout-kernel}]. When the whole circuit is kept (a shallow chain), the same sampler is applied to $P_C$ with the original input.

\subsection{Sampling on the chain}\label{sec:chain-sampler}
Simulate a pure-state trajectory as an MPS~\cite{Vidal2003,Daley2014}. Draw a pure product state from a decomposition of the input. At each noise location before the last layer choose a Kraus operator $E_j$ with probability $\|E_j\ket\psi\|^2$ and normalize $E_j\ket\psi$. Averaging this update gives the channel exactly, so after the last gates we measure in the eigenbasis of $\mathcal N^\dagger(Z)$ and apply $\mathcal K$. This implements the final noise and measurement together.

Across any bond, at most one gate per layer crosses the cut. A two-qubit gate is a sum of at most four product operators, so it increases the Schmidt rank by at most a factor of four. Local operations cannot increase it. Thus $h$ layers from a product input require bond dimension at most $4^h$. Whether we keep the suffix or the entire shallow chain, $h=O(\log(n/\epsilon))$ gives $\poly(n,1/\epsilon)$ work.

\medskip
\subsection{Sampling from signed marginals}\label{sec:sampling-cost}
Let $Q$ be the law generated by Eq.~\eqref{eq:main-marginal-rule} before readout. Each step needs only $q(s0)$ since $q(s1)=q(s)-q(s0)$. The key observation is that $Q(s)\le q(s)_+$ at every prefix~\cite{Bremner2017}. This holds at the root, and the denominator in the sampling rule is at least $q(s)_+$, so the inequality passes to both children. For any target law $p$,
\begin{align}
 \TV(Q,p)&=\sum_x(Q(x)-p(x))_+\\
 &\le\sum_x(q(x)-p(x))_+=\tfrac12\sum_x|q(x)-p(x)|,
\end{align}
where the last equality uses $\sum_x q(x)=1$. Taking $p=R_C^\circ$ and $q=2^{-n}\widehat R_K$, averaging over circuits and applying Cauchy--Schwarz gives Eq.~\eqref{eq:main-marginal-guarantee}, since readout contracts TV distance. Below, $x$ is uniform and independent of $C$, $\bar R_C=2^nR_C^\circ$ and $M_\ell\equiv\E_{C,x}\bar R_C(x)^2$.

\subsection{Pauli paths and their squared weights}\label{sec:partc-paths}\label{app:insertion-orthogonality}\label{app:effective-intervals}\label{sec:fixed-suffix}
The support weights of Sec.~\ref{app:cut-and-suffix} describe a second moment averaged over gates. To estimate $\bar R_C(x)$ for the supplied gates we keep the individual Pauli coefficients and follow them forward. Orthogonality will let us use the same support weights to bound the error of discarding paths.

Start from $I/2^n$ at the cut, so initially only $s_I=1$ in Eq.~\eqref{eq:pauli-state-expansion}. The first noise layer prepares the reference input. Each of the $n\ell$ noise locations acts by Eq.~\eqref{eq:pauli-noise-action}, and each gate acts by the matrix $R_U$ of Eq.~\eqref{eq:pauli-orth}. Absorb the projective measurement axes into the final gates. Only strings $Z_T$ with $Z$ on $T$ and $I$ elsewhere contribute to the likelihood,
\begin{align}
 \bar R_C(x)=\sum_{T\subseteq[n]}s_{Z_T}(-1)^{\sum_{i\in T}x_i} .
\end{align}
A Pauli path $\pi$ assigns a Pauli label to each gate input and output wire. Its amplitude $a_\pi(C,x)$ is the product of the corresponding matrix entries and the final measurement factor. Summing over paths gives $\bar R_C(x)=\sum_\pi a_\pi(C,x)$.

\begin{lemma}[Orthogonality and squared weights]\label{lem:partc-paths}
Fix the matching schedule before averaging over gates.

(a) Distinct paths satisfy $\E_{C,x}a_\pi a_{\pi'}=0$. For any retained set $\Pi$ chosen from the schedule,
\begin{align}
 \Big\|\bar R_C-\sum_{\pi\in\Pi}a_\pi\Big\|_2^2=\sum_{\pi\notin\Pi}\E_{C,x}a_\pi^2.
\end{align}
(b) Summing $\E_{C,x}a_\pi^2$ over paths with a common support history gives its weight under the rules of Appendix~\ref{app:cut-and-suffix}, starting from $\varnothing$. In particular $\sum_\pi\E_{C,x}a_\pi^2=b_\varnothing=M_\ell$.
\end{lemma}
\begin{proof}
(a) Two distinct paths differ at the input or output of some gate. Averaging over that gate gives zero by Eq.~\eqref{eq:pauli-orth} if both transitions are traceless and by the first moment if one is the identity transition. A transition between the identity and a traceless label has zero amplitude. Independence of the gates gives orthogonality and hence the error formula.

(b) For a fixed support history, sum the squared amplitudes over Pauli labels in circuit order. At each gate the squared matrix entries average to the transition weights of Lemma~\ref{lem:support-weights}. Conditional on each output support the axes are uniform, so the next noise layer contributes $u$ per occupied site and $\beta$ per birth. At the last layer the fraction of diagonal labels on $T$ is $3^{-|T|}$. These are exactly the factors in the readout weight starting from $\varnothing$.
\end{proof}

After the first birth, a path of nonzero amplitude cannot return to the global identity. Gates preserve the traceless subspace and trace preservation forbids a transition from a traceless Pauli to the identity under noise. Thus every contributing path except the identity path ends in a nonconstant character, whose sum over $x$ vanishes. Any cutoff independent of $x$ that keeps the identity path preserves the total mass.

\subsection{Computing marginals from connected sets}\label{sec:partc-computing}
On the grid a path can pass through many layers on the same few qubits. Keeping all coefficients on those qubits sums such paths at once. Let $V(\pi)$ be the set of qubits that carry a nonidentity Pauli label at any gate input or output along $\pi$. Each qubit is counted only once, so $|V(\pi)|\le n$ regardless of depth. The graph has one vertex per qubit and an edge for each pair that interacts in the retained layers.

For random and arbitrary matchings this graph can have growing degree. Instead, let $A(\pi)$ be the set of active gates, those with a nonidentity input on at least one wire. On a nonzero path these are exactly the gates with a nonidentity output. Here each gate is a separate vertex, and we join consecutive gates on each wire. This graph has degree at most four for every schedule. For example, $\ell$ layers of perfect matchings contain $n\ell/2$ gates, so $|A(\pi)|\le n\ell/2$. With one-qubit gates on unmatched qubits, the general bound is $|A(\pi)|\le n\ell$.

Let $\mathcal V$ denote the vertex set of the chosen graph. With $F=V$ for qubits and $F=A$ for gates, set
\begin{align}
 \widehat R_K(C,x)&\equiv\sum_{\pi:\,|F(\pi)|\le K}a_\pi(C,x),\label{eq:partc-estimator}\\
 q(x)&=2^{-n}\widehat R_K(C,x).
\end{align}

\begin{proposition}[Computing the marginals]\label{prop:partc-computing}
If the chosen graph has bounded degree, each prefix mass $q(s)$ costs $\poly(n,\ell)2^{O(K)}$ arithmetic operations for the supplied circuit.
\end{proposition}
\begin{proof}
Fix a prefix $s$ of length $m$. Summing over the remaining $n-m$ bits and substituting Eq.~\eqref{eq:partc-estimator} gives
\begin{align}
 q(s)&=\sum_{y\in\{0,1\}^{n-m}}q(sy)\\
 &=2^{-n}\sum_y\sum_{\pi:\,|F(\pi)|\le K}a_\pi(C,sy)\\
 &=2^{-m}\sum_{\pi:\,|F(\pi)|\le K}\E_y[a_\pi(C,sy)],
\end{align}
where $y$ is uniform on $\{0,1\}^{n-m}$. Write $a_\pi(s)\equiv\E_y[a_\pi(C,sy)]$.

We group paths by their vertex set $F(\pi)$. For $U\subseteq\mathcal V$, define
\begin{equation}
 c_T\equiv\sum_{\pi:F(\pi)=T}a_\pi(s),\qquad P_U(z)\equiv\sum_{T\subseteq U}c_T z^{|T|}.
\end{equation}
Grouping the terms by $|T|$ gives
\begin{equation}
 q(s)=2^{-m}\sum_{|T|\le K}c_T
 =2^{-m}\sum_{k=0}^K[z^k]P_{\mathcal V}(z),
\end{equation}
where $[z^k]$ extracts the coefficient of $z^k$. Thus we need only the coefficients of $P_{\mathcal V}(z)$ through degree $K$.

Direct enumeration would require considering all subsets of $\mathcal V$ of size at most $K$. Following Ref.~\cite{PatelRegts2017}, we first compute $\log P_{\mathcal V}(z)$ through degree $K$. We will express these coefficients in terms of $\log P_S(z)$ for subsets $S$ of small connected sets.

The identity path gives $P_{\mathcal V}(0)=c_\varnothing=1$, so we can expand the logarithm as a formal power series,
\begin{equation}
 \log P_{\mathcal V}(z)=\sum_{r=1}^\infty\frac{(-1)^{r+1}}{r}
 \big(P_{\mathcal V}(z)-1\big)^r.
\end{equation}
To identify the vertices involved in each term, expand
\begin{equation}
 (P_{\mathcal V}(z)-1)^r=\sum_{\substack{\varnothing\ne S_i\subseteq\mathcal V\\1\le i\le r}}
 c_{S_1}\cdots c_{S_r}z^{\sum_i|S_i|}.
\end{equation}
The sets $S_i$ may overlap or repeat. Since each is nonempty, only $r\le k$ can contribute to the coefficient of $z^k$. We can therefore group the terms at each degree by their union $T\equiv S_1\cup\cdots\cup S_r$. Let $L_T(z)$ collect all terms with union $T$, including the Taylor factors $(-1)^{r+1}/r$. Then
\begin{equation}
 \log P_{\mathcal V}(z)=\sum_{T\subseteq\mathcal V}L_T(z).
\end{equation}
Every term in $L_T(z)$ has degree $\sum_i|S_i|\ge |T|$, so only $|T|\le K$ matters through degree $K$.

We can recover $L_T(z)$ directly from the polynomials on subsets of $T$. Indeed, restricting the expansion to $S\subseteq T$ keeps exactly the terms whose union lies in $S$. Thus $\log P_S(z)=\sum_{R\subseteq S}L_R(z)$. M\"obius inversion on subsets gives
\begin{equation}
 L_T(z)=\sum_{S\subseteq T}(-1)^{|T|-|S|}\log P_S(z).
\end{equation}
To verify this, substitute the expansion of $\log P_S(z)$ into the sum. The coefficient of $L_R(z)$ is $\sum_{R\subseteq S\subseteq T}(-1)^{|T|-|S|}$, which equals one for $R=T$ and zero otherwise by the binomial theorem.

This formula also shows why disconnected sets contribute zero. Suppose $T=T_1\sqcup T_2$ with both parts nonempty and no edge between them. For any $S\subseteq T$, write $A\equiv S\cap T_1$ and $B\equiv S\cap T_2$. In the qubit graph no gate joins $A$ to $B$. In the gate graph, inactive gates separate the two parts along any shared wire. Since the input and the measurement for a fixed prefix factor over wires, $P_S(z)=P_A(z)P_B(z)$, so
\begin{equation}
 \log P_S(z)=\log P_A(z)+\log P_B(z).
\end{equation}
For fixed $A$, the terms containing $\log P_A(z)$ cancel in the inversion sum because $\sum_{B\subseteq T_2}(-1)^{|T_2|-|B|}=0$. The same argument with the parts exchanged cancels the terms containing $\log P_B(z)$. Hence $L_T(z)=0$.

Combining this cancellation with the degree bound gives
\begin{align}
 \log P_{\mathcal V}(z)
 &=\sum_{\substack{T\subseteq\mathcal V,\ |T|\le K\\T\text{ connected}}}
 \sum_{S\subseteq T}(-1)^{|T|-|S|}\log P_S(z)\\
 &\quad +O(z^{K+1}).
\end{align}
Only the outer set $T$ must be connected. For each such $T$, we compute $P_S(z)$ for every $S\subseteq T$ and expand each logarithm through degree $K$. Exponentiating the resulting sum through degree $K$ recovers the coefficients of $P_{\mathcal V}(z)$ through that degree exactly. Summing these coefficients and multiplying by $2^{-m}$ gives $q(s)$.

Every connected set of $t$ vertices is the set visited by a walk of length $2(t-1)$ that traverses each edge of a spanning tree twice. Since the graph has bounded degree, we can list all connected sets of size at most $K$ in $\poly(|\mathcal V|)2^{O(K)}$ time~\cite{PatelRegts2017}.

To compute $P_S(z)$, fix all labels outside $S$ to the identity and weight each path by $z^{|F(\pi)|}$. For the qubit graph, track the current Pauli string on $S$ and the subset of qubits visited so far. There are at most $4^{|S|}2^{|S|}=8^{|S|}$ entries, and the final subset determines the power of $z$. For the gate graph, enumerate the input and output labels of the gates in $S$ and count the active gates. Each gate has at most four input and output labels in total, so there are $2^{O(|S|)}$ assignments.

For each connected $T$, we enumerate all $2^{|T|}\le 2^K$ subsets $S$, including disconnected ones. Each polynomial operation through degree $K$ costs $\poly(K)$. The total work is therefore $\poly(n,\ell)2^{O(K)}$.
\end{proof}

\subsection{Bounds on visited qubits and active gates}\label{sec:partc-error}
Proposition~\ref{prop:partc-computing} shows how to compute the marginals of the truncated expansion efficiently for small $K$. We now ask how much error we incur by discarding paths that visit more than $K$ qubits or, for the gate graph, use more than $K$ active gates. By Lemma~\ref{lem:partc-paths}(a), the mean squared error is exactly the sum of the mean squared amplitudes of the discarded paths.

Both $V(\pi)$ and $A(\pi)$ depend only on the support history $h(\pi)$, so we group paths by their history. Fix the matching schedule. For each history $h$ starting at $\varnothing$, Lemma~\ref{lem:partc-paths}(b) gives
\begin{equation}
 \mu_h\equiv\sum_{\pi:\,h(\pi)=h}\E_{C,x}a_\pi^2
 =w(h)\,3^{-|T(h)|}.
\end{equation}
Here $w(h)$ is the weight in Eq.~\eqref{eq:readout-history-sum}, and $3^{-|T(h)|}$ is the projective readout factor for the final support $T(h)$.

For the bounds below, we allow the birth weight to vary by layer. Write $\mu_h(\boldsymbol\eta)$ for the weight obtained by replacing each birth factor $\beta$ in $w(h)$ by $\eta_j$ when $j$ gate layers remain, leaving the readout factor unchanged. Setting $\eta_j=\beta$ for all $j$ recovers $\mu_h$. Summing over the discarded histories gives
\begin{equation}
 \|\bar R_C-\widehat R_K\|_2^2
 =\sum_{h:\,|F(h)|>K}\mu_h .
 \label{eq:cost-moment-tail}
\end{equation}
For random matchings, the sum also includes the average over the schedule.

\begin{lemma}[Visited qubits and active gates]\label{lem:partc-counts}
Count visited qubits for any schedule, or active gates for independent uniform perfect matchings. In the latter case assume $K\le n/10$. For $\mathcal D\equiv\{h:|F(h)|>K\}$, $\rho\equiv6/5$ and all $\eta_j\ge0$,
\begin{equation}
 \sum_{h\in\mathcal D}\mu_h(\boldsymbol\eta)
 \le \rho^{-K}\exp\!\left(n\sum_{j=1}^{\ell}\eta_j\right).
 \label{eq:partc-count-tail}
\end{equation}
\end{lemma}
\begin{proof}
Our goal is to bound the total weight of histories that start from the empty support and visit more than $K$ distinct qubits. After a birth or a gate, however, the support may be nonempty and some qubits may already have been visited. To apply induction to the remaining circuit, we therefore prove a more general bound.

Fix a set $J$ of qubits and consider the number of distinct qubits visited outside $J$ during the remaining evolution. We assign the current support $S$ the weight
\begin{equation}
 v_J(S)\equiv2^{-|J|}3^{|S|}\one\{S\subseteq J\}.
\end{equation}
This choice has two useful properties. First, $v_\varnothing$ is exactly our initial unit weight on the empty support. Second, if we apply the readout directly to $v_J$, the factor $3^{-|S|}$ cancels $3^{|S|}$ for each $S\subseteq J$. Thus the total readout weight is one for every $J$,
\begin{equation}
 \sum_S v_J(S)3^{-|S|}=2^{-|J|}\sum_{S\subseteq J}1=1.
\end{equation}
Starting with $v_J$ at any point, we claim that the total readout weight of continuations visiting at least $k$ distinct qubits outside $J$ is at most
\begin{equation}
 \rho^{-k}\prod_{\text{remaining noise locations}}(1+\eta),
\end{equation}
where $\eta$ is the birth weight at each location. To see why this claim suffices, take $J=\varnothing$ and $k=K$ at the start of the circuit. Then $v_\varnothing$ gives the required initial condition, and every discarded history visits at least $K$ qubits. Since each layer has $n$ noise locations, the claim implies
\begin{equation}
 \sum_{h\in\mathcal D}\mu_h(\boldsymbol\eta)
 \le \rho^{-K}\prod_{j=1}^{\ell}(1+\eta_j)^n
 \le \rho^{-K}\exp\!\left(n\sum_{j=1}^{\ell}\eta_j\right),
\end{equation}
which is Eq.~\eqref{eq:partc-count-tail} for visited qubits.

To prove the claim, we work backward from the measurement, inducting on the number of remaining operations. At readout, the second property gives weight one for $k=0$. For $k>0$ the weight is zero since no further visits are possible. At each step we apply the induction hypothesis to the circuit after the next operation. If this operation can add one new qubit, we may lower the remaining requirement to $\max\{k-1,0\}$, increasing the bound by at most $\rho$.

Consider a gate crossing from $i\in J$ to $j\notin J$. On the pair, the weights of $v_J$ are proportional to $(1,3,0,0)$ in the order $\varnothing,\{i\},\{j\},\{i,j\}$. Equation~\eqref{eq:profile-active-gate} changes them to $(1,3/5,3/5,9/5)$ with the same normalization. Equivalently,
\begin{equation}
 v_J\longmapsto\tfrac25 v_{J\setminus\{i\}}+\tfrac25 v_{J\cup\{j\}} .
\end{equation}
Only $j$ can be newly visited outside $J$. In either branch at least $k-1$ of the required qubits must therefore be visited outside $J\cup\{j\}$ later, hence also outside the updated set. The two coefficients sum to $4/5$, so the multiplier is at most $4\rho/5\le1$. A gate entirely inside or outside $J$ preserves $v_J$ and adds no visit outside $J$.

At a noise location $i$, the no-birth weights are bounded by $v_J$ since $u\le1$. A birth adds $i$ to a support $S$ with weight $\eta v_J(S)$. If $i\notin J$, this equals $(2\eta/3)v_{J\cup\{i\}}(S\cup\{i\})$. If $i\in J$, the corresponding factor is only $\eta/3$. Allowing one fewer visit on the birth branch thus gives a multiplier at most $1+2\rho\eta/3\le1+\eta$, completing the induction.

\medskip

We now count active gates for independent uniform perfect matchings. A gate inside $J$ can be active even though it visits no new qubit. For a uniform matching, such pairs are rare while $J$ is small. We use the same induction for $k$ active gates, requiring $|J|+k\le n/10$ whenever $k>0$. This holds initially. On a birth we may again ask for one fewer gate, so adding a qubit to $J$ preserves the condition. For $k=0$ we simply use the preceding bound on all histories.

Within each layer, expose the partner of an unmatched qubit in $J$ first. Ask for one fewer active gate whether the pair is inside or crossing. This preserves the condition since $J$ grows by at most one. The conditional probability $p$ of an inside partner starts below $1/10$ and can only decrease: each exposure removes at least one qubit of $J$ from the unmatched qubits, and the update affects only the matched pair. The mean multiplier per exposure is therefore at most
\begin{equation}
 p\rho+(1-p)\tfrac45\rho\le\tfrac{41}{50}\rho<1 .
\end{equation}
Once no unmatched qubit of $J$ remains, all remaining gates in the layer are inactive. Iterating this one-pair estimate proves the same bound for active gates.
\end{proof}

\subsection{Truncation at variable accuracy}\label{sec:partc-log}
A direct count incurs an exponent of order $n\ell\beta$. To keep the cost polynomial in both $n$ and $1/\epsilon$, we reduce this exponent to $O(n\beta+\ell)$, uniformly in the window length.

\begin{proposition}[Truncation under noiseless mixing]\label{prop:partc-log}
Suppose $n\beta\le g\log n$ for fixed $g$. Use visited qubits on a fixed bounded-degree interaction graph satisfying $\log X_j^\star\le\log 2+Cn e^{-cj}$ for every $j\ge1$ and fixed $C,c>0$, or active gates for independent uniform perfect matchings. For some constant $r>1$, all sufficiently large $n$, $\ell\ge1$ and $0\le K\le n/10$,
\begin{equation}
 \|\bar R_C-\widehat R_K\|_2^2\le r^{-K}e^{O(n\beta+\ell)} .
 \label{eq:partc-log}
\end{equation}
For $0<\epsilon<1/2$ and $\ell\le A\log(n/\epsilon)$ with fixed $A$, sampling the retained law to mean TV error $\epsilon/2$ costs $\poly(n,1/\epsilon)$ operations.
\end{proposition}
\begin{proof}
Let $\mathcal D$ be the histories discarded by the cutoff $K$. We start from the error formula~\eqref{eq:cost-moment-tail}. Applying Lemma~\ref{lem:partc-counts} directly with $\eta_j=\beta$ gives
\begin{equation}
 \|\bar R_C-\widehat R_K\|_2^2
 =\sum_{h\in\mathcal D}\mu_h\le\rho^{-K}e^{n\ell\beta}.
\end{equation}
When both $n\beta$ and $\ell$ are of order $\log n$, this estimate requires a cutoff of order $\log^2 n$ even for fixed accuracy. It charges every birth equally, although a birth followed by many random gates has less influence on the readout.

We account for this mixing by splitting each history weight into two factors. When $j$ gate layers remain, choose $w_j\ge1$ and set $\eta_j^-\equiv\beta/w_j$ and $\eta_j^+\equiv\beta w_j$. Each birth then contributes $\sqrt{\eta_j^-\eta_j^+}=\beta$ to the geometric mean, and all other factors are unchanged. Thus Cauchy--Schwarz gives
\begin{align}
 \|\bar R_C-\widehat R_K\|_2^2
 &=\sum_{h\in\mathcal D}\sqrt{\mu_h(\boldsymbol\eta^-)\mu_h(\boldsymbol\eta^+)}\\
 &\le\sqrt{\bigg(\sum_{h\in\mathcal D}\mu_h(\boldsymbol\eta^-)\bigg)b_\varnothing(\boldsymbol\eta^+)} .
\end{align}
In the second factor we extended the sum from discarded histories to all histories starting at $\varnothing$ and used $\sum_h\mu_h(\boldsymbol\eta^+)=b_\varnothing(\boldsymbol\eta^+)$ by Eq.~\eqref{eq:readout-history-sum}.

For the first factor, substituting $\eta_j^-=\beta/w_j$ into Eq.~\eqref{eq:partc-count-tail} gives
\begin{equation}
 \sum_{h\in\mathcal D}\mu_h(\boldsymbol\eta^-)
 \le \rho^{-K}\exp\!\left(n\beta\sum_{j=1}^{\ell}\frac{1}{w_j}\right).
\end{equation}
Increasing $w_j$ reduces this first factor but increases the birth weight $\eta_j^+=\beta w_j$ in the second. Equation~\eqref{eq:weighted-readout-bound} allows quadratic growth in $j$, so we choose $j^2$ to make the reciprocal weights summable before capping them. To keep $\eta_j^+$ small even far from the readout, set
\begin{equation}
 w_j\equiv\min\{j^2,\log n\}.
\end{equation}
Then
\begin{equation}
 \sum_{j=1}^{\ell}\frac1{w_j}\le\sum_{j\ge1}\frac1{j^2}+\frac{\ell}{\log n}.
\end{equation}
Since $n\beta\le g\log n$, the first factor is at most $\rho^{-K}e^{O(n\beta+\ell)}$.

For the second factor, consider the last $s\equiv\min\{\ell,\ceil{A_0\log n}\}$ rounds with $A_0$ sufficiently large. The assumed mixing bound (Theorem~\ref{thm:partb-collision} for random matchings) and $\eta_j^+\le j^2\beta$ allow us to apply Eq.~\eqref{eq:weighted-readout-bound} directly. For every incoming support, the readout weight is at most $e^{O(n\beta)}$ times its value with noise omitted in these $s$ rounds. If $s=\ell$, omitting this noise leaves the empty support unchanged, giving readout weight one. If $s<\ell$, the earlier rounds preserve the profile upper bound $F_1$ by Eq.~\eqref{eq:product-profile-layers}, since $\eta_j^+\le b\nu\log n\le\nu$ for every $j$. The noiseless readout from $F_1$ is $X_s^\star=O(1)$ by the choice of $A_0$. Thus $b_\varnothing(\boldsymbol\eta^+)\le O(1)e^{O(n\beta)}$. Substituting both bounds into Cauchy--Schwarz gives Eq.~\eqref{eq:partc-log} with $r\equiv\sqrt\rho$.

\medskip
We can take $K=O(1+n\beta+\ell+\log(1/\epsilon))$ to make the squared error at most $\epsilon^2$. If the required cutoff exceeds $n/10$, direct propagation of all $4^n$ coefficients already costs $\poly(n,\ell)2^{O(K)}$. Otherwise Proposition~\ref{prop:partc-computing} gives this cost per marginal. At most $n$ evaluations suffice (Sec.~\ref{sec:sampling-cost}), and Eq.~\eqref{eq:main-marginal-guarantee} gives the claimed error.
\end{proof}

\begin{proposition}[Active gates at constant dissipation]\label{prop:full-active}
Assume independent exact unitary $2$-design gates. Suppose $\nu$ is bounded below by a positive constant and $n\beta\le g\log n$ for fixed $g$. For any fixed schedule, including incomplete matchings, the retained circuit admits a sampler with mean TV error at most $\epsilon/2$ in $\poly(n,\ell,1/\epsilon)$ work. The same guarantee holds for the full depth-$d$ circuit in $\poly(n,d,1/\epsilon)$ work from a pure product input if $X_d^\star\le n^a$ for fixed $a>0$.
\end{proposition}
\begin{proof}
For a fixed schedule, two occupied qubits may repeatedly interact, so the random matching argument of Lemma~\ref{lem:partc-counts} need not apply. Instead, we use dissipation to bound the weight of paths with many occupied wires. Every active gate has at least one nonidentity input. Except in the first layer of the full circuit, each such input is the output of a noise channel.

Let $N(\pi)$ count the nonidentity outputs of all noise locations before the projective measurement. We will bound the weighted sum of squared path amplitudes with an extra factor $r^{N(\pi)}$ for some constant $r>1$. This gives an exponentially small factor $r^{-k}$ when we restrict the original sum to paths with $N(\pi)\ge k$. To obtain this weighted sum, recall the noise update in Lemma~\ref{lem:support-weights}. Each occupied output contributes $u$ if its input was occupied and $\beta$ if it arose from a birth. Thus replacing $(u,\beta)$ by $(ru,r\beta)$ multiplies each support history weight by exactly $r^{N(\pi)}$.

Since $u=1-\nu$ is bounded away from one, choose a constant $r>1$ with $\limsup_{n\to\infty}ru<1$. Then $z=r\beta/(1-ru)=O(\beta)$ and $ru(1+z)\le1$ for large $n$. Lemma~\ref{lem:stationary-comparison} therefore bounds each modified readout weight by $(1+z)^n$ times its noiseless value. Summing over the initial supports gives
\begin{equation}
 \sum_\pi r^{N(\pi)}\E_{C,x}a_\pi^2\le (1+z)^n M,
 \label{eq:full-active-moment}
\end{equation}
where $M$ is the noiseless readout weight for the same input. We now relate $N(\pi)$ to the number of active gates in each circuit.

For the retained circuit we start from $I/2^n$ immediately before the first noise layer. Thus $M=1$, and every active gate is counted by at least one of the $N(\pi)$ wires.

For the full circuit we average the first gate layer before applying the comparison, so $M=X_d^\star$. Only that first layer has no preceding noise. Each of its active gates leaves at least one occupied output, which remains occupied through the next noise channel on every nonzero path by trace preservation. Hence the first layer also has at most $N(\pi)$ active gates. This argument assumes $d\ge2$. A single layer can be sampled directly.

In either case, more than $K$ active gates imply $N(\pi)>K/2$. By path orthogonality and Eq.~\eqref{eq:full-active-moment}, the squared truncation error is therefore bounded by
\begin{align}
 \sum_{\pi:\,|A(\pi)|>K}\E_{C,x}a_\pi^2
 &\le r^{-K/2}\sum_\pi r^{N(\pi)}\E_{C,x}a_\pi^2\\
 &\le r^{-K/2}(1+z)^n M.
\end{align}
Since $nz=O(\log n)$ and $M$ is polynomial in $n$, $K=O(\log(n/\epsilon))$ suffices for squared error at most $\epsilon^2$. A product input preserves path orthogonality and component factorization, so Proposition~\ref{prop:partc-computing} and Eq.~\eqref{eq:main-marginal-guarantee} give the claimed costs and errors. Direct simulation covers the finitely many smaller sizes.
\end{proof}

\subsection{Proof of Theorem~\ref{thm:main-sampling}}\label{sec:assembly}
\begin{proof}
We prove a mean TV error bound of $\epsilon$. Replacing $\epsilon$ by $\epsilon\delta$ then gives the theorem. The idea is to sample the last $\ell$ layers starting from the known product state $\tau_{\mathcal N}^{\otimes n}$. Recall from Eq.~\eqref{eq:assembled-sampling-bound} that the two steps contribute separately to the error,
\begin{align}
 \E_C\TV(P_C,Q_C)
 &\le \E_C\TV(P_C,R_C^{(\ell)})\\
 &\quad+\E_C\TV(R_C^{(\ell)},Q_C).
\end{align}
We will use Corollary~\ref{thm:main-forgetting} to bound the first term by $\epsilon/2$ and the sampling algorithms above to bound the second by $\epsilon/2$.

Two cases allow us to simulate the entire circuit directly. If $\log(2/\epsilon)>\alpha n$, then $n=O(\log(1/\epsilon))$, so even full state propagation costs $\poly(n,d)4^{O(n)}=\poly(n,1/\epsilon)$ at polynomial depth. Direct simulation also covers the finitely many small sizes. On the chain, if the depth is below the threshold in Corollary~\ref{thm:main-forgetting}, then $d=O(\log(n/\epsilon))$ and Sec.~\ref{sec:chain-sampler} samples all $d$ layers exactly in polynomial time.

In the remaining cases, take $\ell=\ceil{L\log(n/\epsilon)}$ as in Corollary~\ref{thm:main-forgetting}. Its depth and dissipation conditions hold after adjusting the constants, since $\log(2/\epsilon)\le 2\log(1/\epsilon)$ for $\epsilon<1/2$. This gives the first bound. For the second, the retained circuit starts from the known product state $\tau_{\mathcal N}^{\otimes n}$. On the chain, Sec.~\ref{sec:chain-sampler} samples it exactly. On local graphs and independent uniform perfect matchings, Theorem~\ref{thm:partb-collision} supplies the mixing bound required by Proposition~\ref{prop:partc-log}. Local graphs have bounded degree by the radius-one ball bound. For arbitrary matchings we use Proposition~\ref{prop:full-active}. Thus the second term is at most $\epsilon/2$ in every case, with $\poly(n,1/\epsilon)$ work per circuit. Adding the two bounds gives the required mean error bound.
\end{proof}

\medskip
\begin{corollary}[Sampling at small total dissipation]\label{cor:window-transition}
Consider a fixed local schedule or independent uniform perfect matchings under the gate and input assumptions of Theorem~\ref{thm:main-sampling}. If $\log n=o(d)$ and $nd\nu=O(1)$, applying the readout kernel $\mathcal K$ to a uniform string gives mean TV error at most $\tfrac12 e^{-nd\nu/4}+o(1)$.
\end{corollary}
\begin{proof}
Choose $\ell$ a sufficiently large multiple of $\log n$ so that $X_{\ell+1}^\star\le2+o(1)$ by Eq.~\eqref{eq:mixing-M}. Since $n\beta\le n\nu^2=o(1)$, Eq.~\eqref{eq:physical-readout-bound} gives $D_\ell,M_\ell\le1+o(1)$. For $m=d-\ell-1$, we have $n(1-u^m)=nd\nu+o(1)$. Equations~\eqref{eq:prefix-forgetting-collision} and~\eqref{eq:cut-normalized-purity} thus give $V_\ell^\circ\le e^{-nd\nu/2}+o(1)$. The projective reference law is within $\tfrac12\sqrt{M_\ell-1}=o(1)$ of uniform in mean TV distance. Adding the prefix error $\tfrac12\sqrt{V_\ell^\circ}$ and applying the common readout proves the claim.
\end{proof}

\begin{corollary}[Arbitrary matchings at fixed accuracy]\label{cor:partc-fixed}
For every schedule, including incomplete matchings, fix $G>0$ and $0<\epsilon<1/2$. If $n\beta\le G\nu$ and $d\nu\ge\log n+C_{G,\epsilon}$, mean TV error $\epsilon$ is achievable in $\poly(n,d)$ work.
\end{corollary}
\begin{proof}
Take $\ell=\ceil{L/\nu}$ with $L\equiv C[G+\log(1/\epsilon)]$ and $C_{G,\epsilon}\equiv L+2$. Then $(d-\ell-1)\nu\ge\log n$, so Proposition~\ref{prop:arbitrary-forgetting} gives $V_\ell^\circ\le\epsilon^2$ and hence mean TV error at most $\epsilon/2$ from the prefix. For the retained circuit, $n\ell\beta\le G(L+1)=O(1)$. Taking $F=V$ and $\eta_j=\beta$ in Eq.~\eqref{eq:partc-count-tail} gives squared error $O(\rho^{-K})$. A constant $K$ therefore suffices by Eq.~\eqref{eq:main-marginal-guarantee}. Even on an unbounded-degree graph, we can sum the exact visited sets through size $K$ in $n^{O(K)}\poly(d)$ work using the masks in Proposition~\ref{prop:partc-computing}.
\end{proof}

\section{Hardness from depolarizing noise}\label{sec:hardness-main}
In this appendix, we prove Theorem~\ref{thm:main-transition}. For small $\nu$, we first show how to sample the same circuit with depolarizing noise of strength $p\le3\nu/2$ using a sampler for $\mathcal N$. We then use the samples directly in part~(ii) and estimate an ideal output probability by extrapolation in part~(i).

\subsection{A one-call reduction}\label{app:general-reduction}\label{sec:hardness}\label{app:reduction}

We fix a schedule of $d$ layers on $n$ qubits with a perfect first matching. We take the input to be $\ket{0}^{\otimes n}$ and measure in the computational basis. We denote the singular values of the Bloch matrix $T$ of $\mathcal N$ by $s_1\ge s_2\ge s_3$.

\begin{proposition}[Simulation of depolarizing noise]\label{prop:polar-reduction}
For independent Haar gates and $\det T>0$, one call to a sampler for $\mathcal N$ simulates depolarizing noise of strength $p\equiv1-s_3\le3\nu/2$ on every qubit after every layer with no increase in mean TV error.
\end{proposition}
\begin{proof}
For a fixed circuit $C$, we modify the gates by random single-qubit rotations, call the sampler once and process the output bits. We first show that, for an exact sampler, averaging over these random choices gives the desired distribution. To simulate depolarization of strength $1-s_3$, we need the map $\mathbf r\mapsto s_3\mathbf r$ between gates and only $\langle Z\rangle=s_3r_z$ at readout. We first obtain a factor of at least $s_3$ in each case and then reduce both factors to $s_3$ by adding noise.

Inside the circuit, we absorb rotations on either side of $\mathcal N$ into the adjacent gates. Since $\det T>0$, we can choose the rotations by singular value decomposition to bring $T$ to $\operatorname{diag}(s_1,s_2,s_3)$. Conjugating the resulting channel by a uniformly random single-qubit Clifford permutes the axes with random signs~\cite{Dankert2009}. Averaging thus cancels the translation and gives
\begin{align}
 \mathbf r\longmapsto \frac{s_1+s_2+s_3}{3}\mathbf r .
\end{align}

At readout there is no subsequent gate, so we can rotate only the input to $\mathcal N$. The measured expectation is $\langle Z\rangle=t_z+(T^{\mathsf T}\hat{\mathbf z})\cdot\mathbf r$. We choose the input rotation so that the second term becomes $\|T^{\mathsf T}\hat{\mathbf z}\|r_z$. Applying $X$ before the rotation reverses the sign of this term, and flipping the reported bit reverses both signs. Applying the two flips together with probability $1/2$ therefore cancels $t_z$ and gives
\begin{align}
 \langle Z\rangle=\|T^{\mathsf T}\hat{\mathbf z}\|r_z .
\end{align}

Both factors are at least $s_3$, the smallest singular value of $T$. We denote either factor by $\lambda$. With probability $1-s_3/\lambda$, we apply a uniformly random Pauli from $\{I,X,Y,Z\}$ after the internal channel or report a fair bit at readout. The Pauli averages the Bloch vector to zero and the fair bit has zero mean sign. Thus the resulting factor is $(s_3/\lambda)\lambda=s_3$. We make these choices independently at each location and absorb each additional Pauli into the next gate. By linearity the averaged channels and measurement operators give the full depolarizing output distribution even for entangled inputs. This requires $O(nd)$ additional operations.

For an approximate sampler, we first fix $C$. Since processing the bits cannot increase TV distance, convexity bounds the error by the average sampler error over the modified circuits. To average over $C$, we now fix the rotations and Paulis. The modified gates remain independent and Haar random, so the mean TV error is at most that of the original sampler.

It remains to bound $p$. The Fujiwara--Algoet inequality gives $s_2-s_3\le1-s_1$~\cite{Ruskai2002}. Multiplying by $s_2+s_3\le1+s_1$ yields $s_2^2-s_3^2\le1-s_1^2$. Thus $3\nu=\sum_i(1-s_i^2)\ge2(1-s_3^2)$ by Eq.~\eqref{eq:general-noise-parameters}, and
\begin{align}
 p=1-s_3=\frac{1-s_3^2}{1+s_3}\le\frac{3\nu}{2(1+s_3)} ,
 \label{eq:reduction-strength-overview}
\end{align}
concluding the proof.
\end{proof}

\subsection{Proof of Theorem~\ref{thm:main-transition}}\label{app:toc-conditional-transitions-at-two-accuracy-scales}

Suppose that a polynomial-time classical sampler achieves the mean TV error in either part of the theorem. In both cases $nd\nu=O(\log n)$, so $\nu=o(1)$. Thus $\det T>0$ for large $n$, since otherwise the Fujiwara--Algoet inequalities give $s_1+s_2+s_3\le1$ and hence $\nu\ge2/3$. By Proposition~\ref{prop:polar-reduction}, we can sample with depolarizing noise at the same accuracy.

We first prove part~(ii). At each of the $nd$ locations, depolarization replaces the qubit by the maximally mixed state with probability $p$. Conditional on no replacement, the circuit is ideal. Thus the TV distance to the ideal distribution is at most $ndp$ by the union bound. Since the sampler has mean TV error at most $\epsilon$, the triangle inequality bounds its mean TV error relative to the ideal distribution by
\begin{align}
 \epsilon+ndp\le\epsilon+\tfrac32 nd\nu .
 \label{eq:fixed-accuracy-overview}
\end{align}
Taking $nd\nu\le c_0<2(\epsilon_{\rm h}-\epsilon)/3$ contradicts the ideal sampling assumption.

In part~(i), we allow $nd\nu\le B\log n$ for any fixed $B>0$, so the bound in Eq.~\eqref{eq:fixed-accuracy-overview} can exceed one. We instead estimate the ideal probability of $0^n$. For $p>0$, we extrapolate from several noise strengths $p'\ge p$ for the same circuit as in Theorem~4 of Ref.~\cite{Go2026}. We show that for sufficiently large $a_B$, a mean TV error of at most $n^{-a_B}$ gives the required precision.

We first construct a sampler at any $p'\in[p,1]$. Equation~(7) of Ref.~\cite{Go2026} also includes noise before the first layer. On $\ket{0}^{\otimes n}$ this amounts to independent bit flips with probability $p/2$, which we absorb into the first gates. All gates, including those on unmatched sites, are Haar random for each schedule. We can therefore absorb additional Pauli errors into the gates to increase the strength in all $d+1$ noise layers to $p'$ without increasing the mean TV error (Definition~4 and Corollary~2 of Ref.~\cite{Go2026}).

For random matchings we keep the supplied schedule fixed across queries. For each schedule and each Pauli error history, averaging over the first perfect Haar layer gives mean output probability $2^{-n}$ [Eq.~(A13) of Ref.~\cite{Go2026}]. The extrapolation bounds thus hold after averaging over schedules. Each query preserves the Haar distribution conditional on the schedule, so we need only the joint mean TV error over schedules and gates.

We now estimate the probability of $0^n$ at each strength. For $p=0$ we apply this step directly to the ideal circuit. We write $P_C,Q_C$ for the target and sampler distributions at the queried strength.

The TV bound controls the average error over strings, whereas we need the error for $0^n$. Following Lemma~1 of Ref.~\cite{Go2026}, we draw a uniform string $X$ independently of $C$ and absorb the corresponding bit flips into the last gates. Depolarization commutes with the flips, so the probability of $X$ in the modified circuit equals that of $0^n$ in the original circuit. We now denote the modified circuit by $C$. Its distribution is the same for every $X$ by Haar invariance, so $C$ and $X$ are independent.

To estimate $P_C(X)$, we use Stockmeyer's algorithm to approximate $Q_C(X)$, the fraction of the sampler's random strings that produce $X$. We take the relative error and failure probability to be at most $n^{-a_B}$. On success, the additive error with respect to $P_C(X)$ is at most
\begin{align}
 |P_C(X)-Q_C(X)|+n^{-a_B}Q_C(X).
\end{align}
Summing over all strings gives $2\TV(P_C,Q_C)+n^{-a_B}$. Since $\E_C\TV(P_C,Q_C)\le n^{-a_B}$, the average of this bound over $C$ and a uniform $X$ is at most $3\cdot2^{-n}n^{-a_B}$.

By Markov's inequality the bound exceeds $2^{-n}n^{-a_B/2}$ with probability at most $3n^{-a_B/2}$. Including the failure of Stockmeyer's algorithm gives a failure probability of at most $4n^{-a_B/2}$ per estimate.

For $p>0$, it remains to verify that these estimates suffice for extrapolation. Since $p\le3\nu/2=o(1)$, we have $p\le1/3$ for large $n$ as required by Lemma~7 of Ref.~\cite{Go2026}. By Eq.~\eqref{eq:reduction-strength-overview}, $n(d+1)p\le3nd\nu\le3B\log n$. Hence the noise-dependent factor in the allowed additive error [Eq.~(B1) of Ref.~\cite{Go2026}] satisfies
\begin{align}
 e^{-4e^2n(d+1)p}\ge n^{-12e^2B}.
\end{align}
Since $d$ is polynomially bounded and $\epsilon_0,\delta_0$ are inverse polynomial, a sufficiently large $a_B$ meets the precision requirement. A union bound over the polynomially many queries costs only a polynomial factor, so we can choose the same $a_B$ to meet the failure requirement as well.

Thus, by extrapolation for $p>0$ or direct estimation for $p=0$, we obtain the ideal probability to additive error $2^{-n}\epsilon_0$ with failure probability at most $\delta_0$. This solves the assumed average-case $\#\mathrm P$-hard problem within the polynomial hierarchy, contradicting noncollapse.

\section{Sampling at fixed noise on the one-dimensional chain}\label{app:strong-details}\label{sec:strong-main}
Here and in Appendix~\ref{app:fixed-beyond}, we prove Theorem~\ref{thm:main-strong} by establishing the following mean error bound and then replacing $\epsilon$ by $\epsilon\delta$. For circuits drawn as in the theorem, we construct a sampler whose output distribution $Q_C$ satisfies
\begin{equation}
 \E_C\TV(P_C,Q_C)\le\epsilon
\end{equation}
in $\poly(n,d,1/\epsilon)$ time. Thus Eq.~\eqref{eq:sampling-target} holds in $\poly(n,d,1/\epsilon,1/\delta)$ time for arbitrary depth $d$. In both appendices the gates are independent exact unitary $2$-designs, the input is an efficiently specified product state, and $\E_C$ averages over the gates.

For part (i), we first show that the chain forgets a single reset exponentially fast, even when the pair is entangled with the rest of the chain (Secs.~\ref{app:bulk-cone-chain}--\ref{app:chain-decay}). We then bound the total error of successive resets and sample the resulting circuit exactly (Secs.~\ref{app:chain-assembly} and~\ref{app:chain-sampling}).

\subsection{Forgetting a single reset}\label{app:quadratic-contraction}\label{app:bulk-cone-chain}\label{app:chain-proof}
We write the reset of Sec.~\ref{sec:contraction-main} on a pair $A$ as the channel
\begin{equation}
 \mathcal D_A(X)\equiv\tfrac14 I_A\otimes\Tr_A X .
 \label{eq:reset-channel}
\end{equation}
A unitary $2$-design is also a $1$-design, so a reset followed by the supplied gate equals the average over that gate.

Consider a gate on a pair $A$ in the 1D chain. Compare two evolutions from the same arbitrary state, one with a reset immediately before this gate and one without. Let $Y$ be the difference of the two full states after $\ell$ layers, counting the layer of this gate first. If $P$ and $P'$ are the output distributions after any common continuation $\Psi$ including the final measurement, contractivity gives
\begin{equation}
 \TV(P,P')=\tfrac12\|\Psi(Y)\|_1\le\tfrac12\|Y\|_1.
 \label{eq:chain-single-tv}
\end{equation}
Thus we can bound the effect of the reset at any later time by following it for just $\ell$ layers.

The forward light cone of $A$ reaches $2\ell$ sites in these layers. We include a margin of $m$ further gates on each side of every row [Fig.~\ref{fig:reset-cone}(b)]. Let $\Phi$ be the evolution, including noise, inside this enlarged cone of $N\equiv2\ell+4m$ wires, and let $R$ comprise the remaining wires and any external reference. Once a wire enters the cone it stays there. We can therefore move all operations outside the cone during these layers before the reset, preserving their relative order. The resulting input $\rho$ may be entangled across the cone and $R$. Writing $\Id$ for the identity map, we have
\begin{equation}
 Y\equiv\big[\Phi(\Id-\mathcal D_A)\otimes\Id_R\big](\rho).
 \label{eq:single-reset-difference}
\end{equation}

\begin{proposition}[Forgetting a single reset]\label{prop:single-reset-forgetting}
For every fixed single-qubit channel with $\nu>0$, there exist an integer $m\ge1$ and constants $K,c>0$ depending only on the channel such that, for every $\ell\ge1$ and every pair $A$ whose enlarged cone fits inside the chain,
\begin{equation}
 \E_\Phi\|Y\|_1\le K e^{-c\ell}.
 \label{eq:single-reset-forgetting}
\end{equation}
The average is over independent exact unitary $2$-design gates in the cone. The bound holds for every input $\rho$ independent of these gates and every reference system $R$.
\end{proposition}

We prove the proposition in two steps. Lemma~\ref{lem:chain-cone-gain} bounds the mean square of the joint trace norm by a sum of Pauli weights on the cone alone. Lemma~\ref{lem:chain-edge-bulk} shows that this sum decays exponentially with $\ell$.

\subsection{Reduction to Pauli weights}\label{app:chain-column}
Fix the gates of the cone. Since $Y$ is Hermitian, the trace norm in Eq.~\eqref{eq:chain-single-tv} is the maximum of $\Tr(\Lambda Y)$ over Hermitian observables $\Lambda$ on the cone and $R$ with $\Lambda^2\le I$. It therefore suffices to bound $|\Tr(\Lambda Y)|$ uniformly over all such observables. We expand $\Lambda$ on the cone wires alone as $\Lambda=\sum_P P\otimes\Lambda_P$, where $P$ runs over the $N$-qubit Pauli strings and the $\Lambda_P$ are Hermitian operators on $R$. Pauli orthogonality gives $\sum_P\Lambda_P^2=2^{-N}\Tr_{\rm cone}\Lambda^2\le I_R$.

Moving the evolution in $Y$ onto the observable gives $L_P\equiv(\Id-\mathcal D_A)^\dagger\Phi^\dagger(P)$ for each $P$, where the dagger denotes the adjoint map. Applying Cauchy--Schwarz in the state $\rho$ gives
\begin{align}
 |\Tr(\Lambda Y)|^2
 &=\Big|\sum_P\Tr[\rho(L_P\otimes\Lambda_P)]\Big|^2\\
 &\le\sum_P\Tr[\rho(L_P^2\otimes I_R)]\,
       \sum_P\Tr[\rho(I\otimes\Lambda_P^2)].
\end{align}
The second factor is at most one. Maximizing over $\Lambda$ and writing $\rho_{\rm cone}\equiv\Tr_R\rho$, we obtain
\begin{equation}
 \|Y\|_1^2\le\Tr\Big(\rho_{\rm cone}\sum_P L_P^2\Big).
\end{equation}

We now average over the cone gates. Conjugating the input by any Pauli string commutes with the reset and can be absorbed into the first gate on each wire without changing its second moments. Thus the average of $\sum_P L_P^2$ commutes with every Pauli string and is a multiple of the identity. Denote this multiple by $Z_\ell$, so that
\begin{equation}
 \E\sum_P L_P^2=Z_\ell I.
\end{equation}
Since $\rho$ is independent of the cone gates, it follows that
\begin{equation}
 \E\|Y\|_1^2\le\Tr(\rho_{\rm cone} Z_\ell I)=Z_\ell.
\end{equation}

To compute $Z_\ell$, take the normalized trace and expand each $L_P$ in input Pauli strings $Q$. The map $\Id-\mathcal D_A$ annihilates $Q$ if it acts trivially on $A$ and leaves it unchanged otherwise. Hence
\begin{align}
 Z_\ell&=2^{-N}\E\sum_P\Tr(L_P^2)\\
 &=\sum_Q\sum_P\E\!\left[\big(2^{-N}\Tr(QL_P)\big)^2\right]\\
 &=\sum_Q\sum_P\E\!\left[\big(\Tr[P\Phi((\Id-\mathcal D_A)(Q/2^N))]\big)^2\right]\\
 &=\sum_{Q:\,Q|_A\ne I_A}\sum_P\E\!\left[\big(\Tr[P\Phi(Q/2^N)]\big)^2\right].
\end{align}
For each input $Q/2^N$, let $w_S^{(k)}(Q)$ be the Pauli weight on support $S$ after $k$ rows of the cone, as in Eq.~\eqref{eq:twirled-support-coefficients}. Grouping the output strings $P$ by support gives
\begin{equation}
 w_S^{(\ell)}(Q)\equiv\sum_{P:\,\mathrm{supp}(P)=S}\E\!\left[\big(\Tr[P\Phi(Q/2^N)]\big)^2\right].
\end{equation}
Thus the inner sum over $P$ is $\sum_S w_S^{(\ell)}(Q)$. Since the updates in Lemma~\ref{lem:support-weights} are linear, the combined weights
\begin{equation}
 w_S^{(k)}\equiv\sum_{Q:\,Q|_A\ne I_A}w_S^{(k)}(Q)
\end{equation}
obey the same updates. At the input, $Q/2^N$ has a single nonzero Pauli coefficient, equal to one. Hence each surviving string contributes unit weight to its support. Counting the three choices $X,Y,Z$ on each site of $J$ gives
\begin{align}
 w_J^{(0)}&=\sum_{Q:\,Q|_A\ne I_A}\mathbf{1}\{\mathrm{supp}(Q)=J\}\\
 &=3^{|J|}\mathbf{1}\{J\cap A\ne\varnothing\}.\label{eq:chain-initial-weights}
\end{align}
Summing the combined weights at the exit now yields
\begin{equation}
 \E\|Y\|_1^2\le Z_\ell
 =\sum_{Q:\,Q|_A\ne I_A}\sum_S w_S^{(\ell)}(Q)
 =\sum_S w_S^{(\ell)}.
\end{equation}
We have thus proved the following lemma.

\begin{lemma}[A single reset]\label{lem:chain-cone-gain}
Evolve the initial weights in Eq.~\eqref{eq:chain-initial-weights} through the cone by the rules of Lemma~\ref{lem:support-weights}, and let $Z_\ell$ be their sum at the exit. For every input state $\rho$ independent of the cone gates and any size of $R$, we have
\begin{equation}
 \E\|Y\|_1^2\le Z_\ell,
\end{equation}
where $\E$ averages over the cone gates.
\end{lemma}

\subsection{Decay in the cone}\label{app:chain-decay}
Lemma~\ref{lem:chain-cone-gain} reduces the reset error to the total weight $Z_\ell$. It remains to show that $Z_\ell$ decays exponentially even though the cone gains two wires per layer.

The cone is built row by row [Fig.~\ref{fig:reset-cone}(b)]. Start with the gate on $A$ and $m$ gates on each side, then include every gate touching the previous row. Row $k$ has $k$ central gates reachable from $A$ and $m$ additional gates on each side. The last row reaches $\ell+2m-1$ sites beyond $A$ on either side, so the enlarged cone occupies $N=2(\ell+2m)$ wires.

Recall $u=1-\nu$ and write $Q_J^{(k)}=\sum_{S\subseteq J}w_S^{(k)}$ for the profile of Sec.~\ref{app:one-profile} after $k$ rows. With $[N]$ denoting all the wires of the enlarged cone, Eq.~\eqref{eq:chain-initial-weights} and Lemma~\ref{lem:chain-cone-gain} give the initial profile and the target at the exit,
\begin{align}
 Q_J^{(0)}&=4^{|J|}-4^{|J\setminus A|},\\
 Z_\ell&=Q_{[N]}^{(\ell)}.
\end{align}
The second term in $Q_J^{(0)}$ removes all strings that act as the identity on $A$. We omit the superscript when the row is clear.

Each new wire brings four possible Pauli labels. The margin gives the noise time to reduce this factor to $s$ before the wire reaches the central region. Since two wires enter per row, we need their combined factor $s^2$ to be small enough that $us^2<1$.

\begin{lemma}[Decay in the cone]\label{lem:chain-edge-bulk}\label{lem:chain-strict}
For $\nu>0$ we can choose a constant margin $m$ and a factor $s\ge1$ depending only on the channel such that
\begin{equation}
 Z_\ell\le C_m\,\ell\,[u s^2]^\ell,\qquad u s^2<1,
 \label{eq:chain-decay-rate}
\end{equation}
where the constant $C_m$ depends only on $m$.
\end{lemma}
\begin{proof}
We first derive the update that determines both the decay factor $u$ and the cost $s$. To express the profile after a single gate and its noise in terms of the input profile, we work backward through the noise and then the gate. Write $g\equiv1+b^2$. We call the wires in a set $J$ \emph{selected}. If $J$ contains $j$ outputs of a gate, let $J_0$ be the set $J$ without these outputs and $J_2$ the set in which they are replaced by both inputs of the gate. For the profile $Q$ before the gate and the profile $Q'$ after the noise, the rules of Lemma~\ref{lem:profile-rules} give
\begin{equation}
 Q'_J=(g^j-B_j)Q_{J_0}+B_jQ_{J_2},
 \label{eq:chain-box-rule}
\end{equation}
where
\begin{equation}
 B_0\equiv0,\quad B_1\equiv u/5,\quad B_2\equiv u(2g+3u)/5.
\end{equation}
For example, for a single selected output the noise rule keeps the wire with coefficient $u$ and the gate rule then replaces it by both inputs with coefficient $1/5$, which gives $B_1=u/5$. Always $B_2\le u$, since Lemma~\ref{lem:bias-dissipation} gives $3u\le(1-b)(3-b)$ and hence $2g+3u\le5$.

Let $A_k$ denote the $2k$ wires reachable from $A$ after row $k$, with $A_0\equiv A$. We will assign a factor $f_i\ge1$ to each wire and prove by induction on $k$ that, for a constant $C$ fixed below, the profile after row $k$ satisfies
\begin{equation}
 Q_J\le C\,u^k |J\cap A_k|\prod_{i\in J} f_i
 \label{eq:chain-profile-bound}
\end{equation}
for every subset $J$ of the wires that have entered so far. The power of $u$ records the dissipation. The count $|J\cap A_k|$ vanishes unless $J$ contains a wire that the reset can have reached. The factors $f_i$ account for the Pauli labels on the selected wires, including those created by the bias.

To see where the factor $u$ comes from, ignore the factors $f_i$ for a moment. In Eq.~\eqref{eq:chain-box-rule} only $Q_{J_2}$ can contain a reachable input of the gate, and it contains at most two, with coefficient $B_j$. A gate with $j$ selected outputs therefore adds at most $2B_j\le ju$ to the count, which is a factor $u$ for each of these outputs.

We now choose the factors. If both input factors of a gate are at most $z$, Eq.~\eqref{eq:chain-box-rule} multiplies the bound by at most
\begin{equation}
 h_j(z)\equiv g^j+(z^2-1)B_j .
\end{equation}
A common factor $\sqrt{h_2(z)}$ on each selected output covers all three cases, that is, $h_j(z)\le h_2(z)^{j/2}$ for $j=0,1,2$. Indeed $h_0=1$ and
\begin{equation}
 h_2(z)-h_1(z)^2
 = (z^2-1)(16-z^2)u^2/25\ge0
\end{equation}
for $1\le z\le4$.

A new wire comes with four possible Pauli labels. Starting at the edge with factor four, each gate toward the center reduces the required factor according to
\begin{equation}
 s_0\equiv4,\qquad s_{a+1}^2\equiv g^2+(s_a^2-1)B_2 .
 \label{eq:chain-fixed-point}
\end{equation}
This sequence decreases, since $s_1=g+3u\le4=s_0$ and the right side of the recursion increases with $s_a$. Choose $m$ large enough that
\begin{equation}
 s\equiv s_m<5/2,\qquad us^2<1 .
 \label{eq:chain-margin}
\end{equation}
We verify this choice below. Consider a gate $a$ positions from the nearer end of its row ($a=0$ for the gray gates in Fig.~\ref{fig:reset-cone}(b)). In every row after the first, its inputs are outputs of gates at least $a-1$ positions from the end of the previous row or, for $a=0$, a new wire. Both then carry factors at most $s_{\min(a,m)}$. Accordingly set $f_i\equiv s_{a+1}$ on its outputs if $a<m$, and $f_i\equiv s$ in the center.

With these factors we prove Eq.~\eqref{eq:chain-profile-bound}. At the input of the first row the profile vanishes if $J$ misses $A$ and is otherwise at most $4^{|J|}$. There are $4m+2$ wires here, so $C\equiv4^{4m+2}$ suffices for any factors $f_i\ge1$ on these wires. A wire that enters in a later row has not been touched before, so selecting it multiplies the profile by four, which is its factor $s_0$.

For the induction step, apply Eq.~\eqref{eq:chain-box-rule} at every gate of the next row. This expresses $Q'_J$ through entries of the previous profile in which the selected outputs of each gate are replaced by none or by both of its inputs, and each entry is bounded by Eq.~\eqref{eq:chain-profile-bound} for the previous row. The count in that bound is the number of selected reachable inputs, which we split into the contributions of the individual gates. Consider the contribution of one gate with $j$ selected outputs. Every other gate multiplies the bound by at most the product of the factors of its own selected outputs, by the bound on $h_j$ and the choice of the factors. The gate itself must be central, since only central gates have reachable inputs. It contributes only through the term with both inputs, which has coefficient $B_j$, at most two reachable inputs and input factors at most $s^2$. Relative to its output factors $s^j$, its contribution is therefore at most
\begin{equation}
 \frac{2s^2B_j}{s^j}\le ju .
\end{equation}
For one output this inequality says $2su/5\le u$, and for two it says $B_2\le u$. Summing over the gates gives $u$ times the number of selected reachable outputs, which proves the induction. At the exit take $k=\ell$ and let $J$ be the set of all wires. It contains the $2\ell$ wires of $A_\ell$, each with factor $s$, and $4m$ others with factors at most four. Equation~\eqref{eq:chain-profile-bound} then gives $Z_\ell\le C\,u^\ell\,2\ell\,s^{2\ell}4^{4m}$, which is Eq.~\eqref{eq:chain-decay-rate} with $C_m\equiv2\cdot4^{8m+2}$.

It remains to check that a fixed margin $m$ suffices for both inequalities in Eq.~\eqref{eq:chain-margin}. The recursion is linear in $s_a^2$ with slope $B_2\le u<1$, so $s_a^2$ converges to the limit
\begin{equation}
 s_*^2=1+\frac{g^2-1}{1-B_2}.
\end{equation}
At $b=0$ we have $s_*=1$. For $b>0$, $B_2\le u\le1-b$, so $s_*^2\le1+2b+b^3\le4$. For the second inequality of Eq.~\eqref{eq:chain-margin}, substituting $3u\le(1-b)(3-b)$ in $B_2$ gives
\begin{equation}
 15[(1-B_2)-(1-b)(g^2-B_2)]
 \ge b^2(2+b^2+12b^3)>0 .
\end{equation}
Thus $u s_*^2\le(1-b)s_*^2<1$. Since $s_a$ decreases to $s_*$, both strict inequalities in Eq.~\eqref{eq:chain-margin} hold once $m$ is large enough, and this $m$ depends only on the channel.
\end{proof}

\begin{proof}[Proof of Proposition~\ref{prop:single-reset-forgetting}]
Choose $m$ as in Lemma~\ref{lem:chain-edge-bulk}. By Cauchy--Schwarz and Lemmas~\ref{lem:chain-cone-gain} and~\ref{lem:chain-edge-bulk},
\begin{equation}
 \E_\Phi\|Y\|_1\le\sqrt{Z_\ell}
 \le\sqrt{C_m\ell}\,(us^2)^{\ell/2}.
\end{equation}
Since $us^2<1$, this is at most $Ke^{-c\ell}$ for some $K,c>0$ depending only on the channel.
\end{proof}

\subsection{Successive resets}\label{app:chain-assembly}
Proposition~\ref{prop:single-reset-forgetting} concerns a single reset. We now choose the pairs to be reset and add up their errors. Take the margin $m$ of the proposition and an integer $\ell\ge1$. Each reset needs $\ell$ layers for the comparison and room for its enlarged cone. We therefore keep the last $\ell$ layers intact and leave a strip of $\ell+2m+2$ sites at each end throughout the circuit [Fig.~\ref{fig:reset-cone}(a)]. This width suffices because the cone extends only $\ell+2m-1$ sites beyond the pair on either side. In the earlier layers, reset each pair lying entirely outside the strips just before its gate. Denote the resulting circuit by $C_{\rm r}$. Its output distribution is the average of $P_C$ over the gates on the reset pairs. If $d\le\ell$ or the strips cover the chain, no pair is reset and $C_{\rm r}=C$.

\begin{corollary}[Error of the resets]\label{cor:chain-resets}
Let $K$ and $c$ be the constants of Proposition~\ref{prop:single-reset-forgetting}. For every $\ell\ge1$,
\begin{equation}
 \E_C\TV(P_C,P_{C_{\rm r}})\le\tfrac K4 nd\,e^{-c\ell}.
 \label{eq:chain-reset-error}
\end{equation}
\end{corollary}
\begin{proof}
Insert the $M\le nd/2$ resets in chronological order, placing all resets in a layer before its gates. Let $C_j$ contain the first $j$ resets, so $C_0=C$ and $C_M=C_{\rm r}$. The triangle inequality gives
\begin{equation}
 \E_C\TV(P_C,P_{C_{\rm r}})
 \le \sum_{j=1}^M \E_C\TV(P_{C_{j-1}},P_{C_j}).
 \label{eq:chain-reset-sum}
\end{equation}
For the $j$th reset, let $\Phi_j$ be its enlarged cone evolution and $Y_j$ the state difference in Eq.~\eqref{eq:single-reset-difference}. By our ordering, all earlier resets can be absorbed into the common input to this cone. Conditional on the gates outside the cone, this input is fixed and the cone gates remain independent. Equation~\eqref{eq:chain-single-tv} and Proposition~\ref{prop:single-reset-forgetting} therefore give
\begin{equation}
 \E_C\TV(P_{C_{j-1}},P_{C_j})
 \le\tfrac12\E_C\|Y_j\|_1\le\tfrac K2 e^{-c\ell}.
\end{equation}
The cones may overlap, since we bound each term separately. Summing over the at most $nd/2$ resets gives Eq.~\eqref{eq:chain-reset-error}.
\end{proof}

\subsection{Sampling the circuit with resets}\label{app:chain-sampling}
It remains to sample from $P_{C_{\rm r}}$. As described in Sec.~\ref{sec:chain-sampling-main}, the first $d-\ell$ layers of $C_{\rm r}$ have to be simulated only on the two strips and on the interior site next to each of them. We call a strip together with this adjacent site an \emph{end region}. It has $\ell+2m+3$ sites. Recall that $\tau_{\mathcal N}=\mathcal N(I/2)$.

Suppose first that $d>\ell$ and $n\ge2(\ell+2m+3)$, so that the two end regions are disjoint. The sampler then has three steps.
\begin{enumerate}
\item \textbf{End regions.} Store the density matrix of each end region, starting from the product input, and apply the layers $1,\ldots,d-\ell$ to it. In a layer that pairs the strip with the adjacent site, apply the supplied gates and the noise on all sites of the region. In the other layers the adjacent site belongs to a reset pair, and the density matrix $\rho$ of the region becomes
\begin{equation}
 \mathcal N^{\otimes(\ell+2m+2)}\big(U\,\Tr_{\rm adj}(\rho)\,U^\dagger\big)\otimes\tau_{\mathcal N},
 \label{eq:chain-region-update}
\end{equation}
where $\Tr_{\rm adj}$ traces out the adjacent site and $U$ is the product of the supplied gates on the strip. Let $\rho_{\rm L}$ and $\rho_{\rm R}$ be the states of the two regions after layer $d-\ell$.
\item \textbf{Pure input.} Diagonalize $\rho_{\rm L}$, $\rho_{\rm R}$ and $\tau_{\mathcal N}$. Draw one eigenvector of each end state and, independently for each of the $n_{\rm mid}\equiv n-2(\ell+2m+3)$ sites between the regions, one eigenvector of $\tau_{\mathcal N}$, with probabilities given by the eigenvalues.
\item \textbf{Last layers.} Write the product of the drawn vectors as an MPS and apply the last $\ell$ layers by the trajectory method of Sec.~\ref{sec:chain-sampler}. In each layer apply the gates and then, except in the last layer, one Kraus operator of $\mathcal N$ on every site, drawn with its Born probability. After the last gates measure every site and apply the readout kernel as described there.
\end{enumerate}

\begin{lemma}[Sampling the circuit with resets]\label{lem:chain-reset-sampling}
Let $d>\ell$ and $n\ge2(\ell+2m+3)$. The string returned by the three steps has distribution $P_{C_{\rm r}}$, and one run takes $\poly(n,d)\,2^{O(\ell+m)}$ arithmetic operations.
\end{lemma}
\begin{proof}
We first show that after layer $d-\ell$ the state of $C_{\rm r}$ is the product in Eq.~\eqref{eq:chain-cut-state}, with $\rho_{\rm L}$ and $\rho_{\rm R}$ as computed in the first step. Consider a layer $t\le d-\ell$. A site between the two end regions is paired with a site outside the strips, so its pair is reset. The gate fixes $I/4$, and the pair therefore leaves the layer in the state $\tau_{\mathcal N}^{\otimes2}$, uncorrelated with all other sites. The adjacent site of an end region is paired either with the last site of its strip or with its other neighbor. In the first case the gate is supplied and the layer acts on the region alone. In the second case the pair is reset. The reset traces out the adjacent site, the gates of the strip act on the remaining sites of the region, and the adjacent site leaves the layer in the state $\tau_{\mathcal N}$, which is the update in Eq.~\eqref{eq:chain-region-update}. By induction on $t$, the state after each of these layers is the product of the two region states with $\tau_{\mathcal N}$ on every site in between.

The second step replaces this state by a random product of pure states with the same mean, and the trajectory method reproduces every noise channel on average. The returned string therefore has distribution $P_{C_{\rm r}}$.

For the cost, the density matrix of an end region has $4^{\ell+2m+3}$ entries, and a gate or a noise channel updates it in a number of operations proportional to this size. The first two steps therefore take $(n+d)\,2^{O(\ell+m)}$ operations. A pure state of an end region has Schmidt rank at most $2^{(\ell+2m+3)/2}$ across any cut, and the sites in between are unentangled, so the MPS of the third step starts with bond dimension $2^{O(\ell+m)}$. Each layer increases the bond dimension by at most a factor of four. It thus remains $2^{O(\ell+m)}$ through the $\ell$ layers, and the third step takes $\poly(n)\,2^{O(\ell+m)}$ operations.
\end{proof}

In the remaining cases no pair is reset and $C_{\rm r}=C$. If $d\le\ell$, the MPS sampler of Sec.~\ref{sec:chain-sampler} applies to the supplied circuit from its product input, with bond dimension at most $4^\ell$. If $n<2(\ell+2m+3)$, the strips cover the chain because $n$ is even, and we propagate the density matrix of all $n=O(\ell+m)$ qubits. Either way an exact sample costs no more than in Lemma~\ref{lem:chain-reset-sampling}.

\begin{proof}[Proof of Theorem~\ref{thm:main-strong}(i)]
Take $\ell=L_\epsilon$ with
\begin{equation}
 L_\epsilon\equiv\left\lceil C_{\mathcal N}\log[(1+nd)/\epsilon]\right\rceil
 \label{eq:fixed-cutoff}
\end{equation}
for a sufficiently large constant $C_{\mathcal N}$ depending on the channel. By Corollary~\ref{cor:chain-resets} the circuit with resets then satisfies $\E_C\TV(P_C,P_{C_{\rm r}})\le\epsilon$. The sampler of this section returns an exact sample from $P_{C_{\rm r}}$, so its output distribution $Q_C=P_{C_{\rm r}}$ has mean TV error at most $\epsilon$. Since the margin $m$ is a constant, its cost $\poly(n,d)\,2^{O(L_\epsilon+m)}$ is $\poly(n,d,1/\epsilon)$. The argument uses only the two-qubit gates, so the gates on unmatched sites may be arbitrary. This proves part (i).
\end{proof}

\section{Sampling at fixed noise beyond one dimension}\label{app:fixed-beyond}
We prove Theorem~\ref{thm:main-strong}(ii) and (iii) with the mean error budget of Appendix~\ref{app:strong-details}. We first show that the backward process samples the exact distribution and bound the size of the groups it processes (Secs.~\ref{app:improved-backward-proof}--\ref{app:count-check}). We then give an efficient implementation and bound its sampling error (Secs.~\ref{app:backward-runtime} and~\ref{app:backward-assembly}).

\subsection{The backward process}\label{app:improved-backward-proof}\label{app:backward-mixed}\label{app:backward-split}
The backward process applies to any single-qubit channel. Exactness holds for each circuit. We average over the gates only to bound the cost and the approximation error.

As in Sec.~\ref{sec:backward-draw-main}, a group is a set of output bits that still have to be decided together. We record its \emph{bits}, the output positions still to be decided, and its \emph{support}, the wires on which their measurement currently acts. In Fig.~\ref{fig:backward-sampling}(c) the bits are $(2,3)$ and the support is $\{1,2,3,4\}$. The measurement of a group is a family of effects $E_y\ge0$ on its support, one for each value $y$ of its bits, with $\sum_yE_y=I$.

Write an effect as $sI+\mathbf x\cdot\boldsymbol{\sigma}$, where $\boldsymbol{\sigma}=(X,Y,Z)$. By the Bloch representation in Sec.~\ref{sec:model}, the adjoint channel acts on the coefficient column by
\begin{equation}
 \begin{pmatrix}s\\\mathbf x\end{pmatrix}
 \longmapsto
 \begin{pmatrix}1&\mathbf t^{\mathsf T}\\0&T^{\mathsf T}\end{pmatrix}
 \begin{pmatrix}s\\\mathbf x\end{pmatrix}.
 \label{eq:backward-adjoint}
\end{equation}
In particular, applying the adjoint to the final measurement gives
\begin{equation}
 \Pi_y\equiv\tfrac12[I+(-1)^y(t_z I+\mathbf v\cdot\boldsymbol{\sigma})],
 \qquad y=0,1 ,
 \label{eq:backward-readout}
\end{equation}
with $\mathbf v$ as in Eq.~\eqref{eq:single-readout-prob}. We keep the full effects until the first merger and draw.

The process starts with these effects, one group per output bit. For $t=d,d-1,\ldots,1$ it performs the following steps [Fig.~\ref{fig:backward-sampling}(a)--(c)].
\begin{enumerate}
\item \textbf{Merge.} Join any groups that touch the same gate in layer $t$. Take the tensor product of their measurements and repeat until each gate touches at most one group.
\item \textbf{Move back.} Conjugate each effect by the gates it touches, $E_y\mapsto U^\dagger E_yU$, inserting identities on new sites. Include all sites of these gates in the support, even where an effect acts trivially, so that the schedule alone decides whether two groups meet later. If $t\ge2$, apply the adjoint of the noise in layer $t-1$ to obtain $\Gamma_y$.
\item \textbf{Draw.} At $t\ge2$, choose $c_y\ge0$ with $c_yI\le\Gamma_y$ and use Eq.~\eqref{eq:improved-backward-split}, which defines $r_G$ and the residual effects $E'_y$. Record $y$ with probability $c_y$, or carry the residual measurement $\{E'_y\}$ back with probability $r_G$. We call the latter event a \emph{retention}. At $t=1$ there is no preceding noise. Measure the remaining groups directly on the product input, independently on their disjoint supports.
\end{enumerate}
Every bit is recorded once, at a draw of its group or at the input.

At an open grid boundary we allow extra mergers dictated by the same pattern extended beyond the grid (Sec.~\ref{app:count-check}). These simply group disjoint measurements together.

\begin{lemma}[Exactness]\label{lem:backward-exact}
For every circuit and every admissible choice of the numbers $c_y$, the string recorded by the backward process has distribution $P_C$.
\end{lemma}
\begin{proof}
Imagine stopping the process after any step and measuring the state at the current cut with the effects of all remaining groups. We show that the recorded bits together with these outcomes always have distribution $P_C$. Before the first step this holds because the effects in Eq.~\eqref{eq:backward-readout} describe the final noise and readout. Merging regroups tensor factors, and moving back applies the adjoint of the gates and noise, which preserves Born probabilities. For the draw of one group, let $F$ be the effect of any joint outcome of all other groups. For every state $\rho$,
\begin{align}
 \Tr[(\Gamma_y\otimes F)\rho]
 &=c_y\Tr[(I\otimes F)\rho]\\
 &\quad+r_G\Tr[(E'_y\otimes F)\rho].
\end{align}
The two terms are exactly the probabilities contributed by recording $y$ now and by retaining the group. The draw therefore preserves all correlations, even if $\rho$ is entangled across groups. At $t=1$ the remaining measurements are carried out on the input itself, so by then every bit is recorded and the recorded string has distribution $P_C$.
\end{proof}

The choices of $c_y$ use only the group's own history and the gates it has passed. We use independent randomness for distinct groups. Until they meet, their histories involve disjoint gates. This lets us bound the probability of the retentions needed for a merger (Secs.~\ref{app:backward-retention}--\ref{app:backward-weights}) and then sum over possible mergers (Sec.~\ref{app:count-check}).

\subsection{The probability of a retention}\label{app:backward-retention}\label{app:backward-history}
Split each effect before the draw into its \emph{scalar part} $\mu_yI$, a multiple of the identity, and its \emph{nonscalar part} $\Gamma_y^{\rm ns}$, the traceless remainder,
\begin{equation}
 \mu_y\equiv\frac{\Tr\Gamma_y}{\Tr I},\qquad \Gamma_y^{\rm ns}\equiv\Gamma_y-\mu_yI .
\end{equation}
The numbers $\mu_y$ sum to one because the effects sum to $I$. Write $\|\cdot\|_{\rm op}$ for the operator norm. Since $\Gamma_y\ge(\mu_y-\|\Gamma_y^{\rm ns}\|_{\rm op})I$, the process may take $c_y\equiv\max\{\mu_y-\|\Gamma_y^{\rm ns}\|_{\rm op},0\}$, and then
\begin{equation}
 r_G=1-\sum_yc_y\le\sum_y\|\Gamma_y^{\rm ns}\|_{\rm op}.
 \label{eq:retention-principle}
\end{equation}
For a single bit the traceless parts in Eq.~\eqref{eq:backward-readout} have norm $a/2$ each. The choice above gives Eq.~\eqref{eq:readout-coin} and retention probability $a$. We now give a bound that can be iterated for joint effects.

We call the probability of all the retentions that a group has made so far its \emph{weight} $w$, and we store the unnormalized effects $wE_y$ in place of $E_y$. They sum to $wI$, with $w=1$ initially. Merging multiplies the weights, and moving backward preserves them. For the unnormalized effects the split in Eq.~\eqref{eq:improved-backward-split} becomes
\begin{equation}
 E'_y\equiv\Gamma_y-wc_y I,\qquad w'\equiv w r_G ,
 \label{eq:residual-mass}
\end{equation}
where $E'_y$ are the retained effects and $w'$ is their weight. A retention thus subtracts a scalar from each effect and leaves all nonidentity Pauli coefficients unchanged, so only the gates and the noise change these coefficients. From now on all effects are unnormalized, and we write $w(E)$ for the weight of a family $E\equiv\{E_y\}$, so that $\sum_yE_y=w(E)I$.

To avoid diagonalizing a large effect, we bound operator norms by Pauli coefficients. Expand an effect $E$ in Pauli strings. The identity string gives its scalar part $\mu(E)I$, with $\mu(E)\equiv\Tr E/\Tr I$, and the other strings are grouped into \emph{blocks}, one for each nonempty support $S$. Let $e_S$ be the vector of the coefficients in the block on $S$ and $\|e_S\|_2$ its Euclidean norm. A single-site block has operator norm $\|e_S\|_2$. For $k=|S|\ge2$ a bound is $\sqrt{3\cdot2^{k-2}}\,\|e_S\|_2$. Indeed, on a pure state of the $k$ sites the squared Pauli expectations sum to $2^k$. Strings with identity on one specified site contribute at least $2^{k-2}$, since the reduced state on the other sites has rank at most two. The strings of the block are among the remaining ones, whose squared expectations therefore sum to at most $3\cdot2^{k-2}$, and the bound follows by Cauchy--Schwarz.

Let $\zeta\equiv2/\sqrt3$ and $\delta_{\rm b}\equiv1-\zeta/\sqrt2$. We can summarize these bounds as
\begin{subequations}\label{eq:lean-weight}
\begin{align}
 U(E)&\equiv\zeta^{-1}\sum_{S\ne\varnothing}2^{|S|/2}\|e_S\|_2,\\
 \|E-\mu(E)I\|_{\rm op}&\le N(E)\equiv U(E)-\delta_{\rm b} U_1(E),
\end{align}
\end{subequations}
where $U_1(E)$ is the part of the sum for $U(E)$ that comes from the single-site blocks. For a family of effects we sum each quantity over the outcomes. Thus $N$ bounds the part of the measurement that depends on the state, as in Eq.~\eqref{eq:retention-principle}. The quantity $U$ uses the same weight formula on every support, which makes it easier to follow through a gate. Finally let
\begin{equation}
 B(E)\equiv\max\{U(E),w(E)+\delta_{\rm b} U_1(E)\}.
 \label{eq:backward-load}
\end{equation}
This is the quantity that we carry from one draw to the next. It bounds the weight, since $w(E)\le B(E)$, and it bounds the nonidentity coefficients that determine the next draw.

The next lemma chooses the numbers $c_y$. It lets them fall short of their largest admissible values by a small constant $\tau$ in total, which adds at most $\tau$ to the retention probability. This freedom is what allows the sampler of Sec.~\ref{app:backward-runtime} to evaluate the effects only approximately.{ The lower bound $r_G\ge\tau$ limits how much dividing by the weight can amplify the truncation error.}

\begin{lemma}[One retention]\label{lem:backward-retention}
Fix $0<\tau<1$. Let $\Gamma$ be the effects of a group before a draw and $w\equiv w(\Gamma)$. The numbers $c_y$ can be chosen so that $r_G\ge\tau$ and the retained effects $E'$ satisfy
\begin{align}
 w(E')&\le N(\Gamma)+\tau w,\label{eq:backward-retention-prob}\\
 B(E')&\le U(\Gamma)+\tau w .\label{eq:backward-rload}
\end{align}
\end{lemma}
\begin{proof}
By Eq.~\eqref{eq:lean-weight} each effect satisfies $\Gamma_y\ge[\mu(\Gamma_y)-N(\Gamma_y)]I$, so for outcome $y$ we can use any $c_y$ up to
\begin{equation}
 \frac{\max\{\mu(\Gamma_y)-N(\Gamma_y),0\}}{w}.
\end{equation}
The scalar parts sum to $w$, so these limits sum to at least $1-N(\Gamma)/w$ and to at most one. Take any numbers $c_y$ that do not exceed the limits and fall short of them by at most $\tau$ in total, for instance the limits themselves. If the $c_y$ add up to more than $1-\tau$, lower them until their sum is exactly $1-\tau$, which again leaves a total shortfall of at most $\tau$. Then $r_G=1-\sum_yc_y$ satisfies $\tau\le r_G\le N(\Gamma)/w+\tau$. Since $w(E')=wr_G$, this proves Eq.~\eqref{eq:backward-retention-prob}. The scalar subtraction in Eq.~\eqref{eq:residual-mass} does not change $U$ or $U_1$. Hence $U(E')=U(\Gamma)$, and adding $\delta_{\rm b} U_1(\Gamma)$ to Eq.~\eqref{eq:backward-retention-prob} gives $w(E')+\delta_{\rm b} U_1(E')\le U(\Gamma)+\tau w$ because $N=U-\delta_{\rm b} U_1$. Both entries of the maximum in Eq.~\eqref{eq:backward-load} are thus at most $U(\Gamma)+\tau w$, which is Eq.~\eqref{eq:backward-rload}.
\end{proof}

{We specify $\tau$ just before Eq.~\eqref{eq:lean-constants}.}

\subsection{One layer of gates and noise}\label{app:backward-layer}
Only two channel parameters enter the bound, $\chi\le\chi_*$ for propagation and $a\le a_*$ for readout. In Theorem~\ref{thm:main-strong}(ii) and (iii), use the corresponding thresholds $Q$ and $\nu_0$ as follows. For $q_{\rm eff}\le Q$ take $\chi_*=Q(2+Q)$ and $a_*=Q$ by Eq.~\eqref{eq:effective-readout}. For $\nu\ge\nu_0$ take $\chi_*=3(1-\nu_0)$ and $a_*=\sqrt{\chi_*}$ since $a\le\|T\|_{\rm F}$. In either case $\chi_*\le3/20$.

Put $s_*\equiv\sqrt{1+\chi_*}-1$ and define
\begin{equation}
 h\equiv 2\sqrt{\frac{\chi_*[1+(1-s_*)^2]}{15}}
             +\sqrt{\frac{2}{15}}\,\chi_* .
 \label{eq:layer-factor}
\end{equation}
A block contracts by a factor at most $h$ in expectation. Larger blocks contract more strongly, which limits the cost of merging groups.

\begin{lemma}[One layer]\label{lem:backward-layer}
Average over the fresh gates of a layer, followed in backward order by the preceding noise.

(a) For a pair, fix the labels on the other sites and let $e$ be the coefficient vector on the fifteen traceless directions. The root mean square norms of the outgoing coefficients on neither site, on one specified site and on both sites are, respectively,
\begin{equation}
 \|e\|_2\sqrt{\frac{g^2-1}{15}},\qquad
 \|e\|_2\sqrt{\frac{\chi g}{15}},\qquad
 \|e\|_2\frac{\chi}{\sqrt{15}},
 \label{eq:lean-kernels}
\end{equation}
where $g\equiv1+b^2$. For a singleton the two factors are $b/\sqrt3$ and $\sqrt{\chi/3}$.

(b) A block on $k$ sites contributes at most $h\eta_k$ times its incoming $U$ to the expected outgoing $U$. Set $\rho\equiv 1-\delta_{\rm b}=\sqrt{2/3}$ and $\alpha\equiv1/\sqrt{10}$. Then $\eta_1=1$ and
\begin{equation}
 \eta_k=\lambda\rho^{k-2}\quad(k\ge2),\quad
 \lambda\equiv\max\{\rho,2\alpha+h\}.
 \label{eq:lean-eta}
\end{equation}

(c) For a draw involving $m\ge1$ groups with effects $E_i$, the effects $\Gamma$ before the draw satisfy
\begin{equation}
 \E U(\Gamma)\le h\Psi^{m-1}\prod_i B(E_i),
 \qquad \Psi\equiv 2\rho+\zeta\lambda .
 \label{eq:merge-product-bound}
\end{equation}
\end{lemma}

\begin{proof}
(a) By Eq.~\eqref{eq:pauli-orth}, the covariance on the traceless directions after conjugation is $\|e\|_2^2 I_{15}/15$. The squared norm of the scalar row of Eq.~\eqref{eq:backward-adjoint} is $g$ and the squared Frobenius norm of the remaining rows is $\chi$. Tensoring two copies gives $g^2,\chi g,\chi^2$ for the three sectors. Removing the input $II$ subtracts one from $g^2$ only. The same computation on three directions gives the singleton factors. Summing squares over the outside labels proves the bounds for a whole block.

(b) Divide the expected scalar and nonscalar weights by the incoming weight $2^{k/2}\|e_S\|_2$, omitting the common factor $\zeta^{-1}$. If a pair meets one site of the block, part (a) bounds these two ratios by
\begin{equation}
 \sqrt{\tfrac{g^2-1}{30}}\le\alpha,\quad
 2\sqrt{\tfrac{\chi g}{15}}+\sqrt{\tfrac{2}{15}}\,\chi\le h ,
 \label{eq:lean-HQ}
\end{equation}
respectively. Indeed $g\le2$, and Lemma~\ref{lem:bias-dissipation} gives $s\equiv\sqrt{1+\chi}-1\le1-b$. Thus
\begin{equation}
 \chi g\le s(2+s)[1+(1-s)^2]
 \le\chi_*[1+(1-s_*)^2],
 \label{eq:lean-kappa}
\end{equation}
since the middle expression increases on $[0,1]$. This also gives $h<1/3$ by setting $\chi_*=3/20$ in Eq.~\eqref{eq:layer-factor}. When the pair meets two sites, both ratios gain a factor $1/\sqrt2$ from the incoming weight.

For a singleton the two bounds are $\alpha_1\equiv1/\sqrt6$ and $h_1\equiv\sqrt{\chi_*/3}$. To treat both gate types together, observe that for $t=h_1/h$ we have componentwise
\begin{equation}
 (\alpha_1,h_1)\le t(\alpha,h)+(1-t)(\rho,0).
 \label{eq:singleton-comparison}
\end{equation}
To see this, use $\sqrt{1+(1-s_*)^2}\ge(2-s_*)/\sqrt2$ and $\sqrt{\chi_*}\ge s_*$ in Eq.~\eqref{eq:layer-factor}. They give $h\ge2\sqrt{2\chi_*/15}$, so $t\le\sqrt{5/8}<4/5$ and $t\alpha+(1-t)\rho\ge(4\alpha+\rho)/5>\alpha_1$.

Multiply the bounds for independent gates and keep the terms with at least one nonscalar output. By linearity in each pair of bounds, it suffices to use either $(\alpha,h)$ or $(\rho,0)$ at each gate. Suppose $j$ gates use $(\alpha,h)$. Each of the other $k-j$ sites contributes at most $\rho$, either from $(\rho,0)$ or from the factor $1/\sqrt2$ for a second site on a pair. For $j=0$ nothing survives. For $j\ge1$ the multiplier is at most $h\rho^{k-j}R_j$, where
\begin{equation}
 R_j\equiv\frac{(\alpha+h)^j-\alpha^j}{h}.
 \label{eq:lean-bulk}
\end{equation}
The subtraction removes the scalar term. Thus $R_1=1$ and $R_2=2\alpha+h\le\lambda$. For $j\ge2$, the binomial expansion gives $R_j\ge j\alpha^{j-1}$, so
\begin{equation}
 \frac{R_{j+1}}{R_j}=\alpha+h+\frac{\alpha^j}{R_j}
 \le \tfrac32\alpha+h<\rho .
\end{equation}
Thus $\rho^{k-j}R_j\le\lambda\rho^{k-2}$ for $k\ge2$, even for $j=1$ since $\rho\le\lambda$. This proves (b).

(c) Divide by $B_i\equiv B(E_i)$ and write $z_i\equiv U_1(E_i)/B_i$. By Eq.~\eqref{eq:backward-load}, the scalar, single-site and larger blocks have relative weights at most $1-\delta_{\rm b}z_i$, $z_i$ and $1-z_i$, respectively. Count each larger block as two sites, since $\eta_k$ decreases with $k$. A product of $j$ nonscalar blocks acquires a factor $\zeta^{j-1}$ because $U$ divides by $\zeta$ only once.

For two groups the resulting bound divided by $hB_1B_2$ is affine in each $z_i$ separately. It therefore suffices to check the corners of the unit square. At $z_1=z_2=1$, taking a single-site block from just one group gives $2\rho$, and taking one from each gives $\zeta\lambda$. Their sum is $\Psi$. At a mixed corner and at $(0,0)$ the respective bounds are
\begin{align}
 1+\rho\lambda+\zeta\lambda\rho&\le\Psi,\\
 2\lambda+\zeta\lambda\rho^2&\le\Psi .
 \label{eq:lean-psi}
\end{align}
Both gaps decrease with $\lambda$ and are positive at $\lambda=1$.

Each additional group contributes at most one on its own and multiplies the previous terms by at most $1+\zeta$. Since $\Psi\ge(2+\zeta)\rho$, we have $\Psi(\Psi-1-\zeta)>1$. Thus $(1+\zeta)\Psi^{m-1}+1\le\Psi^m$ for $m\ge2$. Together with (b) for $m=1$ this proves (c).

\end{proof}

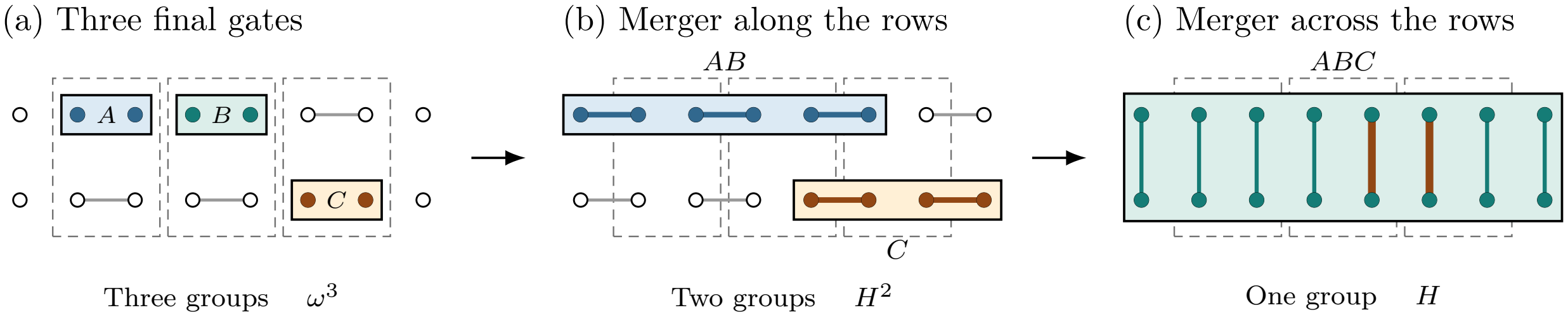
\begin{figure*}[t]
\centering
\begin{tikzpicture}[qxf,x=1cm,y=1cm,
  gridgate/.style={line width=.9pt,draw=black!40},
  gridsite/.style={circle,draw=black,fill=white,inner sep=0pt,minimum size=4pt,line width=.55pt}]
\foreach \p/\title in {0/{(a) Three final gates},1/{(b) Merger along the rows},2/{(c) Merger across the rows}}{
 \begin{scope}[shift={({5.85*\p+.24},0)},x=.601cm,y=1cm]
 \node[qxhead] at (-.33,3.26) {\title};
 \foreach \x in {1,3,5}{
   \draw[black!55,densely dashed,line width=.45pt]
       (\x-.43,1.02) rectangle ++(1.86,1.65);
 }
 \ifnum\p=0
   \foreach \x in {1,3,5}{\foreach \y in {1.4,2.29}{\draw[gridgate] (\x,\y)--++(1,0);}}
   \foreach \x/\y/\lab/\colo in {1/2.29/A/qxSky,3/2.29/B/qxIce,5/1.4/C/qxSand}{
     \draw[draw=black,fill=\colo,line width=.7pt]
       (\x-.28,\y-.204) rectangle ++(1.56,.408);
     \node[inner sep=0pt,font=\scriptsize] at (\x+.5,\y) {$\lab$};
   }
 \fi
 \ifnum\p=1
   \foreach \x in {0,2,4,6}{\foreach \y in {1.4,2.29}{\draw[gridgate] (\x,\y)--++(1,0);}}
   \path[qxb] (-.3,2.086) rectangle ++(5.6,.408);
   \path[qxa] (3.7,1.196) rectangle ++(3.6,.408);
   \foreach \x in {0,2,4}{\draw[qxBlue,line width=1.65pt] (\x,2.29)--++(1,0);}
   \foreach \x in {4,6}{\draw[qxRust,line width=1.65pt] (\x,1.4)--++(1,0);}
   \node[anchor=south] at (2.5,2.68) {$AB$};
   \node[anchor=north] at (5.5,1.05) {$C$};
 \fi
 \ifnum\p=2
   \path[qxt] (-.3,1.18) rectangle ++(7.6,1.33);
   \foreach\x in {0,...,7}{\draw[qxSea,line width=1.2pt] (\x,1.4)--(\x,2.29);}
   \foreach\x in {4,5}{\draw[qxRust,line width=2.3pt] (\x,1.4)--(\x,2.29);}
   \node[anchor=south] at (3.5,2.68) {$ABC$};
 \fi
 \foreach \x in {0,...,7}{\foreach \y in {1.4,2.29}{\node[gridsite] at (\x,\y) {};}}
 \ifnum\p=0
   \foreach \x/\y/\colo in {1/2.29/qxBlue,3/2.29/qxSea,5/1.4/qxRust}{
    \foreach \u in {0,1}{\fill[\colo] (\x+\u,\y) circle[radius=2.2pt];}}
   \node at (3.5,.38) {Three groups $\quad\omega^3$};
 \fi
 \ifnum\p=1
   \foreach \x in {0,...,5}{\fill[qxBlue] (\x,2.29) circle[radius=2.2pt];}
   \foreach \x in {4,...,7}{\fill[qxRust] (\x,1.4) circle[radius=2.2pt];}
   \node at (3.5,.38) {Two groups $\quad H^2$};
 \fi
 \ifnum\p=2
   \foreach \x in {0,...,7}{\foreach \y in {1.4,2.29}{\fill[qxSea] (\x,\y) circle[radius=2.2pt];}}
   \node at (3.5,.38) {One group $\quad H$};
 \fi
 \end{scope}
}
\foreach\x in {5.23,11.08}{\draw[->,line width=.7pt] (\x-.28,1.84)--(\x+.29,1.84);}
\end{tikzpicture}
\caption{One backward history on the grid, with the same sites in every panel. Dashed squares mark three $2\times2$ cells, and filled dots show the current support. (a) The groups $A$, $B$ and $C$ at three gates of the last layer are all retained. (b) The shifted horizontal matching then joins $A$ to $B$. (c) In the vertical matching the two highlighted gates touch both $AB$ and $C$, so a single draw is made for $ABC$. Retaining every group shown costs at most $\omega^3\cdot H^2\cdot H$ in mean probability.}
\label{fig:backward-seeds}
\end{figure*}

\subsection{The probability of a history}\label{app:backward-weights}\label{app:backward-trees}\label{app:backward-terminal}
By the \emph{history} of a group we mean the gates of the last layer that its bits come from, the steps at which the groups formed by these bits merged, and the draws at which they were retained. The weight of the group is the probability of all the retentions in its history. We compute it by following the bits of the group in isolation. In the full process a merger with additional bits would prevent this exact group from forming, so the weight bounds its probability from above. Until two groups merge, each of them has its own draw at every step and needs its own retention. Once merged they are drawn together, so from then on the combined group needs only one retention per step. In Fig.~\ref{fig:backward-seeds}, for example, the three groups need three retentions at the first step, $AB$ and $C$ need two at the second, and $ABC$ needs one at the third.

To bound the contribution of the final readout, define
\begin{align}
 \sigma(v)\equiv v\big[&\sqrt{2(1-v)^2+v^2}\\
 &+2\sqrt{(1-v)^2+2v^2}+\sqrt3\,v\big].
 \label{eq:lean-sigma}
\end{align}

{
With $h$ and $a_*$ from Sec.~\ref{app:backward-layer}, take $\tau\equiv 2^{-24}$. We bound the first retention by $\omega$ and each subsequent retention by $H$, where
\begin{equation}
 H\equiv h+\tau,\quad
 \omega\equiv\Psi\big[\sqrt{3/2}\,h\,\sigma(a_*/2)+\tau\big].
 \label{eq:lean-constants}
\end{equation}
}

\begin{lemma}[Probability of a history]\label{lem:backward-merge}
Suppose a history requires first retentions at $l$ final gates and $k$ further retentions. Its mean weight is at most
\begin{equation}
 \omega^l H^k .
 \label{eq:improved-survival}
\end{equation}
This includes histories ending just after a merger, before the merged group is drawn.
\end{lemma}
\begin{proof}
Put $W\equiv\Psi B$. At a draw following the merger of $m\ge1$ groups, $w=\prod_iw(E_i)\le\prod_i B(E_i)$. By Eq.~\eqref{eq:backward-rload} and Lemma~\ref{lem:backward-layer}(c), averaging over the layer just crossed gives
\begin{equation}
 \E W(E')\le (h+\tau)\prod_i W(E_i)\le H\prod_i W(E_i).
 \label{eq:lean-merge}
\end{equation}

For a pair at the last layer let $e^{(y)}$ collect the traceless coefficients of its joint readout effect for outcome $y$. At fixed $a$, the sum $\sum_y\|e^{(y)}\|_2$ is convex in the two offsets $t_z$ separately, since each effect is affine in either offset. Its maximum over $|t_z|\le1-a$ on each site is therefore at the endpoints. Changing the sign of an endpoint only permutes outcomes and reverses a local Pauli axis, leaving the sum unchanged.

Choose local coordinates along $\mathbf v$ and put $v\equiv a/2$. At the positive endpoint the two effects are $(1-v)I+vZ$ and $v(I-Z)$. Their four tensor products give the sum $\sigma(v)$ in Eq.~\eqref{eq:lean-sigma}, which increases on $[0,1/2]$ since both $v(1-v)$ and $v^2$ increase there. Lemma~\ref{lem:backward-layer}(a) and Eq.~\eqref{eq:lean-HQ} give $\E U(\Gamma)\le(\sqrt2/\zeta)h\,\sigma(a_*/2)$. On an unmatched site the norm sum is just $a\le\sigma(a_*/2)$ and $h_1\le h$. In either case,
\begin{equation}
 \E W(E')\le\Psi\big[\sqrt{3/2}\,h\,\sigma(a_*/2)+\tau\big]=\omega .
 \label{eq:lean-omega}
\end{equation}

Before groups meet they use disjoint gates and their choices depend only on their respective histories. Starting with Eq.~\eqref{eq:lean-omega} at each final gate and applying Eq.~\eqref{eq:lean-merge} at each further retention proves the claim, since $w(E)\le W(E)$. A merger without a draw just multiplies the incoming weights. For example, Fig.~\ref{fig:backward-seeds} has $l=k=3$.
\end{proof}

\subsection{Sum over histories}\label{app:count-check}
We now sum Eq.~\eqref{eq:improved-survival} over possible histories of a group containing a fixed bit. For arbitrary matchings we start after the first backward step with the retained final gates. On the grid we start after three steps with groups like $ABC$ in Fig.~\ref{fig:backward-seeds}. Call each starting group a \emph{seed} $\sigma$ and let $w_\sigma$ be the product of the $\omega$ and $H$ factors used to form it. The next step has age one.

Consider two seeds that first meet at age $j$. To survive to age $T\ge j$ they need two retentions per step for the first $j-1$ steps and one thereafter. Their total weight is
\begin{equation}
 w_\sigma w_{\sigma'} H^{T+j-1}.
\end{equation}
Thus attaching the second seed to the first costs only $w_{\sigma'}H^{j-1}$ relative to following the first one alone.

\begin{lemma}[Meeting count]\label{lem:backward-trees}
Write $j(\sigma,\sigma')$ for the first possible meeting age. Suppose that for every seed $\sigma$ there is a number $\Theta_\sigma\ge1$ such that
\begin{equation}
 \sum_{\sigma'} H^{j(\sigma,\sigma')-1}w_{\sigma'}\Theta_{\sigma'}
 \le\log\Theta_\sigma ,
 \label{eq:lean-closing}
\end{equation}
summing over possible partners. Then the total weight of groups containing $\sigma$ at age $T$ is at most $H^T w_\sigma\Theta_\sigma$.
\end{lemma}
\begin{proof}
Draw one edge for each merger, joining the two seeds whose supports make contact. The support of a group is the union of the supports of its seeds propagated separately, so we can always find such a pair. For simultaneous mergers keep just enough edges to join the groups, breaking ties by a fixed rule. The result is a tree. Each edge age $j_e$ is a first meeting age, since an earlier contact would already have joined the groups.

Each group present after a step needs one retention at that step. The number of these groups is one plus the number of mergers still to come, and a merger of age $j_e$ is still to come during the first $j_e-1$ steps. Summing over the $T$ steps gives $T+\sum_e(j_e-1)$ retentions.

Root the tree at $\sigma$ and factor out $H^T w_\sigma$. Each child $\sigma'$ now contributes $w_{\sigma'}H^{j_e-1}$ times the contributions of its own children. Induct on the tree height. At height zero the remaining sum is one. Allow each possible child to be either absent or present with a subtree bounded by $\Theta_{\sigma'}$. This overcounts the possibilities and gives at most
\begin{equation}
 \prod_{\sigma'}\big(1+H^{j(\sigma,\sigma')-1}w_{\sigma'}\Theta_{\sigma'}\big)
 \le\Theta_\sigma
\end{equation}
by $1+x\le e^x$ and Eq.~\eqref{eq:lean-closing}. This completes the induction, and restoring the factor $H^Tw_\sigma$ gives the bound of the lemma.
\end{proof}

\begin{proposition}[Sum over histories]\label{prop:backward-sum}
Let $H$ and $\omega$ be as in Eq.~\eqref{eq:lean-constants}. There are constants $\xi>1$ and $C$, independent of $n$, $d$ and the circuit, such that for every output bit and every step
\begin{equation}
 \sum_{\text{histories}}(\xi^3\omega)^l(\xi H)^k\le C ,
 \label{eq:lean-sum}
\end{equation}
where the sum runs over the histories of all groups that can contain this bit just after merging at that step, and $l$ and $k$ count the final gates and the further retentions of each history as in Lemma~\ref{lem:backward-merge}.
\end{proposition}
\begin{proof}
We verify Eq.~\eqref{eq:lean-closing} for the two architectures and then pass from seeds to bits.

For arbitrary matchings each seed is a single final gate of weight $\omega$. After $j$ steps its support contains at most $2\cdot2^j$ sites, each with at most one partner at the next step. Tracing this partner through the same $j$ layers toward the output reaches at most $2^j$ final gates. Hence at most $2\cdot4^j$ seeds can first meet the given one at age $j+1$, also when some sites are unmatched. Taking $\Theta_\sigma=e$ in Lemma~\ref{lem:backward-trees} reduces Eq.~\eqref{eq:lean-closing} to
\begin{equation}
 \sum_{j\ge0}2\cdot4^jH^j\,\omega e
 =\frac{2e\omega}{1-4H}<1 .
 \label{eq:lean-matching}
\end{equation}
Substitution of Eq.~\eqref{eq:lean-constants} gives the strict inequality under either condition of Theorem~\ref{thm:main-strong}(iii).

On the grid a group can meet only nearby groups, and we use this by first following three steps backward. In that time the schedule uses both horizontal and vertical gates. Each group that survives the three draws occupies a strip of neighboring $2\times2$ cells, with one extra site at either end of each row along the strip. We use this group as a seed. Its length $s$ counts the cells, excluding the extra sites. Figure~\ref{fig:backward-seeds} shows a seed of length three.

At the open boundaries extend the pattern of matchings beyond the grid for this count. Outside positions carry no physical bits. Whenever extended supports meet, we can merge the measurements by tensor product. This preserves the joint distribution and the bound of Lemma~\ref{lem:backward-merge}. The physical gates on unmatched sites are still one-qubit gates.

We first bound the total weight of all ways to form a strip of length $s$. Fix its starting cell and draw it horizontally, rotating the grid if necessary. Each retained final gate costs $\omega$, and each group that continues at the next step costs $H$. Put $\omega_2\equiv H\omega$. Let $w_s$ be the total weight assigned to patterns of length $s$ by this count. We sum them using
\begin{equation}
 F(z)\equiv\sum_{s\ge1}w_s z^{s-1}.
\end{equation}
The generating function depends on the relative orientation of the final two layers.

Suppose first that the final two layers are parallel, as in Fig.~\ref{fig:backward-seeds}(a) and (b). Each cell has a top and a bottom gate. The shifted matching joins consecutive retained gates in the same row. Hence the first gate in a row of adjacent retained gates costs $\omega_2$ for the first two steps, and each continuation costs only $\omega$. At step 3 the vertical gates connect the rows whenever their retained gates lie in the same or adjacent cells. This gives one factor $H$ for the entire strip.

To append a cell we only need to know whether the previous cell had one occupied row or two. In the first case we can continue the row, switch rows or occupy both, at costs $\omega,\omega_2,\omega\omega_2$. In the second case either row can continue for $\omega$. Summing by the new number of occupied rows gives
\begin{equation}
 M\equiv\begin{pmatrix}\omega+\omega_2&\omega\omega_2\\2\omega&\omega^2\end{pmatrix}.
\end{equation}
The first cell costs $2\omega_2$ or $\omega_2^2$. Summing the matrix geometric series gives
\begin{equation}
 F(z)=H\begin{pmatrix}2\omega_2&\omega_2^2\end{pmatrix}
       (I-zM)^{-1}\begin{pmatrix}1\\1\end{pmatrix}.
\end{equation}

If the final two layers are perpendicular, the first two steps fill one cell whenever either of its two final gates is retained. One gate costs $\omega_2$ and both together cost $\omega_2\omega$. Step 3 joins consecutive filled cells with a single draw. Thus each cell costs $c\equiv\omega_2(2+\omega)$ and $F(z)=Hc/(1-zc)$.

With the weight of each strip bounded, we next count the relative positions that allow two strips to meet. After $j\ge3$ steps let $i$ matchings have acted along the strip and $i'$ across it. After the first matching in each direction, every subsequent matching in that direction adds one site on either side. A single cell therefore spans $2i$ by $2i'$ sites. Each extra cell adds two sites along the strip. The relative positions of two strips of lengths $s,s'$ are spaced by two sites in each direction. Counting the positions for which their supports intersect gives
\begin{equation}
 N_j=(2i-1+L)(2i'-1),\qquad L\equiv s+s'-2.
\end{equation}
Only $N_j-N_{j-1}$ positions give a \emph{first} meeting at step $j$. For instance, step 4 takes $(i,i')$ from $(2,1)$ to $(2,2)$ and adds $6+2L$ positions. Write this difference as $d_j+L d'_j$. For the four matchings in Sec.~\ref{sec:architecture-conventions}, the values of $(d_4,\ldots,d_7)$ and $(d'_4,\ldots,d'_7)$ are $(6,6,6,14)$ and $(2,0,0,2)$ when the final two layers are parallel, and $(6,6,10,10)$ and $(2,2,0,0)$ when they are perpendicular. Both $i$ and $i'$ increase by two per period, so $d_{j+4}=d_j+8$ and $d'_{j+4}=d'_j$. The weight for waiting until step $j$ is $H^{j-4}$. The sum over positions is therefore $D+L D'$, where
\begin{equation}
 (D,D')\equiv\sum_{j\ge4}H^{j-4}(d_j,d'_j).
\end{equation}
Using the period-four recurrences above gives
\begin{align}
 (1-H^4)D&=\sum_{i=0}^3 H^i d_{4+i}+\frac{8H^4}{1-H},\\
 (1-H^4)D'&=\sum_{i=0}^3 H^i d'_{4+i}.
\end{align}

We can now combine the strip weights and the meeting counts to verify Eq.~\eqref{eq:lean-closing}. A longer strip has room for more partners, so we let $\Theta$ grow geometrically with the length, $\Theta_s\equiv\Theta_1\theta^{s-1}$, and the values $\Theta_1=5/2$ and $\theta=5/4$ suffice. At $z=\theta$ both series for $F$ converge since $\theta c<1$ and the row sums of $\theta M$ are below one. Sum $D+L D'$ over the partner lengths $s'$ with weights $w_{s'}\Theta_{s'}$. The terms without $s'$ give multiples of $F(\theta)$, and the term with $s'-1$ gives $\theta F'(\theta)$ because $zF'(z)=\sum_s(s-1)w_sz^{s-1}$. Thus Eq.~\eqref{eq:lean-closing} follows by comparing the constant and linear terms in $s-1$,
\begin{subequations}\label{eq:lean-grid}
\begin{align}
 \Theta_1[D F(\theta)+D'\theta F'(\theta)]&<\log\Theta_1,\\
 \Theta_1 D' F(\theta)&<\log\theta .
\end{align}
\end{subequations}
For both grid conditions in Theorem~\ref{thm:main-strong}(ii) and either orientation, substituting Eq.~\eqref{eq:lean-constants} bounds the two left sides by $0.90<\log(5/2)$ and $0.22<\log(5/4)$, respectively.

It remains to pass from seeds to bits. For arbitrary matchings a specified bit fixes the initial seed. On the grid a strip of length $s$ containing the specified bit has at most $s$ starting positions. Summing $w_\sigma\Theta_\sigma$ over these positions costs only a factor $s$, and both series converge in a neighborhood of $\theta$. The grid seeds form only at the third step, so the first two steps are counted directly. After one step a group has at most two bits. After two steps it is a row of consecutive retained gates in the parallel case, with a geometric sum over its length, and a single cell in the perpendicular case. By Lemma~\ref{lem:backward-trees} the sum of $\omega^lH^k$ over the histories of the groups that contain the bit after a draw is therefore bounded. The proposition concerns the groups after merging and before the draw. Such a group is counted above once it has been retained one more time, at the cost of a factor $H$, so its weight is at most $1/H$ times a weight already counted. The same holds at the first layer, where no draw follows. Finally, all geometric series converge strictly and the tests~\eqref{eq:lean-matching} and~\eqref{eq:lean-grid} are strict. The bound therefore persists when $\omega$ and $H$ are replaced by $\xi^3\omega$ and $\xi H$ with $\xi>1$ sufficiently close to one. This is Eq.~\eqref{eq:lean-sum}, and its constant $C$ does not depend on $n$, $d$ or the circuit because none of the counts above does.
\end{proof}

\begin{corollary}[Size of the groups]\label{cor:backward-size}
Let the size $m$ of a group be the number of its bits plus the number of retentions in its history, including those before mergers. With $\xi$ and $C$ as in Proposition~\ref{prop:backward-sum}, for every output bit, every step and every $M\ge0$, the probability that the bit belongs just after merging to a group of size $m>M$ is at most $C\xi^{-M}$. The probability is over the gates and the draws.
\end{corollary}
\begin{proof}
With $l$ final gates and $k$ further retentions as in Lemma~\ref{lem:backward-merge}, each final gate contributes at most two bits and one first retention, so $m\le3l+k$. The probability in question is at most the sum of the mean weights of the corresponding histories. By Lemma~\ref{lem:backward-merge} and Proposition~\ref{prop:backward-sum} it is at most
\begin{align}
 \xi^{-M}\sum_{\text{histories}}\xi^m\omega^lH^k
 &\le\xi^{-M}\sum_{\text{histories}}(\xi^3\omega)^l(\xi H)^k\\
 &\le C\xi^{-M},
\end{align}
as claimed.
\end{proof}

This bound concerns the size of the groups processed by the sampler. The groups themselves depend on the random draws.

\subsection{The backward sampler}\label{app:backward-runtime}
We return a fixed string if a group exceeds size $M$. For smaller groups we reconstruct each unnormalized effect from its history and stored $c_y$, keeping only terms with at most $K$ active gates. A gate is active if it touches the nonidentity support. Track distinct support paths separately, adding their counts at tensor products. Recombine vectors of equal support before evaluating $N$.

Assign each block mass $2^{|S|/2}\|e_S\|_2$, including the scalar. This Hilbert--Schmidt norm on $S$ bounds the operator norm. By Eq.~\eqref{eq:lean-weight}, the omitted mass bounds errors in $\mu$ and $N$.

\begin{lemma}[Decay of mass in expectation]\label{lem:backward-mass}
Fix a possible history of size at most $M$ and an outcome, without conditioning on whether the history occurs. There is a random upper bound on the total mass lost by truncation, valid simultaneously for all admissible scalar choices in that history, whose mean is at most
\begin{equation}
 4^M(2/3)^K .
 \label{eq:mean-path-tail}
\end{equation}
\end{lemma}
\begin{proof}
Including the scalar in Lemma~\ref{lem:backward-layer}(b), one fresh active gate with its preceding noise gives an expected total mass ratio at most $c\equiv\max(\alpha+h,\alpha_1+h_1)<2/3$. Weight each path by $(3/2)^j$ after $j$ active gates. Conditional on the gates already crossed, the expected weighted mass cannot increase because $3c/2<1$. Inactive gates do nothing. At layer one contract directly on the product of the gate outputs without charging those gates.

To handle the dependence of earlier draws on the gates, expand each subtraction $\Gamma_y-wc_yI$ into a choice of the propagated term or the scalar term. Take absolute values and bound every scalar factor $wc_y$ by one \emph{before} averaging. The remaining terms propagate linearly on fixed schedules. Each starts with a product of readout effects or identities on at most $M$ sites. A factor has mass at most two, so each term has initial mass at most $2^M$. The branches use disjoint gates until they merge, and the mass of a tensor product is the product of the masses. Thus the preceding conditional estimate applies throughout each term.

Sum the fully propagated masses of paths with more than $K$ active gates over at most $2^M$ terms. This dominates the error for all scalar choices. Removing the path weights gives Eq.~\eqref{eq:mean-path-tail}.
\end{proof}

\noindent\emph{Simultaneous accuracy.}
At a fixed bit and step, Proposition~\ref{prop:backward-sum} bounds the sum of $\omega^lH^k$ over all possible histories. If the size is at most $M$, then $l+k\le M$, so each summand is at least $\min\{\omega,H\}^M$. Hence there are only $\exp(O(M))$ such histories, each with at most $2^M$ outcomes. This also covers the initial step, where each bit belongs to a unique final gate. Lemma~\ref{lem:backward-mass}, Markov's inequality and a union bound show that %
{the probability over circuits of any truncation error above $\eta$ is at most}
\begin{equation}
 nd\,\exp(O(M))(2/3)^K/\eta .
 \label{eq:simultaneous-path-error}
\end{equation}
The bound holds before the process draws a single bit.

\subsection{Proof of Theorem~\ref{thm:main-strong}(ii) and (iii)}\label{app:backward-assembly}
\begin{proof}
As in Appendix~\ref{app:strong-details}, first target mean TV error $\epsilon$. Take $M=L_\epsilon$ in Eq.~\eqref{eq:fixed-cutoff} with a sufficiently large constant. For any exact process obeying Lemma~\ref{lem:backward-retention} and the locality rule, Corollary~\ref{cor:backward-size} and a union bound over $nd$ locations give probability at most $\epsilon/3$ of exceeding $M$. Set
\begin{equation}
 \eta\equiv\frac{\tau^{M+1}\epsilon}{100n\,2^M},\qquad
 K\equiv\left\lceil C_1\big(M+\log[(1+nd)/\epsilon]\big)\right\rceil .
\end{equation}
{Choose $C_1$ so that Eq.~\eqref{eq:simultaneous-path-error} is at most $\epsilon/3$. On all remaining circuits, which we call good, truncation changes each $\mu$, $N$ and final unnormalized probability by at most $\eta$.}

At a draw the known weight $w$ is at least $\tau^M$, since every preceding retention has probability at least $\tau$. Using the computed values, take
\begin{equation}
 c_y\equiv\frac{[\widetilde\mu_y-\widetilde N_y-2\eta]_+}{w},
 \qquad [x]_+\equiv\max(x,0).
\end{equation}
{On good circuits, these $c_y$ do not exceed the limits in Lemma~\ref{lem:backward-retention}, and their total shortfall is at most $4\eta\,2^M/\tau^M<\tau$. If their sum exceeds $1-\tau$, lower the entries in a fixed order until the sum equals $1-\tau$. The total shortfall remains at most $\tau$ because the limits sum to at most one.}

Compare with an exact process that uses these choices whenever they meet the local limits and shortfall. Otherwise, and for oversized groups, it uses the exact rule of Lemma~\ref{lem:backward-retention}. This proof device depends only on the group's history, so the size bound applies and Lemma~\ref{lem:backward-exact} gives distribution $P_C$. The implementation always uses the computed, capped probabilities until it halts.

On good circuits the two processes agree until an oversized group or the final draws. At layer one divide by $w$, clip negative entries to zero and normalize, using a fixed outcome if the sum vanishes. The resulting TV error summed over at most $n$ groups is at most $2n\,2^M\eta/\tau^M<\epsilon/3$. Adding the probabilities of a bad circuit and an oversized group gives $\E_C\TV(P_C,Q_C)\le\epsilon$.

Each active gate creates at most four supports and adds at most one site. {There are $\exp(O(M+K))$ terms, each involving $O(M+K)$ local maps, so the total cost is $\exp(O(M+K))\poly(n,d)$.} Replace $\epsilon$ by $\epsilon\delta$ and apply Markov's inequality.
\end{proof}
\subsection{Comparison with entanglement annihilation}\label{app:ea}
The product channel $\mathcal N\otimes\mathcal N$ is entanglement annihilating (EA) if it maps every two-qubit state to a separable state. Starting from a product input, one can then sample a product term from a separable decomposition after each noisy gate~\cite{Harrow2003}. This condition is also necessary for such a decomposition to exist for every two-qubit gate, since a unitary can map $\ket{00}$ to any pure two-qubit state.

\noindent\emph{Testing the singlet.}
For identical local channels it suffices to test the singlet $P_-=\proj{\psi^-}$. By the partial transpose criterion~\cite{HorodeckiPPT1996}, we need
\begin{equation}
 [(\mathcal N\otimes\mathcal N)(P_-)]^{\mathsf T_2}\succeq0 .
 \label{eq:singlet-test}
\end{equation}
Indeed, invertible local filters reduce a strictly positive channel to a unital Pauli diagonal one~\cite[Proposition~3]{Filippov2018}. They preserve separability in both directions, and $(B\otimes B)\ket{\psi^-}=(\det B)\ket{\psi^-}$. For the unital channel the partial transpose test is $\sum_i\lambda_i^2\le1$ for its Bloch multipliers, equivalent to entanglement annihilation~\cite[Proposition~2]{Filippov2012}. Arbitrarily weak output depolarization preserves separability of the noisy singlet, so closure extends sufficiency to boundary channels.

Put $M_0\equiv I+\mathbf t\cdot\boldsymbol{\sigma}$ and $X_j\equiv(T\mathbf e_j)\cdot\boldsymbol{\sigma}$. Four times the matrix in Eq.~\eqref{eq:singlet-test} is
\begin{equation}
 M_0\otimes M_0^{\mathsf T}
 -\sum_{j=1}^3 X_j\otimes X_j^{\mathsf T}
 \succeq [(1-b)^2-\chi]I .
\end{equation}
Thus $\chi\le(1-b)^2$ suffices for entanglement annihilation.

This condition is sharp for guaranteeing entanglement annihilation from $(\nu,b)$ alone. If $\chi>(1-b)^2$, follow damping of strength $b$ by dephasing that multiplies $X,Y$ by $f$, where $f^2=[\chi-(1-b)^2]/[2(1-b)]\le1$ by Lemma~\ref{lem:bias-dissipation}. The noisy singlet has zero $11$ population and $01,10$ coherence $-f^2(1-b)/2\ne0$. Its partial transpose has a negative principal minor.

\noindent\emph{Distance from mixtures of product states.}
Fix $\gamma<1$ and apply $n/2$ independent Haar-random gates to a pure product input, followed by amplitude damping. The partial transpose of the damped singlet $(1-\gamma)P_-+\gamma\proj{00}$ has a negative eigenvalue ($f=1$ above). For a corresponding unit eigenvector $\ket{v}$, the witness $W=(\proj{v})^{\mathsf T_2}$ has negative expectation on this state and nonnegative expectation on every separable pair. By continuity, there is a neighborhood of the singlet in which every input gives $\langle W\rangle\le-c$ after damping for some fixed $c>0$.

This neighborhood has positive Haar measure. A Chernoff bound thus gives $\Omega_\gamma(n)$ such pairs with probability $1-e^{-\Omega_\gamma(n)}$ over the gates. Measure $W$ on these pairs and accept if the mean is below $-c/2$. The outcomes are independent both for $\rho_1$ and for any product of single-qubit states. Hoeffding's inequality thus gives acceptance probabilities of at least $1-e^{-\Omega_\gamma(n)}$ and at most $e^{-\Omega_\gamma(n)}$, respectively. The latter bound extends to mixtures by linearity. Hence $\tfrac12\norm{\rho_1-\sigma}_1\ge1-e^{-\Omega_\gamma(n)}$ for every fully separable $\sigma$.

\noindent\emph{The EA region in Fig.~\ref{fig:phase}(b).}
For depolarization followed by amplitude damping, put $y=(1-p)^2$ and $b=\gamma$. The two transverse Bloch multipliers are $\sqrt{y(1-b)}$ and the longitudinal one is $(1-b)\sqrt y$. Only the $00,11$ block in Eq.~\eqref{eq:singlet-test} can have a negative eigenvalue. For $b<1$, its determinant is nonnegative precisely when
\begin{equation}
 (1-y)\big[(1+b)^2-y(1-b)^2\big]\ge 4y^2 .
\end{equation}
Since the bracket is strictly less than four, EA requires $y^2<1-y$, or $p>1-\sqrt{(\sqrt5-1)/2}$. This lower bound is approached as $b\to1$ from below. Solving the quadratic in $y$ and using Eq.~\eqref{eq:noise-representative} gives the EA region in Fig.~\ref{fig:phase}(b),
\begin{equation}
 \frac{3(1-\nu)}{(1-b)(3-b)}
 \le\frac{(1+b)^2}{1+b^2+2\sqrt{b^2+(1+b)^2}} .
 \label{eq:ea-figure}
\end{equation}
At $b=0$ this reduces to $\nu\ge2/3$. At $b=1$ the channel prepares a fixed state.

\end{document}